\documentclass[reprint, twocolumn, amsmath, amssymb, aps, prl, superscriptaddress]{revtex4-2}
\usepackage[utf8]{inputenc}
\usepackage{mathtools,bm}
\usepackage{physics}
\usepackage{graphicx}
\usepackage[colorlinks]{hyperref}
\hypersetup{linkcolor=magenta,urlcolor=blue,citecolor=blue}

\newcommand{\ii}{i}
\newcommand{\ee}{e}
\renewcommand{\dd}{d}
\newcommand{\NS}{\mathrm{NS}}

\begin{document}

\title{Mesoscopic Revivals despite Global Orthogonality at Criticality}

\author{Jinfu Gu}
\affiliation{School of Physics Science and Engineering, Tongji University, Shanghai 200092, China}

\author{Xingze Qiu}
\email{xingze@tongji.edu.cn}
\affiliation{School of Physics Science and Engineering, Tongji University, Shanghai 200092, China}

\date{\today}

\begin{abstract}
We show that after a slow linear ramp to criticality, growing mesoscopic subsystems can fully revive at the first ballistic rephasing time even as the global wave function becomes asymptotically orthogonal to the prepared state. Two momentum scales drive this separation; low-momentum Kibble--Zurek (KZ) excitations govern local relaxation and rephasing to restore the reduced state, while halting the ramp leaves a dilute algebraic tail that dephases under nonlinear dispersion and dominates global return loss. Because this localized mismatch has vanishing density, detecting nonreturn requires a subextensive interval or proportionally many copies of a mesoscopic region, obeying the pure-state limiting trace-distance crossover. Conversely, brief smooth termination suppresses the tail, restoring global recurrence below the KZ size limit while leaving single-time mesoscopic states asymptotically unchanged. Among fixed admissible profiles of equal duration, a quintic schedule uniquely minimizes the leading loss coefficient. We prove these results on the critical Ising ring and extend the scaling to power-law dispersions and the critical anisotropic XY chain.
\end{abstract}

\maketitle

{\it Introduction}---In many isolated one-dimensional integrable systems, local subsystems relax toward stationary states described by generalized Gibbs ensembles (GGEs) in the thermodynamic limit, a process often understood through ballistic quasiparticle propagation and
dephasing~\cite{Polkovnikov2011,GogolinEisert2016,Dziarmaga2010,Rigol2007,Linden2009,CalabreseEsslerFagotti2011,CalabreseEsslerFagotti2012a,CalabreseEsslerFagotti2012b,EsslerFagotti2016}. In finite systems, however, boundary reflections or wrapping around a ring can lead to quasiparticle rephasing and quantum revivals on ballistic timescales~\cite{Happola2012,Blass2012,Cardy2014,NajafiRajabpour2017,BialonczykDamski2018}. Slow ramps ending at criticality naturally prepare excited critical states with a tunable correlation scale, since once the system far exceeds the diverging Kibble--Zurek (KZ) length, the closing gap breaks adiabaticity and excites quasiparticles on that mesoscopic scale~\cite{Kibble1976,Zurek1985,ZurekDornerZoller2005,Polkovnikov2005,Dziarmaga2005,Chandran2012}. Under subsequent critical evolution, global recurrence restores every subsystem, yet the converse need not hold~\cite{FuchsVanDeGraaf1999,Watrous2018}.

In conformal field theory, commensurate spectra yield exact periodic revivals~\cite{Cardy2014}, whereas lattice nonlinear dispersion dephases high-momentum modes after sudden quenches~\cite{Happola2012,NajafiRajabpour2017,RossiniVicari2020} and finite-time ramps~\cite{PuskarovSchuricht2016,BialonczykDamski2018}, while tuned ramps can yield exact finite-size echo zeros~\cite{Zheng2026}. Earlier studies of half-KZ ramps observed alternating local pulses and imperfect echoes, but used a Gaussian-core approximation~\cite{BialonczykDamski2018} that exponentially suppresses the algebraic tail left by halting at criticality. Separately, subsystem relaxation and distinguishability have been studied via reduced fidelities~\cite{FagottiEssler2013,ParezAlba2026,Zhang2025,Diez2010,BhatBera2024}, conformal trace distances~\cite{ZhangRuggieroCalabrese2019PRL,ZhangRuggieroCalabrese2019JHEP,ZhangCalabrese2020}, quasifree hypothesis testing~\cite{Mosonyi2008}, and Gaussian covariance bounds~\cite{Bittel2025,Kera2026}. How nonlinear dispersion and the ramp-induced tail separate global return from subsystem recovery remains open. Three questions follow. Can a growing subsystem fully revive after a slow linear ramp while the global overlap vanishes? What region size or repetition count detects this nonreturn? And can brief endpoint smoothing restore global recurrence without altering mesoscopic dynamics?

In this work, we show that local dynamics and global return after a slow critical ramp are governed by two separated momentum scales, a low-momentum KZ core and a higher dephasing band set by nonlinear dispersion. Establishing this framework on the critical Ising ring yields three results. First, the dilute algebraic endpoint tail dominates global return loss, so Gaussian-core approximations miss the leading loss and predict recurrence where the exact overlap vanishes, while KZ-scale regions still equilibrate, invert coherence at midperiod, and fully revive. Second, this localized, vanishing-density mismatch fixes a subextensive discrimination length, yields the pure-state limiting trace-distance crossover despite mixed reduced states, and sets a space--repetition trade-off, while independent regional Gaussian measurements attain the leading quantum Chernoff exponent. Third, brief endpoint smoothing exploits the separation of mode response times to restore global recurrence below the size limit set by KZ modes while leaving single-time mesoscopic states asymptotically unchanged, with a quintic profile uniquely minimizing the leading loss coefficient. Extending this mechanism to power-law dispersions and the critical XY chain generalizes these scaling laws.

{\it Origin of global return loss}---We consider an even periodic ring of $L$ spins-$1/2$ with Hamiltonian $H(g) = -\sum_{j=1}^L (X_j X_{j+1} + g Z_j)$, setting coupling, lattice spacing, and $\hbar$ to unity. Starting at $t = -\tau$ in the even-parity ground state at fixed paramagnetic field $g_i = 1 + m_i > 1$, we ramp the detuning $m(t) = g(t) - 1$ linearly to criticality ($g = 1$) at $t = 0$ as $m_{\mathrm{I}}(t) = -t/\xi^2$ (Protocol~I), defining the KZ length $\xi \equiv \sqrt{\tau/m_i}$. For $t \ge 0$, we hold $g = 1$ fixed and evolve $\ket{\Psi(0)}$ freely under $H(1)$ as $\ket{\Psi(t)} = {\rm exp}[-\ii H(1) t]\ket{\Psi(0)}$. In the conserved even-parity sector, the Jordan--Wigner (JW) transformation~\cite{LiebSchultzMattis1961} maps $H(g)$ onto quadratic fermions, keeping $\ket{\Psi(t)}$ a pure fermionic Gaussian state (fixed by two-point fermion correlations) and decoupling the evolution into $L/2$ two-level momentum-pair blocks at positive antiperiodic Neveu--Schwarz ($\NS$) momenta $k$ with spacing $2\pi/L$, where $Lk$ is an odd multiple of $\pi$~\cite{Dziarmaga2005} [Sec.~S1 of Supplemental Material~(SM)~\cite{OurSM}].\nocite{DLMF,Olver2010,Kormos2014,PowersStormer1970,Ando1988,Bravyi2005,BlanesMoan2006,SwingleWang2019,Guo2026}

At criticality, the single-quasiparticle dispersion is $\varepsilon_k = 4\sin(k/2) = 2k - k^3/12 + O(k^5)$ ($k > 0$)~\cite{LiebSchultzMattis1961}. Its linear branch sets the group velocity $v_g = 2$ and ballistic rephasing time $T = L/v_g = L/2$~\cite{Happola2012,BialonczykDamski2018} (at $T/2$, counterpropagating low-momentum pairs reconverge, but antiperiodic $\NS$ momenta add a $\pi$ phase shift that puts them out of phase). Halting Protocol~I at $t = 0$ leaves each pair block in a coherent superposition of the critical ground and excited pair states with conserved excited-pair probability $p_k$. Because the $L/2$ blocks evolve independently under $H(1)$, the global return probability $F(t) \equiv |\langle\Psi(0)|\Psi(t)\rangle|^2$ factorizes as~\cite{BialonczykDamski2018} (SM, Sec.~S1)
\begin{equation}
    F(t) = \prod_{k>0}\bigl[1 - 4p_k(1 - p_k)\sin^2(\varepsilon_k t)\bigr],
    \label{eq:echo_def}
\end{equation}
with logarithmic return loss $\Lambda(t) \equiv -\ln F(t)$. Each mode loss $x_k(t) \equiv 4p_k(1 - p_k)\sin^2(\varepsilon_k t)$ thus multiplies a preparation weight by a phase-dependent factor.

All asymptotic statements below refer to the joint limit $\xi, L \to \infty$ at fixed $m_i$. Near the closing gap, the slow ramp excites low-momentum KZ modes ($k \asymp \xi^{-1}$, where $\asymp$ denotes identical scaling order) with order-unity probabilities on fixed rescaled subbands. Modes above the KZ core ($\xi^{-1} \ll k \ll 1$) evolve nearly adiabatically, yet halting at finite slope leaves a residual excitation amplitude proportional to ramp velocity over squared critical gap ($\propto \xi^{-2}k^{-2}$), yielding an algebraic tail $p_k \sim (64\xi^4 k^4)^{-1}$~\cite{DeGrandiPolkovnikov2010,DeGrandi2010PRB,Fei2020} (SM, Sec.~S1). At $t = T = L/2$, expanding $\varepsilon_k T = Lk - Lk^3/24 + O(Lk^5)$ and using the $\NS$ condition drops $Lk$ identically from $\sin^2(\varepsilon_k T)$, leaving the cubic phase error $-Lk^3/24$.

\begin{figure}[t]
\centering
\includegraphics[width=1\columnwidth]{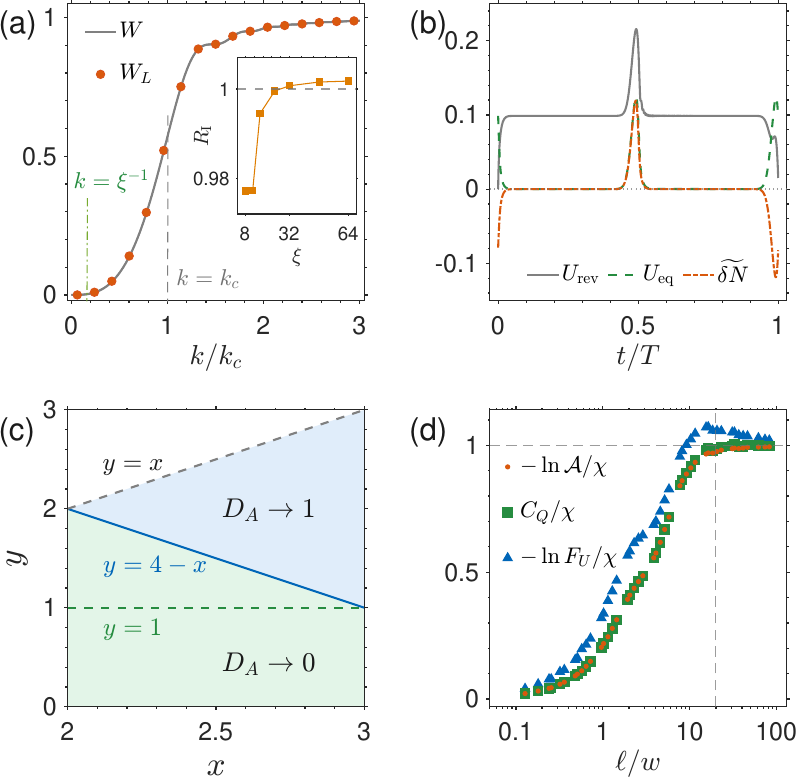}
\caption{Momentum separation, mesoscopic revival, and spatial resolution after the linear ramp ($m_i = 1$).
(a) Cumulative return-loss fraction $W_L$ (solid circles) and scaling limit $W$ (solid line) at $L = 2^{15}$, $\xi = 64$, marking $k = \xi^{-1}$ (dash-dotted) and $k = k_c$ (dashed); the inset shows the normalized loss $R_{\mathrm{I}} \equiv 4608\,\xi^4\Lambda(T)/L^2$ along even $L \simeq \xi^{5/2}$.
(b) Numerically evaluated covariance upper bounds $U_{\mathrm{rev}}(t)$ ($D_{\mathrm{rev}} \le U_{\mathrm{rev}}$) and $U_{\mathrm{eq}}(t)$ ($D_{\mathrm{eq}} \le U_{\mathrm{eq}} + \kappa_\ell$), together with the wave-packet occupation shift $\widetilde{\delta N}(t)$, at $L = 2^{10}$, $\ell = \xi = 16$; pulse extrema slightly precede $T/2$ and $T$ (SM, Sec.~S6).
(c) Scaling diagram ($L \asymp \xi^x$, $\ell \asymp \xi^y$, $2 < x < 3$), where the crossover $y = 4 - x$ ($\ell \asymp b_L$, solid, with the limiting distance set by scaling prefactors through $\chi$) separates revival ($D_A \to 0$, enclosing $y = 1$, dashed) from asymptotically perfect discrimination ($D_A \to 1$, below $y = x$).
(d) Scaled regional discrimination exponents $-\ln\mathcal{A}/\chi$, $C_Q/\chi$, and $-\ln F_U/\chi$ versus $\ell/w$ across five finite rings with $L/\xi^2 \ge 4$ and $L/\xi^3 \le 0.421$ ($44$ intervals; dashed guides mark unity and $\ell/w = 20$).}
\label{fig:linear_and_resolution}
\end{figure}

Setting $Lk^3/24 = 1$ defines the dephasing momentum $k_c \equiv (24/L)^{1/3}$, where modes first lose phase alignment at $t = T$. Across $L \ll \xi^3$, this scale lies strictly above the KZ core ($\xi^{-1} \ll k_c \ll 1$), giving the two bands opposite roles. For $\xi \ll L \ll \xi^3$, modes above $k_c$ carry an $O(L/\xi^3)$ share of $\sum_{k>0} p_k$ (SM, Sec.~S5), while the $k^{-4}$ decay concentrates excitations in the KZ core. In $\Lambda(T)$, however, KZ modes ($k \asymp \xi^{-1}$) incur only a tiny phase error ($\asymp L/\xi^3 \to 0$), so $\sin^2(Lk^3/24) \propto k^6$ suppresses their loss. On the dephasing band $k \asymp k_c$, the phase error reaches order unity. Each mode here has vanishing excitation probability, $p_k \asymp (\xi^4 k_c^4)^{-1} \asymp \xi^{-4}L^{4/3} \to 0$, yet with spacing $2\pi/L$ a width-$k_c$ band holds $\asymp L k_c \asymp L^{2/3}$ modes. Multiplying single-mode loss by mode count predicts $\Lambda(T) \asymp L^{2/3}(\xi^{-4}L^{4/3}) = L^2/\xi^4$, driven by accumulating small mode losses rather than exact single-mode zeros~\cite{Zheng2026}. Since $\max_{k>0} x_k(T) \to 0$ uniformly for $L \ll \xi^3$, expanding $-\ln F(T)$ from Eq.~\eqref{eq:echo_def} with $1 - p_k \simeq 1$ on the tail and setting $k = k_c y$ yields (SM, Theorem~S2.1)
\begin{equation}
    \Lambda(T) \sim \frac{L}{32\pi\xi^4 k_c^3}\int_0^\infty \frac{\sin^2(y^3)}{y^4}\,\dd y
    = \frac{L^2}{4608\,\xi^4}.
    \label{eq:lambda_I_main}
\end{equation}
Within $L \ll \xi^3$, Eq.~\eqref{eq:lambda_I_main} diverges for $L \gg \xi^2$ ($\Lambda(T) \to \infty$), driving global orthogonality $F(T) = {\rm exp}[-\Lambda(T)] \to 0$, whereas $L \ll \xi^2$ gives $F(T) \to 1$. Across $\xi^2 \ll L \ll \xi^3$, optimizing the waiting time within an $O(\xi)$ neighborhood of $T$ leaves this leading loss unchanged (SM, Theorem~S2.2). The integrand scales as $y^2$ at small $y$ (weak dephasing) and is bounded by $y^{-4}$ at large $y$ (weak excitation), confirming concentration at $k \asymp k_c$.

Figure~\ref{fig:linear_and_resolution}(a) tests this spectral separation directly. We define $W_L(k/k_c)$ as the fraction of the finite-ring loss $\Lambda(T)$ from modes up to $k$, compared with the parameter-free curve $W(k/k_c)$ obtained by truncating Eq.~\eqref{eq:lambda_I_main} at $y = k/k_c$ and normalizing by $\pi/6$. The close match confirms that KZ modes below $k = \xi^{-1}$ carry negligible weight, whereas $W_L$ rises steeply across $k \asymp k_c$; the inset shows $R_{\mathrm{I}} \equiv 4608\,\xi^4\Lambda(T)/L^2$ approaching unity as $\xi$ grows. By contrast, Gaussian-core approximations omitting the algebraic tail~\cite{BialonczykDamski2018} retain only the suppressed KZ-core loss [of order $(L/\xi)(L/\xi^3)^2 = L^3/\xi^7$, an $O(L/\xi^3)$ share of $\Lambda(T)$] and predict recurrence $F(T) \to 1$ across $\xi^2 \ll L \ll \xi^{7/3}$, missing the exact leading loss.

{\it Mesoscopic revival}---Although $\Lambda(T)$ diverges across $\xi^2 \ll L \ll \xi^3$, this growth is subextensive, so even the loss over one KZ length vanishes, $\xi\Lambda(T)/L \asymp L/\xi^3 \to 0$. Consider any connected spin interval $A$ of length $\ell \asymp \xi$, with complement $A^c$ and reduced density matrix $\rho_A(t) \equiv \Tr_{A^c}\ketbra{\Psi(t)}$. Because subsystem dimension grows exponentially with $\ell$, verifying individual local observables cannot guarantee full state recovery. We instead use the trace distance $D(\rho,\sigma) \equiv \|\rho - \sigma\|_1 / 2$, which controls every single-time measurement and uniformly norm-bounded observable on $A$~\cite{FuchsVanDeGraaf1999,Watrous2018}. Define $D_{\mathrm{rev}}(t) \equiv D(\rho_A(t), \rho_A(0))$. At $t = T$, $\ket{\Psi(0)}$ and $\ket{\Psi(T)}$ are linked by a translation-invariant Gaussian rotation whose squared generator norm is asymptotic to $4\Lambda(T)$. Because a unitary on $A^c$ leaves $\rho_A$ unchanged, removing its environment-only part in a purification of $\rho_A(T)$ bounds $D_{\mathrm{rev}}^2(T)$ by the squared rotation strength involving $A$, which translation invariance ties to the fraction $\ell/L$ of the total squared generator norm (SM, Sec.~S3),
\begin{equation}
    D_{\mathrm{rev}}^2(T) \le [2 + o(1)]\frac{\ell\Lambda(T)}{L}.
    \label{eq:revival_bound}
\end{equation}
Substituting $\ell \asymp \xi$ and Eq.~\eqref{eq:lambda_I_main} yields $D_{\mathrm{rev}}(T) = O(\sqrt{L/\xi^3}) \to 0$. Global orthogonality ($\Lambda(T) \to \infty$) and complete mesoscopic revival ($\xi\Lambda(T)/L \to 0$) thus coexist across $\xi^2 \ll L \ll \xi^3$.

Over $0 \le t \le T$, coherent KZ modes drive a three-stage regional cycle. At $t = 0$, each pair block carries its conserved occupation $p_k$ and pair coherence $C_k(0)$, evolving as $C_k(t) = C_k(0)\ee^{2\ii\varepsilon_k t}$. During free evolution, counterpropagating quasiparticle pairs carry coherences out of $A$ over a pulse width $\asymp \xi$. Away from revival pulses, pair-coherence contributions to regional correlations cancel in the scaling limit, and $\rho_A(t)$ approaches the reduced state $\rho_A^{\mathrm{GGE}}$ of the parity-projected GGE, obtained by projecting the Gaussian ensemble built from $p_k$ onto even parity before tracing out $A^c$. Combining the Gaussian covariance bound~\cite{Bittel2025} with a finite-volume parity bound proves $D_{\mathrm{eq}}(t) \equiv D(\rho_A(t), \rho_A^{\mathrm{GGE}}) \to 0$ whenever $t$ is separated from $0$, $T/2$, and $T$ by $\gg \xi$ (SM, Theorems~S2.3 and~S2.4). For low-momentum KZ modes ($\varepsilon_k \simeq 2k$), $\ee^{\ii Lk} = -1$ flips the coherence sign at midperiod, $C_k(T/2) \simeq -C_k(0)$, before restoring it at $T$.

Figure~\ref{fig:linear_and_resolution}(b) illustrates this cycle. Since diagonalizing the $2^\ell$-dimensional reduced state is intractable at large $\ell$, we evaluate covariance upper bounds $U_{\mathrm{rev}}(t)$ on $D_{\mathrm{rev}}(t)$ and, up to an exponentially small parity correction $\kappa_\ell$, $U_{\mathrm{eq}}(t)$ on $D_{\mathrm{eq}}(t)$ (SM, Secs.~S2 and~S6). To confirm departure when upper bounds stay nonzero, we also plot a wave-packet occupation shift $\widetilde{\delta N}(t)$ relative to the Gaussian GGE, whose change $|\widetilde{\delta N}(t) - \widetilde{\delta N}(0)|$ lower-bounds $D_{\mathrm{rev}}(t)$. Between pulses, the bound gives $D_{\mathrm{eq}}(T/4) < 4\times 10^{-5}$ while $\widetilde{\delta N} \approx 0$ keeps $D_{\mathrm{rev}}$ nonzero; near $T/2$, $\widetilde{\delta N}$ flips sign as $U_{\mathrm{eq}}$ spikes, marking inversion; at $T$, $\widetilde{\delta N}$ recovers its sign as $U_{\mathrm{rev}}$ drops near zero.

{\it Spatial resolution of global nonreturn}---Establishing revival required only the upper bound~\eqref{eq:revival_bound}. We now consider binary discrimination between the prepared and returned states on a connected interval $A$, where finding the length $\ell$ needed to detect global nonreturn requires matching upper and lower bounds. Because the mismatch between $\ket{\Psi(0)}$ and $\ket{\Psi(T)}$ resides around $k_c$, by Fourier duality their two-point fermion correlation contrast is localized on $w \equiv k_c^{-1} \ll \xi$ (SM, Sec.~S3 and Fig.~S1). Yet $w$ fixes only its spatial range, not its distinguishability. With loss density $\Lambda(T)/L$, a width-$w$ interval carries only a vanishing signal $w\Lambda(T)/L \asymp (L/\xi^3)^{4/3} \to 0$. Detecting global nonreturn thus requires growing $A$ far beyond $w$ until the accumulated signal $\chi \equiv \ell\Lambda(T)/L = \ell/b_L$ reaches order unity, defining the subextensive discrimination length
\begin{equation}
    b_L \equiv \frac{L}{\Lambda(T)} \sim \frac{4608\,\xi^4}{L},
    \label{eq:bL_main}
\end{equation}
and the four-scale hierarchy $w \ll \xi \ll b_L \ll L$.

For pure states, squared fidelity $F_U$ equals affinity $\mathcal{A}$ and fixes $D = \sqrt{1 - F_U}$, whereas neither equality holds generally for mixed states. For $\rho = \rho_A(T)$ and $\sigma = \rho_A(0)$, we bracket $\mathcal{A} \equiv \Tr(\sqrt{\rho}\sqrt{\sigma})$, squared Uhlmann fidelity $F_U \equiv \|\sqrt{\rho}\sqrt{\sigma}\|_1^2$, and the quantum Chernoff exponent $C_Q$ (optimal error-decay rate over $n \to \infty$ copies~\cite{Audenaert2007,Calsamiglia2008}), obeying $-\ln\mathcal{A} \le C_Q \le -\ln F_U$~\cite{Audenaert2007,Watrous2018} (SM, Theorem~S3.1). Canonical auxiliary-mode purification turns the regional contrast into a lower bound on $-\ln\mathcal{A}$, while the environment-rotated purification of Eq.~\eqref{eq:revival_bound} upper-bounds $-\ln F_U$; for $\ell \gg w$, boundary terms vanish and both bounds approach $\chi$, giving $-\ln\mathcal{A} \sim C_Q \sim -\ln F_U \sim \chi$. When $\mathcal{A}$ and $F_U$ share a limit in $(0, 1)$, $D_A$ approaches the pure-state bound independently of dimension, giving (SM, Lemma~S3.2 and Theorem~S3.3)
\begin{equation}
    D_A \to \sqrt{1 - \ee^{-c}}\;(\chi \to c > 0), \quad
    C_Q \sim \chi\;(\ell \gg w),
    \label{eq:exact_crossover_main}
\end{equation}
where $D_A \equiv D_{\mathrm{rev}}(T)$. Complete single-copy revival holds if and only if $\chi \to 0$ ($D_A \to 0$), whereas $\chi \to \infty$ gives asymptotically perfect discrimination ($D_A \to 1$).

Equations~\eqref{eq:bL_main} and~\eqref{eq:exact_crossover_main} unify mesoscopic revival and global orthogonality in one crossover. For $L \asymp \xi^x$ and $\ell \asymp \xi^y$ ($2 < x < 3$) in Fig.~\ref{fig:linear_and_resolution}(c), $\ell \asymp b_L$ is the line $y = 4 - x$, separating revival below it (enclosing $y = 1$) from asymptotically perfect discrimination above it within $y < x$. Unlike low-energy conformal eigenstates, where $\ell/L$ sets the scaling variable at fixed state labels~\cite{ZhangRuggieroCalabrese2019PRL}, dynamical nonreturn depends on $\ell/b_L$ and becomes detectable even as $\ell/L \to 0$. Figure~\ref{fig:linear_and_resolution}(d) tests this weak-signal exponent matching on five finite rings ($L/\xi^2 \ge 4$, $L/\xi^3 \le 0.421$). Across all $44$ intervals, $-\ln\mathcal{A}/\chi \le C_Q/\chi \le -\ln F_U/\chi$ holds, with all three ratios suppressed at small $\ell/w$ (consistent with finite-width effects) and lying near unity across the tested $\ell/w \ge 20$ intervals (SM, Sec.~S6 and Fig.~S1).

On a KZ-scale region ($\ell \asymp \xi \ll b_L$), $D_A \to 0$ leaves open whether the global mismatch is absent from $\rho_A(T)$ or merely diluted below single-copy resolution. To separate erasure from dilution, compare $\rho_A(T)^{\otimes n}$ and $\rho_A(0)^{\otimes n}$ on a KZ-scale interval $A$ across $n$ independent copies. Because affinity and squared fidelity multiply across copies, their logarithms add to $n\chi = n\ell/b_L$, yielding the same crossover $D_n \equiv D(\rho_A(T)^{\otimes n}, \rho_A(0)^{\otimes n}) \to \sqrt{1 - \ee^{-c}}$ as $n\chi \to c > 0$ (SM, Sec.~S3). Region length $\ell$ and copy number $n$ thus trade off through $n\ell/b_L$, showing that the mismatch survives in $\rho_A(T)$ with per-site discrimination exponent $b_L^{-1} \to 0$. For equal priors, optimal joint discrimination achieves error $\epsilon \in (0, 1/2)$ with a minimum of $n_{\mathrm{crit}} \sim -\ln[4\epsilon(1 - \epsilon)]\,b_L/\ell$ copies, recovering the pure-state prefactor despite mixed reduced states~\cite{Cheng2025}, while $D_n \to 1$ requires $n\ell \gg b_L$. Attaining $C_Q$ can require collective measurements across copies~\cite{Audenaert2007,Calsamiglia2008}. Here, however, its leading value needs no cross-copy entanglement. Because the mismatch is localized on $w \ll \ell$ and the dephasing band is nearly empty in $\ket{\Psi(0)}$, a single-copy regional Gaussian measurement on $A$ suppresses the prepared-state background and turns the phase mismatch of $\rho_A(T)$ into occupation contrast. Independent occupation counting thus attains the leading Chernoff exponent ($C_{\mathrm{G}}/C_Q \to 1$, $C_Q \sim \ell/b_L$) for $\xi \lesssim \ell \lesssim b_L$ (SM, Theorem~S3.5), though matching $(1 - D_n)/2$ at $n\chi \to c$ remains open.

\begin{figure}[t]
\centering
\includegraphics[width=1\columnwidth]{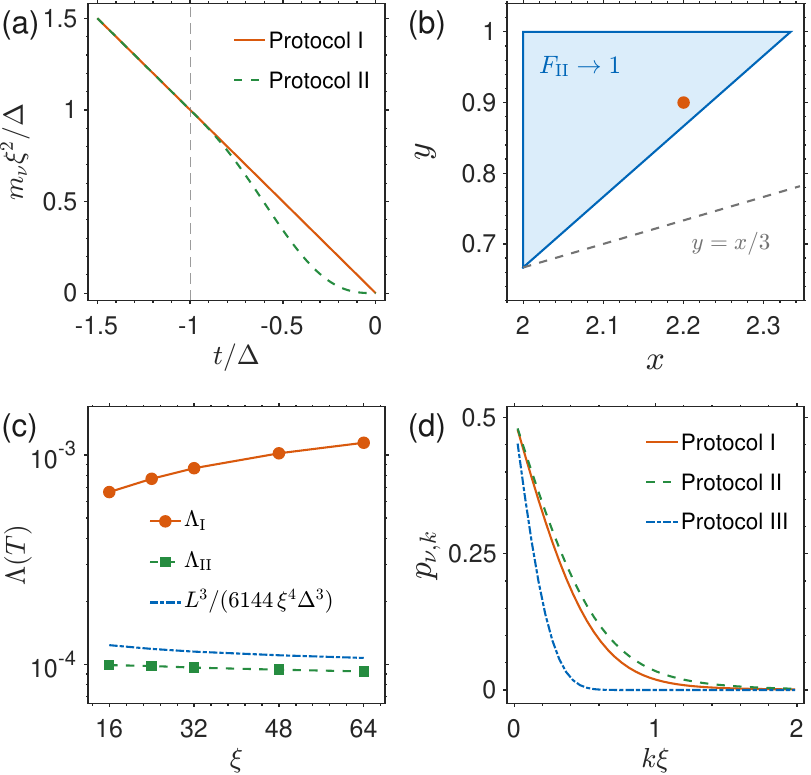}
\caption{Selective restoration of global recurrence ($m_i = 1$).
(a) Dimensionless detuning $m_\nu\xi^2/\Delta$, where Protocol~II matches Protocol~I in value, slope, and curvature at $t = -\Delta$ and ends at criticality with zero slope and curvature.
(b) Recovery and core-preservation window ($2 < x < 7/3$, $x - 4/3 < y < 1$, shaded) for $L \asymp \xi^x$, $\Delta \asymp \xi^y$, with $y = x/3$ ($\Delta \asymp w$) and scan point $(11/5, 9/10)$ for (c).
(c) Full-grid return losses for Protocols~I and II along even $L \simeq \xi^{11/5}$, $\Delta = \xi^{9/10}$ versus $L^3/(6144\,\xi^4\Delta^3)$.
(d) Core occupations at $L = 2^{11}$, $\xi = 16$ for Protocols~I, II ($\Delta = 12$), and III (full-ramp smoothing).}
\label{fig:control}
\end{figure}

{\it Selective restoration of global recurrence}---The momentum separation $\xi^{-1} \ll k_c$ implies separated response times, since dephasing modes oscillate rapidly on scale $w = k_c^{-1}$ while slow KZ modes evolve on scale $\xi \gg w$. Can this timescale gap restore global recurrence ($F(T) \to 1$) while preserving mesoscopic states at all waiting times? First, the KZ modes impose an intrinsic ceiling, because the $\asymp L/\xi$ excited core modes each incur a cubic phase error $\asymp L/\xi^3$ at $T$, summing to $\Lambda_{\mathrm{core}} \asymp (L/\xi)(L/\xi^3)^2 = L^3/\xi^7$ (SM, Sec.~S2). Even without a tail, any independent-pair preparation retaining nonvanishing $p_k(1 - p_k)$ on a fixed KZ subband inherits this loss, restricting full recovery at $T$ to $L \ll \xi^{7/3}$.

Within $\xi^2 \ll L \ll \xi^{7/3}$, we keep the ramp linear until $t = -\Delta$ and round off only the brief final layer $t \in [-\Delta, 0]$ as $m_{\mathrm{II}}(t) = (\Delta/\xi^2)P_5(-t/\Delta)$ (Protocol~II), where $P_5(v) = 6v^3 - 8v^4 + 3v^5$ ($v = -t/\Delta \in [0, 1]$) is the minimal-degree monotone polynomial whose value, slope, and curvature vanish at $t = 0$ and join the linear ramp smoothly ($C^2$) at $t = -\Delta$ [Fig.~\ref{fig:control}(a)]. Unlike smooth-ramp, defect-mitigation, and boundary-cancellation controls targeting preparation errors~\cite{PuskarovSchuricht2016,Kou2026,Lidar2009,Wiebe2012,ElgartHagedorn2012,CamposVenutiLidar2018,Cohen2026}, this terminal layer attenuates the loss-dominating modes while leaving KZ-scale dynamics asymptotically unchanged.

Choosing $w \ll \Delta \ll \xi$ separates the layer's action on the two bands. Because its effect on slow KZ modes vanishes as $\Delta/\xi \to 0$, Protocol~II preserves the reduced state of every KZ-scale interval at all individual waiting times, $\sup_{t\ge 0} D(\rho_A^{\mathrm{I}}(t), \rho_A^{\mathrm{II}}(t)) \to 0$ (SM, Sec.~S4). Since the critical pair gap is of order $k$, a layer with $\Delta \gg w$ spans many oscillations of the loss-dominating modes, filtering the tail and shifting residual loss to $k \asymp \Delta^{-1}$, where cubic dephasing is weak. For any fixed admissible $C^4$ profile $f$ obeying these $C^2$ constraints (SM, Sec.~S4), smoothing the velocity drop over $[-\Delta, 0]$ multiplies the $k^{-4}$ tail at leading order by the squared Fourier transform of $f''$ at phase $4k\Delta$. Multiplying by $\sin^2(Lk^3/24) \propto k^6$ leaves $k^2$; rescaling $k^2\,\dd k$ to $4k\Delta$ (giving $\Delta^{-3}$) and applying Parseval's identity with $f''(0) = f''(1) = 0$ yields the integrated squared third derivative (jerk) of $f$ across $L \gg \xi^2$ and $w \ll \Delta \ll \xi$ (SM, Theorem~S4.1),
\begin{equation}
    \Lambda_f(T) \sim \frac{L^3}{1179648\,\xi^4\Delta^3}\int_0^1 [f'''(v)]^2\,\dd v.
    \label{eq:minimum_jerk_main}
\end{equation}
The minimum-jerk functional~\cite{FlashHogan1985,Cicali2025} thus emerges from microscopic lattice recurrence rather than an imposed cost. Since $P_5^{(6)} = 0$, three integrations by parts show that $P_5$ uniquely minimizes the leading loss coefficient in Eq.~\eqref{eq:minimum_jerk_main} [giving $\Lambda_{\mathrm{II}}(T) \sim L^3/(6144\,\xi^4\Delta^3)$] among fixed admissible profiles at the same duration. Across $\xi^2 \ll L \ll \xi^3$ with $\Delta \ll \xi$, global recurrence is restored if and only if $\Delta \gg L/\xi^{4/3}$ (SM, Theorem~S4.1), compatible with $\Delta \ll \xi$ precisely for $\xi^2 \ll L \ll \xi^{7/3}$. Within this recovery window, Protocols~I and~II are asymptotically indistinguishable under all single-copy, single-time measurements on KZ-scale intervals, yet yield opposite global limits ($F_{\mathrm{I}}(T) \to 0$ versus $F_{\mathrm{II}}(T) \to 1$).

Figure~\ref{fig:control}(b)--(d) supports these results. Panel~(b) maps the recovery window for $L \asymp \xi^x$ and $\Delta \asymp \xi^y$, bounded above by preserving KZ modes ($y < 1$) and below by suppressing global loss ($y > x - 4/3$, above $y = x/3$); the two conditions conflict at $L \asymp \xi^{7/3}$. Along the scan in panel~(c), $\Lambda_{\mathrm{I}}(T)$ grows with $\xi$, whereas $\Lambda_{\mathrm{II}}(T)$ is roughly an order of magnitude smaller, decreases, and approaches $L^3/(6144\,\xi^4\Delta^3)$, consistent with Eqs.~\eqref{eq:lambda_I_main} and~\eqref{eq:minimum_jerk_main}. Panel~(d) contrasts Protocol~II with full-ramp smoothing [Protocol~III, $m_{\mathrm{III}}(t) = m_i P_5(-t/\tau)$], whose cubic approach shifts KZ length scaling from $\tau^{1/2}$ to $\tau^{3/4}$~\cite{Sen2008} and alters the KZ occupation spectrum; Protocol~II preserves KZ occupations, while full regional equivalence follows from SM, Sec.~S4.

The same mode-count competition extends beyond the cubic Ising chain. Under the independent-pair assumptions in SM, Sec.~S5, a linear low-momentum dispersion with leading nonlinearity $\propto k^r$ ($r > 1$) selects $k_c \propto L^{-1/r}$. Acting on an algebraic tail $p_k \propto \xi^{-\beta} k^{-\beta}$ ($1 < \beta < 2r + 1$), multiplying the mode count $\propto L k_c$ by the tail weight at $k \asymp k_c$ yields $\Lambda(T) \propto \xi^{-\beta} L^{1+(\beta-1)/r}$ (SM, Theorem~S5.1). Combined with Eq.~\eqref{eq:revival_bound}, mesoscopic revival and global orthogonality coexist across $\xi^{\beta r/(r+\beta-1)} \ll L \ll \xi^r$ (where $\Lambda(T) \to \infty$ yet $\xi\Lambda(T)/L \to 0$). On the critical anisotropic XY ring (with $\xi$ replaced by $\xi_\gamma$ in SM, Sec.~S5.2), a linear ramp preserves $\beta = 4$, while tuning the anisotropy to $\gamma_* = \sqrt{3}/2$ cancels the cubic term and leaves quintic scaling ($r = 5$)~\cite{Yoshinaga2021}, reducing the $L$ exponent from $2$ to $8/5$ and shifting the coexistence window from $\xi_\gamma^2 \ll L \ll \xi_\gamma^3$ to $\xi_\gamma^{5/2} \ll L \ll \xi_\gamma^5$, raising the orthogonality threshold while extending the revival ceiling (SM, Secs.~S5 and~S6; Fig.~S2).

{\it Discussion}---Our results separate the excitations governing local critical dynamics from those controlling global return. After a slow linear ramp, KZ-scale modes dominate the excitation count and rephase cleanly at the ballistic revival time, restoring connected KZ-scale intervals. Halting the ramp at finite rate leaves a weak high-momentum tail that dephases under nonlinear dispersion; each tail mode contributes little alone, yet summing across the ring drives the global overlap to zero while the loss per KZ length vanishes. This scale separation also unifies detection and control. Because the mismatch carries vanishing per-site exponent $b_L^{-1}$, single-copy KZ-scale probes cannot detect it asymptotically, while enlarging the region to $b_L$ or repeating the protocol proportionally many times recovers the pure-state limiting crossover. Conversely, because tail modes have larger gaps and faster response than KZ modes, brief terminal smoothing within the recovery window restores global recurrence without altering asymptotic single-time mesoscopic evolution. Our proofs assume free-fermion dynamics, pure initial states, and single-time connected-interval probes; extending them to interactions, thermal states, decoherence (SM, Sec.~S5), disjoint regions, and multitime probes~\cite{Pollock2018} remains open.

\begin{acknowledgments}
This work was supported by the Shanghai Science and Technology Project (No.~24LZ1401600).
\end{acknowledgments}

\bibliography{Refs}

\begin{thebibliography}{64}%
\makeatletter
\providecommand \@ifxundefined [1]{%
 \@ifx{#1\undefined}
}%
\providecommand \@ifnum [1]{%
 \ifnum #1\expandafter \@firstoftwo
 \else \expandafter \@secondoftwo
 \fi
}%
\providecommand \@ifx [1]{%
 \ifx #1\expandafter \@firstoftwo
 \else \expandafter \@secondoftwo
 \fi
}%
\providecommand \natexlab [1]{#1}%
\providecommand \enquote  [1]{``#1''}%
\providecommand \bibnamefont  [1]{#1}%
\providecommand \bibfnamefont [1]{#1}%
\providecommand \citenamefont [1]{#1}%
\providecommand \href@noop [0]{\@secondoftwo}%
\providecommand \href [0]{\begingroup \@sanitize@url \@href}%
\providecommand \@href[1]{\@@startlink{#1}\@@href}%
\providecommand \@@href[1]{\endgroup#1\@@endlink}%
\providecommand \@sanitize@url [0]{\catcode `\\12\catcode `\$12\catcode
  `\&12\catcode `\#12\catcode `\^12\catcode `\_12\catcode `\%12\relax}%
\providecommand \@@startlink[1]{}%
\providecommand \@@endlink[0]{}%
\providecommand \url  [0]{\begingroup\@sanitize@url \@url }%
\providecommand \@url [1]{\endgroup\@href {#1}{\urlprefix }}%
\providecommand \urlprefix  [0]{URL }%
\providecommand \Eprint [0]{\href }%
\providecommand \doibase [0]{https://doi.org/}%
\providecommand \selectlanguage [0]{\@gobble}%
\providecommand \bibinfo  [0]{\@secondoftwo}%
\providecommand \bibfield  [0]{\@secondoftwo}%
\providecommand \translation [1]{[#1]}%
\providecommand \BibitemOpen [0]{}%
\providecommand \bibitemStop [0]{}%
\providecommand \bibitemNoStop [0]{.\EOS\space}%
\providecommand \EOS [0]{\spacefactor3000\relax}%
\providecommand \BibitemShut  [1]{\csname bibitem#1\endcsname}%
\let\auto@bib@innerbib\@empty
\bibitem [{\citenamefont {Polkovnikov}\ \emph {et~al.}(2011)\citenamefont
  {Polkovnikov}, \citenamefont {Sengupta}, \citenamefont {Silva},\ and\
  \citenamefont {Vengalattore}}]{Polkovnikov2011}%
  \BibitemOpen
  \bibfield  {author} {\bibinfo {author} {\bibfnamefont {A.}~\bibnamefont
  {Polkovnikov}}, \bibinfo {author} {\bibfnamefont {K.}~\bibnamefont
  {Sengupta}}, \bibinfo {author} {\bibfnamefont {A.}~\bibnamefont {Silva}},\
  and\ \bibinfo {author} {\bibfnamefont {M.}~\bibnamefont {Vengalattore}},\
  }\bibfield  {title} {\bibinfo {title} {Colloquium: Nonequilibrium dynamics of
  closed interacting quantum systems},\ }\href
  {https://doi.org/10.1103/RevModPhys.83.863} {\bibfield  {journal} {\bibinfo
  {journal} {Rev. Mod. Phys.}\ }\textbf {\bibinfo {volume} {83}},\ \bibinfo
  {pages} {863} (\bibinfo {year} {2011})}\BibitemShut {NoStop}%
\bibitem [{\citenamefont {Gogolin}\ and\ \citenamefont
  {Eisert}(2016)}]{GogolinEisert2016}%
  \BibitemOpen
  \bibfield  {author} {\bibinfo {author} {\bibfnamefont {C.}~\bibnamefont
  {Gogolin}}\ and\ \bibinfo {author} {\bibfnamefont {J.}~\bibnamefont
  {Eisert}},\ }\bibfield  {title} {\bibinfo {title} {Equilibration,
  thermalisation, and the emergence of statistical mechanics in closed quantum
  systems},\ }\href {https://doi.org/10.1088/0034-4885/79/5/056001} {\bibfield
  {journal} {\bibinfo  {journal} {Rep. Prog. Phys.}\ }\textbf {\bibinfo
  {volume} {79}},\ \bibinfo {pages} {056001} (\bibinfo {year}
  {2016})}\BibitemShut {NoStop}%
\bibitem [{\citenamefont {Dziarmaga}(2010)}]{Dziarmaga2010}%
  \BibitemOpen
  \bibfield  {author} {\bibinfo {author} {\bibfnamefont {J.}~\bibnamefont
  {Dziarmaga}},\ }\bibfield  {title} {\bibinfo {title} {Dynamics of a quantum
  phase transition and relaxation to a steady state},\ }\href
  {https://doi.org/10.1080/00018732.2010.514702} {\bibfield  {journal}
  {\bibinfo  {journal} {Adv. Phys.}\ }\textbf {\bibinfo {volume} {59}},\
  \bibinfo {pages} {1063} (\bibinfo {year} {2010})}\BibitemShut {NoStop}%
\bibitem [{\citenamefont {Rigol}\ \emph {et~al.}(2007)\citenamefont {Rigol},
  \citenamefont {Dunjko}, \citenamefont {Yurovsky},\ and\ \citenamefont
  {Olshanii}}]{Rigol2007}%
  \BibitemOpen
  \bibfield  {author} {\bibinfo {author} {\bibfnamefont {M.}~\bibnamefont
  {Rigol}}, \bibinfo {author} {\bibfnamefont {V.}~\bibnamefont {Dunjko}},
  \bibinfo {author} {\bibfnamefont {V.}~\bibnamefont {Yurovsky}},\ and\
  \bibinfo {author} {\bibfnamefont {M.}~\bibnamefont {Olshanii}},\ }\bibfield
  {title} {\bibinfo {title} {Relaxation in a completely integrable many-body
  quantum system: An ab initio study of the dynamics of the highly excited
  states of {1D} lattice hard-core bosons},\ }\href
  {https://doi.org/10.1103/PhysRevLett.98.050405} {\bibfield  {journal}
  {\bibinfo  {journal} {Phys. Rev. Lett.}\ }\textbf {\bibinfo {volume} {98}},\
  \bibinfo {pages} {050405} (\bibinfo {year} {2007})}\BibitemShut {NoStop}%
\bibitem [{\citenamefont {Linden}\ \emph {et~al.}(2009)\citenamefont {Linden},
  \citenamefont {Popescu}, \citenamefont {Short},\ and\ \citenamefont
  {Winter}}]{Linden2009}%
  \BibitemOpen
  \bibfield  {author} {\bibinfo {author} {\bibfnamefont {N.}~\bibnamefont
  {Linden}}, \bibinfo {author} {\bibfnamefont {S.}~\bibnamefont {Popescu}},
  \bibinfo {author} {\bibfnamefont {A.~J.}\ \bibnamefont {Short}},\ and\
  \bibinfo {author} {\bibfnamefont {A.}~\bibnamefont {Winter}},\ }\bibfield
  {title} {\bibinfo {title} {Quantum mechanical evolution towards thermal
  equilibrium},\ }\href {https://doi.org/10.1103/PhysRevE.79.061103} {\bibfield
   {journal} {\bibinfo  {journal} {Phys. Rev. E}\ }\textbf {\bibinfo {volume}
  {79}},\ \bibinfo {pages} {061103} (\bibinfo {year} {2009})}\BibitemShut
  {NoStop}%
\bibitem [{\citenamefont {Calabrese}\ \emph {et~al.}(2011)\citenamefont
  {Calabrese}, \citenamefont {Essler},\ and\ \citenamefont
  {Fagotti}}]{CalabreseEsslerFagotti2011}%
  \BibitemOpen
  \bibfield  {author} {\bibinfo {author} {\bibfnamefont {P.}~\bibnamefont
  {Calabrese}}, \bibinfo {author} {\bibfnamefont {F.~H.~L.}\ \bibnamefont
  {Essler}},\ and\ \bibinfo {author} {\bibfnamefont {M.}~\bibnamefont
  {Fagotti}},\ }\bibfield  {title} {\bibinfo {title} {Quantum quench in the
  transverse-field {Ising} chain},\ }\href
  {https://doi.org/10.1103/PhysRevLett.106.227203} {\bibfield  {journal}
  {\bibinfo  {journal} {Phys. Rev. Lett.}\ }\textbf {\bibinfo {volume} {106}},\
  \bibinfo {pages} {227203} (\bibinfo {year} {2011})}\BibitemShut {NoStop}%
\bibitem [{\citenamefont {Calabrese}\ \emph
  {et~al.}(2012{\natexlab{a}})\citenamefont {Calabrese}, \citenamefont
  {Essler},\ and\ \citenamefont {Fagotti}}]{CalabreseEsslerFagotti2012a}%
  \BibitemOpen
  \bibfield  {author} {\bibinfo {author} {\bibfnamefont {P.}~\bibnamefont
  {Calabrese}}, \bibinfo {author} {\bibfnamefont {F.~H.~L.}\ \bibnamefont
  {Essler}},\ and\ \bibinfo {author} {\bibfnamefont {M.}~\bibnamefont
  {Fagotti}},\ }\bibfield  {title} {\bibinfo {title} {Quantum quench in the
  transverse field {Ising} chain: {I}. time evolution of order parameter
  correlators},\ }\href {https://doi.org/10.1088/1742-5468/2012/07/P07016}
  {\bibfield  {journal} {\bibinfo  {journal} {J. Stat. Mech.: Theory Exp.}\
  }\textbf {\bibinfo {volume} {2012}}\bibinfo  {number} { (7)},\ \bibinfo
  {pages} {P07016}}\BibitemShut {NoStop}%
\bibitem [{\citenamefont {Calabrese}\ \emph
  {et~al.}(2012{\natexlab{b}})\citenamefont {Calabrese}, \citenamefont
  {Essler},\ and\ \citenamefont {Fagotti}}]{CalabreseEsslerFagotti2012b}%
  \BibitemOpen
\bibfield  {number} {  }\bibfield  {author} {\bibinfo {author} {\bibfnamefont
  {P.}~\bibnamefont {Calabrese}}, \bibinfo {author} {\bibfnamefont {F.~H.~L.}\
  \bibnamefont {Essler}},\ and\ \bibinfo {author} {\bibfnamefont
  {M.}~\bibnamefont {Fagotti}},\ }\bibfield  {title} {\bibinfo {title} {Quantum
  quenches in the transverse field {Ising} chain: {II}. stationary state
  properties},\ }\href {https://doi.org/10.1088/1742-5468/2012/07/P07022}
  {\bibfield  {journal} {\bibinfo  {journal} {J. Stat. Mech.: Theory Exp.}\
  }\textbf {\bibinfo {volume} {2012}}\bibinfo  {number} { (7)},\ \bibinfo
  {pages} {P07022}}\BibitemShut {NoStop}%
\bibitem [{\citenamefont {Essler}\ and\ \citenamefont
  {Fagotti}(2016)}]{EsslerFagotti2016}%
  \BibitemOpen
\bibfield  {number} {  }\bibfield  {author} {\bibinfo {author} {\bibfnamefont
  {F.~H.~L.}\ \bibnamefont {Essler}}\ and\ \bibinfo {author} {\bibfnamefont
  {M.}~\bibnamefont {Fagotti}},\ }\bibfield  {title} {\bibinfo {title} {Quench
  dynamics and relaxation in isolated integrable quantum spin chains},\ }\href
  {https://doi.org/10.1088/1742-5468/2016/06/064002} {\bibfield  {journal}
  {\bibinfo  {journal} {J. Stat. Mech.: Theory Exp.}\ }\textbf {\bibinfo
  {volume} {2016}}\bibinfo  {number} { (6)},\ \bibinfo {pages}
  {064002}}\BibitemShut {NoStop}%
\bibitem [{\citenamefont {H{\"a}pp{\"o}l{\"a}}\ \emph
  {et~al.}(2012)\citenamefont {H{\"a}pp{\"o}l{\"a}}, \citenamefont
  {Hal{\'a}sz},\ and\ \citenamefont {Hamma}}]{Happola2012}%
  \BibitemOpen
\bibfield  {number} {  }\bibfield  {author} {\bibinfo {author} {\bibfnamefont
  {J.}~\bibnamefont {H{\"a}pp{\"o}l{\"a}}}, \bibinfo {author} {\bibfnamefont
  {G.~B.}\ \bibnamefont {Hal{\'a}sz}},\ and\ \bibinfo {author} {\bibfnamefont
  {A.}~\bibnamefont {Hamma}},\ }\bibfield  {title} {\bibinfo {title}
  {Universality and robustness of revivals in the transverse field {XY}
  model},\ }\href {https://doi.org/10.1103/PhysRevA.85.032114} {\bibfield
  {journal} {\bibinfo  {journal} {Phys. Rev. A}\ }\textbf {\bibinfo {volume}
  {85}},\ \bibinfo {pages} {032114} (\bibinfo {year} {2012})}\BibitemShut
  {NoStop}%
\bibitem [{\citenamefont {Bla{\ss}}\ \emph {et~al.}(2012)\citenamefont
  {Bla{\ss}}, \citenamefont {Rieger},\ and\ \citenamefont
  {Igl{\'o}i}}]{Blass2012}%
  \BibitemOpen
  \bibfield  {author} {\bibinfo {author} {\bibfnamefont {B.}~\bibnamefont
  {Bla{\ss}}}, \bibinfo {author} {\bibfnamefont {H.}~\bibnamefont {Rieger}},\
  and\ \bibinfo {author} {\bibfnamefont {F.}~\bibnamefont {Igl{\'o}i}},\
  }\bibfield  {title} {\bibinfo {title} {Quantum relaxation and finite-size
  effects in the {XY} chain in a transverse field after global quenches},\
  }\href {https://doi.org/10.1209/0295-5075/99/30004} {\bibfield  {journal}
  {\bibinfo  {journal} {EPL}\ }\textbf {\bibinfo {volume} {99}},\ \bibinfo
  {pages} {30004} (\bibinfo {year} {2012})}\BibitemShut {NoStop}%
\bibitem [{\citenamefont {Cardy}(2014)}]{Cardy2014}%
  \BibitemOpen
  \bibfield  {author} {\bibinfo {author} {\bibfnamefont {J.}~\bibnamefont
  {Cardy}},\ }\bibfield  {title} {\bibinfo {title} {Thermalization and revivals
  after a quantum quench in conformal field theory},\ }\href
  {https://doi.org/10.1103/PhysRevLett.112.220401} {\bibfield  {journal}
  {\bibinfo  {journal} {Phys. Rev. Lett.}\ }\textbf {\bibinfo {volume} {112}},\
  \bibinfo {pages} {220401} (\bibinfo {year} {2014})}\BibitemShut {NoStop}%
\bibitem [{\citenamefont {Najafi}\ and\ \citenamefont
  {Rajabpour}(2017)}]{NajafiRajabpour2017}%
  \BibitemOpen
  \bibfield  {author} {\bibinfo {author} {\bibfnamefont {K.}~\bibnamefont
  {Najafi}}\ and\ \bibinfo {author} {\bibfnamefont {M.~A.}\ \bibnamefont
  {Rajabpour}},\ }\bibfield  {title} {\bibinfo {title} {On the possibility of
  complete revivals after quantum quenches to a critical point},\ }\href
  {https://doi.org/10.1103/PhysRevB.96.014305} {\bibfield  {journal} {\bibinfo
  {journal} {Phys. Rev. B}\ }\textbf {\bibinfo {volume} {96}},\ \bibinfo
  {pages} {014305} (\bibinfo {year} {2017})}\BibitemShut {NoStop}%
\bibitem [{\citenamefont {Bia{\l}o{\'n}czyk}\ and\ \citenamefont
  {Damski}(2018)}]{BialonczykDamski2018}%
  \BibitemOpen
  \bibfield  {author} {\bibinfo {author} {\bibfnamefont {M.}~\bibnamefont
  {Bia{\l}o{\'n}czyk}}\ and\ \bibinfo {author} {\bibfnamefont {B.}~\bibnamefont
  {Damski}},\ }\bibfield  {title} {\bibinfo {title} {One-half of the
  {Kibble--Zurek} quench followed by free evolution},\ }\href
  {https://doi.org/10.1088/1742-5468/aad3f2} {\bibfield  {journal} {\bibinfo
  {journal} {J. Stat. Mech.: Theory Exp.}\ }\textbf {\bibinfo {volume}
  {2018}}\bibinfo  {number} { (7)},\ \bibinfo {pages} {073105}}\BibitemShut
  {NoStop}%
\bibitem [{\citenamefont {Kibble}(1976)}]{Kibble1976}%
  \BibitemOpen
\bibfield  {number} {  }\bibfield  {author} {\bibinfo {author} {\bibfnamefont
  {T.~W.~B.}\ \bibnamefont {Kibble}},\ }\bibfield  {title} {\bibinfo {title}
  {Topology of cosmic domains and strings},\ }\href
  {https://doi.org/10.1088/0305-4470/9/8/029} {\bibfield  {journal} {\bibinfo
  {journal} {J. Phys. A: Math. Gen.}\ }\textbf {\bibinfo {volume} {9}},\
  \bibinfo {pages} {1387} (\bibinfo {year} {1976})}\BibitemShut {NoStop}%
\bibitem [{\citenamefont {Zurek}(1985)}]{Zurek1985}%
  \BibitemOpen
  \bibfield  {author} {\bibinfo {author} {\bibfnamefont {W.~H.}\ \bibnamefont
  {Zurek}},\ }\bibfield  {title} {\bibinfo {title} {Cosmological experiments in
  superfluid helium?},\ }\href {https://doi.org/10.1038/317505a0} {\bibfield
  {journal} {\bibinfo  {journal} {Nature}\ }\textbf {\bibinfo {volume} {317}},\
  \bibinfo {pages} {505} (\bibinfo {year} {1985})}\BibitemShut {NoStop}%
\bibitem [{\citenamefont {Zurek}\ \emph {et~al.}(2005)\citenamefont {Zurek},
  \citenamefont {Dorner},\ and\ \citenamefont
  {Zoller}}]{ZurekDornerZoller2005}%
  \BibitemOpen
  \bibfield  {author} {\bibinfo {author} {\bibfnamefont {W.~H.}\ \bibnamefont
  {Zurek}}, \bibinfo {author} {\bibfnamefont {U.}~\bibnamefont {Dorner}},\ and\
  \bibinfo {author} {\bibfnamefont {P.}~\bibnamefont {Zoller}},\ }\bibfield
  {title} {\bibinfo {title} {Dynamics of a quantum phase transition},\ }\href
  {https://doi.org/10.1103/PhysRevLett.95.105701} {\bibfield  {journal}
  {\bibinfo  {journal} {Phys. Rev. Lett.}\ }\textbf {\bibinfo {volume} {95}},\
  \bibinfo {pages} {105701} (\bibinfo {year} {2005})}\BibitemShut {NoStop}%
\bibitem [{\citenamefont {Polkovnikov}(2005)}]{Polkovnikov2005}%
  \BibitemOpen
  \bibfield  {author} {\bibinfo {author} {\bibfnamefont {A.}~\bibnamefont
  {Polkovnikov}},\ }\bibfield  {title} {\bibinfo {title} {Universal adiabatic
  dynamics in the vicinity of a quantum critical point},\ }\href
  {https://doi.org/10.1103/PhysRevB.72.161201} {\bibfield  {journal} {\bibinfo
  {journal} {Phys. Rev. B}\ }\textbf {\bibinfo {volume} {72}},\ \bibinfo
  {pages} {161201} (\bibinfo {year} {2005})}\BibitemShut {NoStop}%
\bibitem [{\citenamefont {Dziarmaga}(2005)}]{Dziarmaga2005}%
  \BibitemOpen
  \bibfield  {author} {\bibinfo {author} {\bibfnamefont {J.}~\bibnamefont
  {Dziarmaga}},\ }\bibfield  {title} {\bibinfo {title} {Dynamics of a quantum
  phase transition: Exact solution of the quantum {Ising} model},\ }\href
  {https://doi.org/10.1103/PhysRevLett.95.245701} {\bibfield  {journal}
  {\bibinfo  {journal} {Phys. Rev. Lett.}\ }\textbf {\bibinfo {volume} {95}},\
  \bibinfo {pages} {245701} (\bibinfo {year} {2005})}\BibitemShut {NoStop}%
\bibitem [{\citenamefont {Chandran}\ \emph {et~al.}(2012)\citenamefont
  {Chandran}, \citenamefont {Erez}, \citenamefont {Gubser},\ and\ \citenamefont
  {Sondhi}}]{Chandran2012}%
  \BibitemOpen
  \bibfield  {author} {\bibinfo {author} {\bibfnamefont {A.}~\bibnamefont
  {Chandran}}, \bibinfo {author} {\bibfnamefont {A.}~\bibnamefont {Erez}},
  \bibinfo {author} {\bibfnamefont {S.~S.}\ \bibnamefont {Gubser}},\ and\
  \bibinfo {author} {\bibfnamefont {S.~L.}\ \bibnamefont {Sondhi}},\ }\bibfield
   {title} {\bibinfo {title} {{Kibble--Zurek} problem: Universality and the
  scaling limit},\ }\href {https://doi.org/10.1103/PhysRevB.86.064304}
  {\bibfield  {journal} {\bibinfo  {journal} {Phys. Rev. B}\ }\textbf {\bibinfo
  {volume} {86}},\ \bibinfo {pages} {064304} (\bibinfo {year}
  {2012})}\BibitemShut {NoStop}%
\bibitem [{\citenamefont {Fuchs}\ and\ \citenamefont {{van de
  Graaf}}(1999)}]{FuchsVanDeGraaf1999}%
  \BibitemOpen
  \bibfield  {author} {\bibinfo {author} {\bibfnamefont {C.~A.}\ \bibnamefont
  {Fuchs}}\ and\ \bibinfo {author} {\bibfnamefont {J.}~\bibnamefont {{van de
  Graaf}}},\ }\bibfield  {title} {\bibinfo {title} {Cryptographic
  distinguishability measures for quantum-mechanical states},\ }\href
  {https://doi.org/10.1109/18.761271} {\bibfield  {journal} {\bibinfo
  {journal} {IEEE Trans. Inf. Theory}\ }\textbf {\bibinfo {volume} {45}},\
  \bibinfo {pages} {1216} (\bibinfo {year} {1999})}\BibitemShut {NoStop}%
\bibitem [{\citenamefont {Watrous}(2018)}]{Watrous2018}%
  \BibitemOpen
  \bibfield  {author} {\bibinfo {author} {\bibfnamefont {J.}~\bibnamefont
  {Watrous}},\ }\href {https://doi.org/10.1017/9781316848142} {\emph {\bibinfo
  {title} {The Theory of Quantum Information}}}\ (\bibinfo  {publisher}
  {Cambridge University Press},\ \bibinfo {address} {Cambridge},\ \bibinfo
  {year} {2018})\BibitemShut {NoStop}%
\bibitem [{\citenamefont {Rossini}\ and\ \citenamefont
  {Vicari}(2020)}]{RossiniVicari2020}%
  \BibitemOpen
  \bibfield  {author} {\bibinfo {author} {\bibfnamefont {D.}~\bibnamefont
  {Rossini}}\ and\ \bibinfo {author} {\bibfnamefont {E.}~\bibnamefont
  {Vicari}},\ }\bibfield  {title} {\bibinfo {title} {Dynamics after quenches in
  one-dimensional quantum {Ising}-like systems},\ }\href
  {https://doi.org/10.1103/PhysRevB.102.054444} {\bibfield  {journal} {\bibinfo
   {journal} {Phys. Rev. B}\ }\textbf {\bibinfo {volume} {102}},\ \bibinfo
  {pages} {054444} (\bibinfo {year} {2020})}\BibitemShut {NoStop}%
\bibitem [{\citenamefont {Pu{\v s}karov}\ and\ \citenamefont
  {Schuricht}(2016)}]{PuskarovSchuricht2016}%
  \BibitemOpen
  \bibfield  {author} {\bibinfo {author} {\bibfnamefont {T.}~\bibnamefont
  {Pu{\v s}karov}}\ and\ \bibinfo {author} {\bibfnamefont {D.}~\bibnamefont
  {Schuricht}},\ }\bibfield  {title} {\bibinfo {title} {Time evolution during
  and after finite-time quantum quenches in the transverse-field {Ising}
  chain},\ }\href {https://doi.org/10.21468/SciPostPhys.1.1.003} {\bibfield
  {journal} {\bibinfo  {journal} {SciPost Phys.}\ }\textbf {\bibinfo {volume}
  {1}},\ \bibinfo {pages} {003} (\bibinfo {year} {2016})}\BibitemShut {NoStop}%
\bibitem [{\citenamefont {Zheng}\ \emph {et~al.}(2026)\citenamefont {Zheng},
  \citenamefont {Liu}, \citenamefont {Lin}, \citenamefont {Zhang},\ and\
  \citenamefont {Chen}}]{Zheng2026}%
  \BibitemOpen
  \bibfield  {author} {\bibinfo {author} {\bibfnamefont {Z.-Y.}\ \bibnamefont
  {Zheng}}, \bibinfo {author} {\bibfnamefont {X.}~\bibnamefont {Liu}}, \bibinfo
  {author} {\bibfnamefont {S.}~\bibnamefont {Lin}}, \bibinfo {author}
  {\bibfnamefont {Y.}~\bibnamefont {Zhang}},\ and\ \bibinfo {author}
  {\bibfnamefont {S.}~\bibnamefont {Chen}},\ }\bibfield  {title} {\bibinfo
  {title} {{Loschmidt} echo zeros in finite-size quantum systems with linear
  quench},\ }\href {https://doi.org/10.1103/qc3w-s38g} {\bibfield  {journal}
  {\bibinfo  {journal} {Phys. Rev. B}\ }\textbf {\bibinfo {volume} {113}},\
  \bibinfo {pages} {L020301} (\bibinfo {year} {2026})}\BibitemShut {NoStop}%
\bibitem [{\citenamefont {Fagotti}\ and\ \citenamefont
  {Essler}(2013)}]{FagottiEssler2013}%
  \BibitemOpen
  \bibfield  {author} {\bibinfo {author} {\bibfnamefont {M.}~\bibnamefont
  {Fagotti}}\ and\ \bibinfo {author} {\bibfnamefont {F.~H.~L.}\ \bibnamefont
  {Essler}},\ }\bibfield  {title} {\bibinfo {title} {Reduced density matrix
  after a quantum quench},\ }\href {https://doi.org/10.1103/PhysRevB.87.245107}
  {\bibfield  {journal} {\bibinfo  {journal} {Phys. Rev. B}\ }\textbf {\bibinfo
  {volume} {87}},\ \bibinfo {pages} {245107} (\bibinfo {year}
  {2013})}\BibitemShut {NoStop}%
\bibitem [{\citenamefont {Parez}\ and\ \citenamefont
  {Alba}(2026)}]{ParezAlba2026}%
  \BibitemOpen
  \bibfield  {author} {\bibinfo {author} {\bibfnamefont {G.}~\bibnamefont
  {Parez}}\ and\ \bibinfo {author} {\bibfnamefont {V.}~\bibnamefont {Alba}},\
  }\bibfield  {title} {\bibinfo {title} {Reduced fidelities for free fermions
  out of equilibrium: From dynamical quantum phase transitions to {Mpemba}
  effect},\ }\href {https://doi.org/10.1088/1742-5468/ae3380} {\bibfield
  {journal} {\bibinfo  {journal} {J. Stat. Mech.: Theory Exp.}\ }\textbf
  {\bibinfo {volume} {2026}}\bibinfo  {number} { (1)},\ \bibinfo {pages}
  {013103}}\BibitemShut {NoStop}%
\bibitem [{\citenamefont {Zhang}\ \emph {et~al.}(2025)\citenamefont {Zhang},
  \citenamefont {Rajabpour}, \citenamefont {Heyl},\ and\ \citenamefont
  {Khasseh}}]{Zhang2025}%
  \BibitemOpen
\bibfield  {number} {  }\bibfield  {author} {\bibinfo {author} {\bibfnamefont
  {J.}~\bibnamefont {Zhang}}, \bibinfo {author} {\bibfnamefont {M.~A.}\
  \bibnamefont {Rajabpour}}, \bibinfo {author} {\bibfnamefont {M.}~\bibnamefont
  {Heyl}},\ and\ \bibinfo {author} {\bibfnamefont {R.}~\bibnamefont
  {Khasseh}},\ }\bibfield  {title} {\bibinfo {title} {Subsystem evolution speed
  as indicator of relaxation},\ }\href
  {https://doi.org/10.1103/PhysRevB.111.L140410} {\bibfield  {journal}
  {\bibinfo  {journal} {Phys. Rev. B}\ }\textbf {\bibinfo {volume} {111}},\
  \bibinfo {pages} {L140410} (\bibinfo {year} {2025})}\BibitemShut {NoStop}%
\bibitem [{\citenamefont {Diez}\ \emph {et~al.}(2010)\citenamefont {Diez},
  \citenamefont {Chancellor}, \citenamefont {Haas}, \citenamefont {{Campos
  Venuti}},\ and\ \citenamefont {Zanardi}}]{Diez2010}%
  \BibitemOpen
  \bibfield  {author} {\bibinfo {author} {\bibfnamefont {M.}~\bibnamefont
  {Diez}}, \bibinfo {author} {\bibfnamefont {N.}~\bibnamefont {Chancellor}},
  \bibinfo {author} {\bibfnamefont {S.}~\bibnamefont {Haas}}, \bibinfo {author}
  {\bibfnamefont {L.}~\bibnamefont {{Campos Venuti}}},\ and\ \bibinfo {author}
  {\bibfnamefont {P.}~\bibnamefont {Zanardi}},\ }\bibfield  {title} {\bibinfo
  {title} {Local quenches in frustrated quantum spin chains: Global versus
  subsystem equilibration},\ }\href
  {https://doi.org/10.1103/PhysRevA.82.032113} {\bibfield  {journal} {\bibinfo
  {journal} {Phys. Rev. A}\ }\textbf {\bibinfo {volume} {82}},\ \bibinfo
  {pages} {032113} (\bibinfo {year} {2010})}\BibitemShut {NoStop}%
\bibitem [{\citenamefont {Bhat}\ and\ \citenamefont
  {Bera}(2024)}]{BhatBera2024}%
  \BibitemOpen
  \bibfield  {author} {\bibinfo {author} {\bibfnamefont {R.~V.}\ \bibnamefont
  {Bhat}}\ and\ \bibinfo {author} {\bibfnamefont {S.}~\bibnamefont {Bera}},\
  }\bibfield  {title} {\bibinfo {title} {Distinguishing dynamical quantum
  criticality through local fidelity distances},\ }\href
  {https://doi.org/10.1103/PhysRevB.109.214313} {\bibfield  {journal} {\bibinfo
   {journal} {Phys. Rev. B}\ }\textbf {\bibinfo {volume} {109}},\ \bibinfo
  {pages} {214313} (\bibinfo {year} {2024})}\BibitemShut {NoStop}%
\bibitem [{\citenamefont {Zhang}\ \emph
  {et~al.}(2019{\natexlab{a}})\citenamefont {Zhang}, \citenamefont {Ruggiero},\
  and\ \citenamefont {Calabrese}}]{ZhangRuggieroCalabrese2019PRL}%
  \BibitemOpen
  \bibfield  {author} {\bibinfo {author} {\bibfnamefont {J.}~\bibnamefont
  {Zhang}}, \bibinfo {author} {\bibfnamefont {P.}~\bibnamefont {Ruggiero}},\
  and\ \bibinfo {author} {\bibfnamefont {P.}~\bibnamefont {Calabrese}},\
  }\bibfield  {title} {\bibinfo {title} {Subsystem trace distance in quantum
  field theory},\ }\href {https://doi.org/10.1103/PhysRevLett.122.141602}
  {\bibfield  {journal} {\bibinfo  {journal} {Phys. Rev. Lett.}\ }\textbf
  {\bibinfo {volume} {122}},\ \bibinfo {pages} {141602} (\bibinfo {year}
  {2019}{\natexlab{a}})}\BibitemShut {NoStop}%
\bibitem [{\citenamefont {Zhang}\ \emph
  {et~al.}(2019{\natexlab{b}})\citenamefont {Zhang}, \citenamefont {Ruggiero},\
  and\ \citenamefont {Calabrese}}]{ZhangRuggieroCalabrese2019JHEP}%
  \BibitemOpen
  \bibfield  {author} {\bibinfo {author} {\bibfnamefont {J.}~\bibnamefont
  {Zhang}}, \bibinfo {author} {\bibfnamefont {P.}~\bibnamefont {Ruggiero}},\
  and\ \bibinfo {author} {\bibfnamefont {P.}~\bibnamefont {Calabrese}},\
  }\bibfield  {title} {\bibinfo {title} {Subsystem trace distance in low-lying
  states of $(1+1)$-dimensional conformal field theories},\ }\href
  {https://doi.org/10.1007/JHEP10(2019)181} {\bibfield  {journal} {\bibinfo
  {journal} {JHEP}\ }\textbf {\bibinfo {volume} {2019}}\bibinfo  {number} {
  (10)},\ \bibinfo {pages} {181}}\BibitemShut {NoStop}%
\bibitem [{\citenamefont {Zhang}\ and\ \citenamefont
  {Calabrese}(2020)}]{ZhangCalabrese2020}%
  \BibitemOpen
\bibfield  {number} {  }\bibfield  {author} {\bibinfo {author} {\bibfnamefont
  {J.}~\bibnamefont {Zhang}}\ and\ \bibinfo {author} {\bibfnamefont
  {P.}~\bibnamefont {Calabrese}},\ }\bibfield  {title} {\bibinfo {title}
  {Subsystem distance after a local operator quench},\ }\href
  {https://doi.org/10.1007/JHEP02(2020)056} {\bibfield  {journal} {\bibinfo
  {journal} {JHEP}\ }\textbf {\bibinfo {volume} {2020}}\bibinfo  {number} {
  (2)},\ \bibinfo {pages} {056}}\BibitemShut {NoStop}%
\bibitem [{\citenamefont {Mosonyi}\ \emph {et~al.}(2008)\citenamefont
  {Mosonyi}, \citenamefont {Hiai}, \citenamefont {Ogawa},\ and\ \citenamefont
  {Fannes}}]{Mosonyi2008}%
  \BibitemOpen
\bibfield  {number} {  }\bibfield  {author} {\bibinfo {author} {\bibfnamefont
  {M.}~\bibnamefont {Mosonyi}}, \bibinfo {author} {\bibfnamefont
  {F.}~\bibnamefont {Hiai}}, \bibinfo {author} {\bibfnamefont {T.}~\bibnamefont
  {Ogawa}},\ and\ \bibinfo {author} {\bibfnamefont {M.}~\bibnamefont
  {Fannes}},\ }\bibfield  {title} {\bibinfo {title} {Asymptotic
  distinguishability measures for shift-invariant quasifree states of fermionic
  lattice systems},\ }\href {https://doi.org/10.1063/1.2953473} {\bibfield
  {journal} {\bibinfo  {journal} {J. Math. Phys.}\ }\textbf {\bibinfo {volume}
  {49}},\ \bibinfo {pages} {072104} (\bibinfo {year} {2008})}\BibitemShut
  {NoStop}%
\bibitem [{\citenamefont {Bittel}\ \emph {et~al.}(2025)\citenamefont {Bittel},
  \citenamefont {Mele}, \citenamefont {Eisert},\ and\ \citenamefont
  {Leone}}]{Bittel2025}%
  \BibitemOpen
  \bibfield  {author} {\bibinfo {author} {\bibfnamefont {L.}~\bibnamefont
  {Bittel}}, \bibinfo {author} {\bibfnamefont {A.~A.}\ \bibnamefont {Mele}},
  \bibinfo {author} {\bibfnamefont {J.}~\bibnamefont {Eisert}},\ and\ \bibinfo
  {author} {\bibfnamefont {L.}~\bibnamefont {Leone}},\ }\bibfield  {title}
  {\bibinfo {title} {Optimal trace-distance bounds for free-fermionic states:
  Testing and improved tomography},\ }\href {https://doi.org/10.1103/pzx6-nkfb}
  {\bibfield  {journal} {\bibinfo  {journal} {PRX Quantum}\ }\textbf {\bibinfo
  {volume} {6}},\ \bibinfo {pages} {030341} (\bibinfo {year}
  {2025})}\BibitemShut {NoStop}%
\bibitem [{\citenamefont {Kera}\ \emph {et~al.}(2026)\citenamefont {Kera},
  \citenamefont {{van Luijk}}, \citenamefont {Stottmeister},\ and\
  \citenamefont {Wilming}}]{Kera2026}%
  \BibitemOpen
  \bibfield  {author} {\bibinfo {author} {\bibfnamefont {A.}~\bibnamefont
  {Kera}}, \bibinfo {author} {\bibfnamefont {L.}~\bibnamefont {{van Luijk}}},
  \bibinfo {author} {\bibfnamefont {A.}~\bibnamefont {Stottmeister}},\ and\
  \bibinfo {author} {\bibfnamefont {H.}~\bibnamefont {Wilming}},\ }\href
  {https://doi.org/10.48550/arXiv.2509.15749} {\bibinfo {title} {Gaussian
  fermionic embezzlement of entanglement}} (\bibinfo {year} {2026}),\ \Eprint
  {https://arxiv.org/abs/2509.15749v2} {arXiv:2509.15749v2 [quant-ph]}
  \BibitemShut {NoStop}%
\bibitem [{\citenamefont {Lieb}\ \emph {et~al.}(1961)\citenamefont {Lieb},
  \citenamefont {Schultz},\ and\ \citenamefont
  {Mattis}}]{LiebSchultzMattis1961}%
  \BibitemOpen
  \bibfield  {author} {\bibinfo {author} {\bibfnamefont {E.}~\bibnamefont
  {Lieb}}, \bibinfo {author} {\bibfnamefont {T.}~\bibnamefont {Schultz}},\ and\
  \bibinfo {author} {\bibfnamefont {D.}~\bibnamefont {Mattis}},\ }\bibfield
  {title} {\bibinfo {title} {Two soluble models of an antiferromagnetic
  chain},\ }\href {https://doi.org/10.1016/0003-4916(61)90115-4} {\bibfield
  {journal} {\bibinfo  {journal} {Ann. Phys. (N.Y.)}\ }\textbf {\bibinfo
  {volume} {16}},\ \bibinfo {pages} {407} (\bibinfo {year} {1961})}\BibitemShut
  {NoStop}%
\bibitem [{Our()}]{OurSM}%
  \BibitemOpen
  \href@noop {} {}\bibinfo {note} {{See Supplemental Material at [URL will be
  inserted by publisher] for proofs of the return and discrimination bounds,
  terminal-control asymptotics, and numerical benchmarks, which includes
  Refs.~\cite{DLMF,Olver2010,Kormos2014,PowersStormer1970,Ando1988,Bravyi2005,BlanesMoan2006,SwingleWang2019,Guo2026}.}}\BibitemShut
  {Stop}%
\bibitem [{\citenamefont {{National Institute of Standards and
  Technology}}(2026)}]{DLMF}%
  \BibitemOpen
  \bibfield  {author} {\bibinfo {author} {\bibnamefont {{National Institute of
  Standards and Technology}}},\ }\href {https://dlmf.nist.gov/12.2} {\bibinfo
  {title} {{NIST Digital Library of Mathematical Functions}, chap.~12:
  Parabolic cylinder functions, sec.~12.2: Differential equations}} (\bibinfo
  {year} {2026}),\ \bibinfo {note} {release 1.2.8, 15 September 2026; accessed
  9 November 2026}\BibitemShut {NoStop}%
\bibitem [{\citenamefont {Olver}\ \emph {et~al.}(2010)\citenamefont {Olver},
  \citenamefont {Lozier}, \citenamefont {Boisvert},\ and\ \citenamefont
  {Clark}}]{Olver2010}%
  \BibitemOpen
  \bibinfo {editor} {\bibfnamefont {F.~W.~J.}\ \bibnamefont {Olver}}, \bibinfo
  {editor} {\bibfnamefont {D.~W.}\ \bibnamefont {Lozier}}, \bibinfo {editor}
  {\bibfnamefont {R.~F.}\ \bibnamefont {Boisvert}},\ and\ \bibinfo {editor}
  {\bibfnamefont {C.~W.}\ \bibnamefont {Clark}},\ eds.,\ \href
  {https://www.nist.gov/publications/nist-handbook-mathematical-functions}
  {\emph {\bibinfo {title} {{NIST Handbook of Mathematical Functions}}}}\
  (\bibinfo  {publisher} {Cambridge University Press},\ \bibinfo {address} {New
  York},\ \bibinfo {year} {2010})\BibitemShut {NoStop}%
\bibitem [{\citenamefont {Kormos}\ \emph {et~al.}(2014)\citenamefont {Kormos},
  \citenamefont {Bucciantini},\ and\ \citenamefont {Calabrese}}]{Kormos2014}%
  \BibitemOpen
  \bibfield  {author} {\bibinfo {author} {\bibfnamefont {M.}~\bibnamefont
  {Kormos}}, \bibinfo {author} {\bibfnamefont {L.}~\bibnamefont
  {Bucciantini}},\ and\ \bibinfo {author} {\bibfnamefont {P.}~\bibnamefont
  {Calabrese}},\ }\bibfield  {title} {\bibinfo {title} {Stationary entropies
  after a quench from excited states in the {Ising} chain},\ }\href
  {https://doi.org/10.1209/0295-5075/107/40002} {\bibfield  {journal} {\bibinfo
   {journal} {EPL}\ }\textbf {\bibinfo {volume} {107}},\ \bibinfo {pages}
  {40002} (\bibinfo {year} {2014})}\BibitemShut {NoStop}%
\bibitem [{\citenamefont {Powers}\ and\ \citenamefont
  {St{\o}rmer}(1970)}]{PowersStormer1970}%
  \BibitemOpen
  \bibfield  {author} {\bibinfo {author} {\bibfnamefont {R.~T.}\ \bibnamefont
  {Powers}}\ and\ \bibinfo {author} {\bibfnamefont {E.}~\bibnamefont
  {St{\o}rmer}},\ }\bibfield  {title} {\bibinfo {title} {Free states of the
  canonical anticommutation relations},\ }\href
  {https://doi.org/10.1007/BF01645492} {\bibfield  {journal} {\bibinfo
  {journal} {Commun. Math. Phys.}\ }\textbf {\bibinfo {volume} {16}},\ \bibinfo
  {pages} {1} (\bibinfo {year} {1970})}\BibitemShut {NoStop}%
\bibitem [{\citenamefont {Ando}(1988)}]{Ando1988}%
  \BibitemOpen
  \bibfield  {author} {\bibinfo {author} {\bibfnamefont {T.}~\bibnamefont
  {Ando}},\ }\bibfield  {title} {\bibinfo {title} {Comparison of norms
  {$|\!|\!|f(A)-f(B)|\!|\!|$} and {$|\!|\!|f(|A-B|)|\!|\!|$}},\ }\href
  {https://doi.org/10.1007/BF01418338} {\bibfield  {journal} {\bibinfo
  {journal} {Math. Z.}\ }\textbf {\bibinfo {volume} {197}},\ \bibinfo {pages}
  {403} (\bibinfo {year} {1988})}\BibitemShut {NoStop}%
\bibitem [{\citenamefont {Bravyi}(2005)}]{Bravyi2005}%
  \BibitemOpen
  \bibfield  {author} {\bibinfo {author} {\bibfnamefont {S.}~\bibnamefont
  {Bravyi}},\ }\bibfield  {title} {\bibinfo {title} {Lagrangian representation
  for fermionic linear optics},\ }\href {https://doi.org/10.26421/QIC5.3-3}
  {\bibfield  {journal} {\bibinfo  {journal} {Quantum Inf. Comput.}\ }\textbf
  {\bibinfo {volume} {5}},\ \bibinfo {pages} {216} (\bibinfo {year}
  {2005})}\BibitemShut {NoStop}%
\bibitem [{\citenamefont {Blanes}\ and\ \citenamefont
  {Moan}(2006)}]{BlanesMoan2006}%
  \BibitemOpen
  \bibfield  {author} {\bibinfo {author} {\bibfnamefont {S.}~\bibnamefont
  {Blanes}}\ and\ \bibinfo {author} {\bibfnamefont {P.~C.}\ \bibnamefont
  {Moan}},\ }\bibfield  {title} {\bibinfo {title} {Fourth- and sixth-order
  commutator-free {Magnus} integrators for linear and non-linear dynamical
  systems},\ }\href {https://doi.org/10.1016/j.apnum.2005.11.004} {\bibfield
  {journal} {\bibinfo  {journal} {Appl. Numer. Math.}\ }\textbf {\bibinfo
  {volume} {56}},\ \bibinfo {pages} {1519} (\bibinfo {year}
  {2006})}\BibitemShut {NoStop}%
\bibitem [{\citenamefont {Swingle}\ and\ \citenamefont
  {Wang}(2019)}]{SwingleWang2019}%
  \BibitemOpen
  \bibfield  {author} {\bibinfo {author} {\bibfnamefont {B.~G.}\ \bibnamefont
  {Swingle}}\ and\ \bibinfo {author} {\bibfnamefont {Y.}~\bibnamefont {Wang}},\
  }\bibfield  {title} {\bibinfo {title} {Recovery map for fermionic {Gaussian}
  channels},\ }\href {https://doi.org/10.1063/1.5093326} {\bibfield  {journal}
  {\bibinfo  {journal} {J. Math. Phys.}\ }\textbf {\bibinfo {volume} {60}},\
  \bibinfo {pages} {072202} (\bibinfo {year} {2019})}\BibitemShut {NoStop}%
\bibitem [{\citenamefont {Guo}\ \emph {et~al.}(2026)\citenamefont {Guo},
  \citenamefont {Rajabpour},\ and\ \citenamefont {Zhang}}]{Guo2026}%
  \BibitemOpen
  \bibfield  {author} {\bibinfo {author} {\bibfnamefont {Z.}~\bibnamefont
  {Guo}}, \bibinfo {author} {\bibfnamefont {M.~A.}\ \bibnamefont {Rajabpour}},\
  and\ \bibinfo {author} {\bibfnamefont {J.}~\bibnamefont {Zhang}},\ }\bibfield
   {title} {\bibinfo {title} {Efficient computation of average subsystem
  {Bures} distance between fermionic {Gaussian} states},\ }\href
  {https://doi.org/10.1103/gsrb-tsrg} {\bibfield  {journal} {\bibinfo
  {journal} {Phys. Rev. B}\ }\textbf {\bibinfo {volume} {113}},\ \bibinfo
  {pages} {205144} (\bibinfo {year} {2026})}\BibitemShut {NoStop}%
\bibitem [{\citenamefont {{De Grandi}}\ and\ \citenamefont
  {Polkovnikov}(2010)}]{DeGrandiPolkovnikov2010}%
  \BibitemOpen
  \bibfield  {author} {\bibinfo {author} {\bibfnamefont {C.}~\bibnamefont {{De
  Grandi}}}\ and\ \bibinfo {author} {\bibfnamefont {A.}~\bibnamefont
  {Polkovnikov}},\ }\bibfield  {title} {\bibinfo {title} {Adiabatic
  perturbation theory: From {Landau--Zener} problem to quenching through a
  quantum critical point},\ }in\ \href
  {https://doi.org/10.1007/978-3-642-11470-0_4} {\emph {\bibinfo {booktitle}
  {Quantum Quenching, Annealing and Computation}}},\ \bibinfo {series} {Lecture
  Notes in Physics}, Vol.\ \bibinfo {volume} {802},\ \bibinfo {editor} {edited
  by\ \bibinfo {editor} {\bibfnamefont {A.~K.}\ \bibnamefont {Chandra}},
  \bibinfo {editor} {\bibfnamefont {A.}~\bibnamefont {Das}},\ and\ \bibinfo
  {editor} {\bibfnamefont {B.~K.}\ \bibnamefont {Chakrabarti}}}\ (\bibinfo
  {publisher} {Springer},\ \bibinfo {address} {Berlin, Heidelberg},\ \bibinfo
  {year} {2010})\ pp.\ \bibinfo {pages} {75--114}\BibitemShut {NoStop}%
\bibitem [{\citenamefont {{De Grandi}}\ \emph {et~al.}(2010)\citenamefont {{De
  Grandi}}, \citenamefont {Gritsev},\ and\ \citenamefont
  {Polkovnikov}}]{DeGrandi2010PRB}%
  \BibitemOpen
  \bibfield  {author} {\bibinfo {author} {\bibfnamefont {C.}~\bibnamefont {{De
  Grandi}}}, \bibinfo {author} {\bibfnamefont {V.}~\bibnamefont {Gritsev}},\
  and\ \bibinfo {author} {\bibfnamefont {A.}~\bibnamefont {Polkovnikov}},\
  }\bibfield  {title} {\bibinfo {title} {Quench dynamics near a quantum
  critical point},\ }\href {https://doi.org/10.1103/PhysRevB.81.012303}
  {\bibfield  {journal} {\bibinfo  {journal} {Phys. Rev. B}\ }\textbf {\bibinfo
  {volume} {81}},\ \bibinfo {pages} {012303} (\bibinfo {year}
  {2010})}\BibitemShut {NoStop}%
\bibitem [{\citenamefont {Fei}\ \emph {et~al.}(2020)\citenamefont {Fei},
  \citenamefont {Freitas}, \citenamefont {Cavina}, \citenamefont {Quan},\ and\
  \citenamefont {Esposito}}]{Fei2020}%
  \BibitemOpen
  \bibfield  {author} {\bibinfo {author} {\bibfnamefont {Z.}~\bibnamefont
  {Fei}}, \bibinfo {author} {\bibfnamefont {N.}~\bibnamefont {Freitas}},
  \bibinfo {author} {\bibfnamefont {V.}~\bibnamefont {Cavina}}, \bibinfo
  {author} {\bibfnamefont {H.~T.}\ \bibnamefont {Quan}},\ and\ \bibinfo
  {author} {\bibfnamefont {M.}~\bibnamefont {Esposito}},\ }\bibfield  {title}
  {\bibinfo {title} {Work statistics across a quantum phase transition},\
  }\href {https://doi.org/10.1103/PhysRevLett.124.170603} {\bibfield  {journal}
  {\bibinfo  {journal} {Phys. Rev. Lett.}\ }\textbf {\bibinfo {volume} {124}},\
  \bibinfo {pages} {170603} (\bibinfo {year} {2020})}\BibitemShut {NoStop}%
\bibitem [{\citenamefont {Audenaert}\ \emph {et~al.}(2007)\citenamefont
  {Audenaert}, \citenamefont {Calsamiglia}, \citenamefont {Mu{\~n}oz-Tapia},
  \citenamefont {Bagan}, \citenamefont {Masanes}, \citenamefont {Ac{\'i}n},\
  and\ \citenamefont {Verstraete}}]{Audenaert2007}%
  \BibitemOpen
  \bibfield  {author} {\bibinfo {author} {\bibfnamefont {K.~M.~R.}\
  \bibnamefont {Audenaert}}, \bibinfo {author} {\bibfnamefont {J.}~\bibnamefont
  {Calsamiglia}}, \bibinfo {author} {\bibfnamefont {R.}~\bibnamefont
  {Mu{\~n}oz-Tapia}}, \bibinfo {author} {\bibfnamefont {E.}~\bibnamefont
  {Bagan}}, \bibinfo {author} {\bibfnamefont {L.}~\bibnamefont {Masanes}},
  \bibinfo {author} {\bibfnamefont {A.}~\bibnamefont {Ac{\'i}n}},\ and\
  \bibinfo {author} {\bibfnamefont {F.}~\bibnamefont {Verstraete}},\ }\bibfield
   {title} {\bibinfo {title} {Discriminating states: The quantum {Chernoff}
  bound},\ }\href {https://doi.org/10.1103/PhysRevLett.98.160501} {\bibfield
  {journal} {\bibinfo  {journal} {Phys. Rev. Lett.}\ }\textbf {\bibinfo
  {volume} {98}},\ \bibinfo {pages} {160501} (\bibinfo {year}
  {2007})}\BibitemShut {NoStop}%
\bibitem [{\citenamefont {Calsamiglia}\ \emph {et~al.}(2008)\citenamefont
  {Calsamiglia}, \citenamefont {Mu{\~n}oz-Tapia}, \citenamefont {Masanes},
  \citenamefont {Ac{\'i}n},\ and\ \citenamefont {Bagan}}]{Calsamiglia2008}%
  \BibitemOpen
  \bibfield  {author} {\bibinfo {author} {\bibfnamefont {J.}~\bibnamefont
  {Calsamiglia}}, \bibinfo {author} {\bibfnamefont {R.}~\bibnamefont
  {Mu{\~n}oz-Tapia}}, \bibinfo {author} {\bibfnamefont {L.}~\bibnamefont
  {Masanes}}, \bibinfo {author} {\bibfnamefont {A.}~\bibnamefont {Ac{\'i}n}},\
  and\ \bibinfo {author} {\bibfnamefont {E.}~\bibnamefont {Bagan}},\ }\bibfield
   {title} {\bibinfo {title} {Quantum {Chernoff} bound as a measure of
  distinguishability between density matrices: Application to qubit and
  {Gaussian} states},\ }\href {https://doi.org/10.1103/PhysRevA.77.032311}
  {\bibfield  {journal} {\bibinfo  {journal} {Phys. Rev. A}\ }\textbf {\bibinfo
  {volume} {77}},\ \bibinfo {pages} {032311} (\bibinfo {year}
  {2008})}\BibitemShut {NoStop}%
\bibitem [{\citenamefont {Cheng}\ \emph {et~al.}(2025)\citenamefont {Cheng},
  \citenamefont {Datta}, \citenamefont {Liu}, \citenamefont {Nuradha},
  \citenamefont {Salzmann},\ and\ \citenamefont {Wilde}}]{Cheng2025}%
  \BibitemOpen
  \bibfield  {author} {\bibinfo {author} {\bibfnamefont {H.-C.}\ \bibnamefont
  {Cheng}}, \bibinfo {author} {\bibfnamefont {N.}~\bibnamefont {Datta}},
  \bibinfo {author} {\bibfnamefont {N.}~\bibnamefont {Liu}}, \bibinfo {author}
  {\bibfnamefont {T.}~\bibnamefont {Nuradha}}, \bibinfo {author} {\bibfnamefont
  {R.}~\bibnamefont {Salzmann}},\ and\ \bibinfo {author} {\bibfnamefont
  {M.~M.}\ \bibnamefont {Wilde}},\ }\bibfield  {title} {\bibinfo {title} {An
  invitation to the sample complexity of quantum hypothesis testing},\ }\href
  {https://doi.org/10.1038/s41534-025-00980-8} {\bibfield  {journal} {\bibinfo
  {journal} {npj Quantum Inf.}\ }\textbf {\bibinfo {volume} {11}},\ \bibinfo
  {pages} {94} (\bibinfo {year} {2025})}\BibitemShut {NoStop}%
\bibitem [{\citenamefont {Kou}\ \emph {et~al.}(2026)\citenamefont {Kou},
  \citenamefont {Zhang}, \citenamefont {Wu}, \citenamefont {Zhou},
  \citenamefont {Chen},\ and\ \citenamefont {Li}}]{Kou2026}%
  \BibitemOpen
  \bibfield  {author} {\bibinfo {author} {\bibfnamefont {H.-C.}\ \bibnamefont
  {Kou}}, \bibinfo {author} {\bibfnamefont {Z.-H.}\ \bibnamefont {Zhang}},
  \bibinfo {author} {\bibfnamefont {X.-H.}\ \bibnamefont {Wu}}, \bibinfo
  {author} {\bibfnamefont {Y.}~\bibnamefont {Zhou}}, \bibinfo {author}
  {\bibfnamefont {G.}~\bibnamefont {Chen}},\ and\ \bibinfo {author}
  {\bibfnamefont {P.}~\bibnamefont {Li}},\ }\bibfield  {title} {\bibinfo
  {title} {Optimized adiabatic-impulse protocol preserving {Kibble--Zurek}
  scaling with attenuated anti-{Kibble--Zurek} behavior},\ }\href
  {https://doi.org/10.1103/5xrs-z9ls} {\bibfield  {journal} {\bibinfo
  {journal} {Phys. Rev. B}\ }\textbf {\bibinfo {volume} {113}},\ \bibinfo
  {pages} {174308} (\bibinfo {year} {2026})}\BibitemShut {NoStop}%
\bibitem [{\citenamefont {Lidar}\ \emph {et~al.}(2009)\citenamefont {Lidar},
  \citenamefont {Rezakhani},\ and\ \citenamefont {Hamma}}]{Lidar2009}%
  \BibitemOpen
  \bibfield  {author} {\bibinfo {author} {\bibfnamefont {D.~A.}\ \bibnamefont
  {Lidar}}, \bibinfo {author} {\bibfnamefont {A.~T.}\ \bibnamefont
  {Rezakhani}},\ and\ \bibinfo {author} {\bibfnamefont {A.}~\bibnamefont
  {Hamma}},\ }\bibfield  {title} {\bibinfo {title} {Adiabatic approximation
  with exponential accuracy for many-body systems and quantum computation},\
  }\href {https://doi.org/10.1063/1.3236685} {\bibfield  {journal} {\bibinfo
  {journal} {J. Math. Phys.}\ }\textbf {\bibinfo {volume} {50}},\ \bibinfo
  {pages} {102106} (\bibinfo {year} {2009})}\BibitemShut {NoStop}%
\bibitem [{\citenamefont {Wiebe}\ and\ \citenamefont
  {Babcock}(2012)}]{Wiebe2012}%
  \BibitemOpen
  \bibfield  {author} {\bibinfo {author} {\bibfnamefont {N.}~\bibnamefont
  {Wiebe}}\ and\ \bibinfo {author} {\bibfnamefont {N.~S.}\ \bibnamefont
  {Babcock}},\ }\bibfield  {title} {\bibinfo {title} {Improved error-scaling
  for adiabatic quantum evolutions},\ }\href
  {https://doi.org/10.1088/1367-2630/14/1/013024} {\bibfield  {journal}
  {\bibinfo  {journal} {New J. Phys.}\ }\textbf {\bibinfo {volume} {14}},\
  \bibinfo {pages} {013024} (\bibinfo {year} {2012})}\BibitemShut {NoStop}%
\bibitem [{\citenamefont {Elgart}\ and\ \citenamefont
  {Hagedorn}(2012)}]{ElgartHagedorn2012}%
  \BibitemOpen
  \bibfield  {author} {\bibinfo {author} {\bibfnamefont {A.}~\bibnamefont
  {Elgart}}\ and\ \bibinfo {author} {\bibfnamefont {G.~A.}\ \bibnamefont
  {Hagedorn}},\ }\bibfield  {title} {\bibinfo {title} {A note on the switching
  adiabatic theorem},\ }\href {https://doi.org/10.1063/1.4748968} {\bibfield
  {journal} {\bibinfo  {journal} {J. Math. Phys.}\ }\textbf {\bibinfo {volume}
  {53}},\ \bibinfo {pages} {102202} (\bibinfo {year} {2012})}\BibitemShut
  {NoStop}%
\bibitem [{\citenamefont {{Campos Venuti}}\ and\ \citenamefont
  {Lidar}(2018)}]{CamposVenutiLidar2018}%
  \BibitemOpen
  \bibfield  {author} {\bibinfo {author} {\bibfnamefont {L.}~\bibnamefont
  {{Campos Venuti}}}\ and\ \bibinfo {author} {\bibfnamefont {D.~A.}\
  \bibnamefont {Lidar}},\ }\bibfield  {title} {\bibinfo {title} {Error
  reduction in quantum annealing using boundary cancellation: Only the end
  matters},\ }\href {https://doi.org/10.1103/PhysRevA.98.022315} {\bibfield
  {journal} {\bibinfo  {journal} {Phys. Rev. A}\ }\textbf {\bibinfo {volume}
  {98}},\ \bibinfo {pages} {022315} (\bibinfo {year} {2018})}\BibitemShut
  {NoStop}%
\bibitem [{\citenamefont {Cohen}\ \emph {et~al.}(2026)\citenamefont {Cohen},
  \citenamefont {Li}, \citenamefont {Oh},\ and\ \citenamefont
  {Pradeep}}]{Cohen2026}%
  \BibitemOpen
  \bibfield  {author} {\bibinfo {author} {\bibfnamefont {T.~D.}\ \bibnamefont
  {Cohen}}, \bibinfo {author} {\bibfnamefont {A.}~\bibnamefont {Li}}, \bibinfo
  {author} {\bibfnamefont {H.}~\bibnamefont {Oh}},\ and\ \bibinfo {author}
  {\bibfnamefont {M.~S.}\ \bibnamefont {Pradeep}},\ }\bibfield  {title}
  {\bibinfo {title} {Practical limitations of the switching theorem for
  adiabatic state preparation},\ }\href
  {https://doi.org/10.1140/epjd/s10053-026-01148-5} {\bibfield  {journal}
  {\bibinfo  {journal} {Eur. Phys. J. D}\ }\textbf {\bibinfo {volume} {80}},\
  \bibinfo {pages} {41} (\bibinfo {year} {2026})}\BibitemShut {NoStop}%
\bibitem [{\citenamefont {Flash}\ and\ \citenamefont
  {Hogan}(1985)}]{FlashHogan1985}%
  \BibitemOpen
  \bibfield  {author} {\bibinfo {author} {\bibfnamefont {T.}~\bibnamefont
  {Flash}}\ and\ \bibinfo {author} {\bibfnamefont {N.}~\bibnamefont {Hogan}},\
  }\bibfield  {title} {\bibinfo {title} {The coordination of arm movements: An
  experimentally confirmed mathematical model},\ }\href
  {https://doi.org/10.1523/JNEUROSCI.05-07-01688.1985} {\bibfield  {journal}
  {\bibinfo  {journal} {J. Neurosci.}\ }\textbf {\bibinfo {volume} {5}},\
  \bibinfo {pages} {1688} (\bibinfo {year} {1985})}\BibitemShut {NoStop}%
\bibitem [{\citenamefont {Cicali}\ \emph {et~al.}(2025)\citenamefont {Cicali},
  \citenamefont {Calzavara}, \citenamefont {Cuestas}, \citenamefont {Calarco},
  \citenamefont {Zeier},\ and\ \citenamefont {Motzoi}}]{Cicali2025}%
  \BibitemOpen
  \bibfield  {author} {\bibinfo {author} {\bibfnamefont {C.}~\bibnamefont
  {Cicali}}, \bibinfo {author} {\bibfnamefont {M.}~\bibnamefont {Calzavara}},
  \bibinfo {author} {\bibfnamefont {E.}~\bibnamefont {Cuestas}}, \bibinfo
  {author} {\bibfnamefont {T.}~\bibnamefont {Calarco}}, \bibinfo {author}
  {\bibfnamefont {R.}~\bibnamefont {Zeier}},\ and\ \bibinfo {author}
  {\bibfnamefont {F.}~\bibnamefont {Motzoi}},\ }\bibfield  {title} {\bibinfo
  {title} {Fast neutral-atom transport and transfer between optical tweezers},\
  }\href {https://doi.org/10.1103/7r3w-8m61} {\bibfield  {journal} {\bibinfo
  {journal} {Phys. Rev. Applied}\ }\textbf {\bibinfo {volume} {24}},\ \bibinfo
  {pages} {024070} (\bibinfo {year} {2025})}\BibitemShut {NoStop}%
\bibitem [{\citenamefont {Sen}\ \emph {et~al.}(2008)\citenamefont {Sen},
  \citenamefont {Sengupta},\ and\ \citenamefont {Mondal}}]{Sen2008}%
  \BibitemOpen
  \bibfield  {author} {\bibinfo {author} {\bibfnamefont {D.}~\bibnamefont
  {Sen}}, \bibinfo {author} {\bibfnamefont {K.}~\bibnamefont {Sengupta}},\ and\
  \bibinfo {author} {\bibfnamefont {S.}~\bibnamefont {Mondal}},\ }\bibfield
  {title} {\bibinfo {title} {Defect production in nonlinear quench across a
  quantum critical point},\ }\href
  {https://doi.org/10.1103/PhysRevLett.101.016806} {\bibfield  {journal}
  {\bibinfo  {journal} {Phys. Rev. Lett.}\ }\textbf {\bibinfo {volume} {101}},\
  \bibinfo {pages} {016806} (\bibinfo {year} {2008})}\BibitemShut {NoStop}%
\bibitem [{\citenamefont {Yoshinaga}(2021)}]{Yoshinaga2021}%
  \BibitemOpen
  \bibfield  {author} {\bibinfo {author} {\bibfnamefont {A.}~\bibnamefont
  {Yoshinaga}},\ }\bibfield  {title} {\bibinfo {title} {Ballistic propagation
  of a local impact in the one-dimensional {XY} model},\ }\href
  {https://doi.org/10.1088/1742-5468/abcd37} {\bibfield  {journal} {\bibinfo
  {journal} {J. Stat. Mech.: Theory Exp.}\ }\textbf {\bibinfo {volume}
  {2021}}\bibinfo  {number} { (1)},\ \bibinfo {pages} {013103}}\BibitemShut
  {NoStop}%
\bibitem [{\citenamefont {Pollock}\ \emph {et~al.}(2018)\citenamefont
  {Pollock}, \citenamefont {Rodr{\'i}guez-Rosario}, \citenamefont {Frauenheim},
  \citenamefont {Paternostro},\ and\ \citenamefont {Modi}}]{Pollock2018}%
  \BibitemOpen
\bibfield  {number} {  }\bibfield  {author} {\bibinfo {author} {\bibfnamefont
  {F.~A.}\ \bibnamefont {Pollock}}, \bibinfo {author} {\bibfnamefont
  {C.}~\bibnamefont {Rodr{\'i}guez-Rosario}}, \bibinfo {author} {\bibfnamefont
  {T.}~\bibnamefont {Frauenheim}}, \bibinfo {author} {\bibfnamefont
  {M.}~\bibnamefont {Paternostro}},\ and\ \bibinfo {author} {\bibfnamefont
  {K.}~\bibnamefont {Modi}},\ }\bibfield  {title} {\bibinfo {title}
  {Operational {Markov} condition for quantum processes},\ }\href
  {https://doi.org/10.1103/PhysRevLett.120.040405} {\bibfield  {journal}
  {\bibinfo  {journal} {Phys. Rev. Lett.}\ }\textbf {\bibinfo {volume} {120}},\
  \bibinfo {pages} {040405} (\bibinfo {year} {2018})}\BibitemShut {NoStop}%
\end{thebibliography}%


\begin{thebibliography}{27}%
\makeatletter
\providecommand \@ifxundefined [1]{%
 \@ifx{#1\undefined}
}%
\providecommand \@ifnum [1]{%
 \ifnum #1\expandafter \@firstoftwo
 \else \expandafter \@secondoftwo
 \fi
}%
\providecommand \@ifx [1]{%
 \ifx #1\expandafter \@firstoftwo
 \else \expandafter \@secondoftwo
 \fi
}%
\providecommand \natexlab [1]{#1}%
\providecommand \enquote  [1]{``#1''}%
\providecommand \bibnamefont  [1]{#1}%
\providecommand \bibfnamefont [1]{#1}%
\providecommand \citenamefont [1]{#1}%
\providecommand \href@noop [0]{\@secondoftwo}%
\providecommand \href [0]{\begingroup \@sanitize@url \@href}%
\providecommand \@href[1]{\@@startlink{#1}\@@href}%
\providecommand \@@href[1]{\endgroup#1\@@endlink}%
\providecommand \@sanitize@url [0]{\catcode `\\12\catcode `\$12\catcode
  `\&12\catcode `\#12\catcode `\^12\catcode `\_12\catcode `\%12\relax}%
\providecommand \@@startlink[1]{}%
\providecommand \@@endlink[0]{}%
\providecommand \url  [0]{\begingroup\@sanitize@url \@url }%
\providecommand \@url [1]{\endgroup\@href {#1}{\urlprefix }}%
\providecommand \urlprefix  [0]{URL }%
\providecommand \Eprint [0]{\href }%
\providecommand \doibase [0]{https://doi.org/}%
\providecommand \selectlanguage [0]{\@gobble}%
\providecommand \bibinfo  [0]{\@secondoftwo}%
\providecommand \bibfield  [0]{\@secondoftwo}%
\providecommand \translation [1]{[#1]}%
\providecommand \BibitemOpen [0]{}%
\providecommand \bibitemStop [0]{}%
\providecommand \bibitemNoStop [0]{.\EOS\space}%
\providecommand \EOS [0]{\spacefactor3000\relax}%
\providecommand \BibitemShut  [1]{\csname bibitem#1\endcsname}%
\let\auto@bib@innerbib\@empty
\bibitem [{\citenamefont {Lieb}\ \emph {et~al.}(1961)\citenamefont {Lieb},
  \citenamefont {Schultz},\ and\ \citenamefont
  {Mattis}}]{LiebSchultzMattis1961}%
  \BibitemOpen
  \bibfield  {author} {\bibinfo {author} {\bibfnamefont {E.}~\bibnamefont
  {Lieb}}, \bibinfo {author} {\bibfnamefont {T.}~\bibnamefont {Schultz}},\ and\
  \bibinfo {author} {\bibfnamefont {D.}~\bibnamefont {Mattis}},\ }\bibfield
  {title} {\bibinfo {title} {Two soluble models of an antiferromagnetic
  chain},\ }\href {https://doi.org/10.1016/0003-4916(61)90115-4} {\bibfield
  {journal} {\bibinfo  {journal} {Ann. Phys. (N.Y.)}\ }\textbf {\bibinfo
  {volume} {16}},\ \bibinfo {pages} {407} (\bibinfo {year} {1961})}\BibitemShut
  {NoStop}%
\bibitem [{\citenamefont {Bia{\l}o{\'n}czyk}\ and\ \citenamefont
  {Damski}(2018)}]{BialonczykDamski2018}%
  \BibitemOpen
  \bibfield  {author} {\bibinfo {author} {\bibfnamefont {M.}~\bibnamefont
  {Bia{\l}o{\'n}czyk}}\ and\ \bibinfo {author} {\bibfnamefont {B.}~\bibnamefont
  {Damski}},\ }\bibfield  {title} {\bibinfo {title} {One-half of the
  {Kibble--Zurek} quench followed by free evolution},\ }\href
  {https://doi.org/10.1088/1742-5468/aad3f2} {\bibfield  {journal} {\bibinfo
  {journal} {J. Stat. Mech.: Theory Exp.}\ }\textbf {\bibinfo {volume}
  {2018}}\bibinfo  {number} { (7)},\ \bibinfo {pages} {073105}}\BibitemShut
  {NoStop}%
\bibitem [{\citenamefont {{National Institute of Standards and
  Technology}}(2026)}]{DLMF}%
  \BibitemOpen
\bibfield  {number} {  }\bibfield  {author} {\bibinfo {author} {\bibnamefont
  {{National Institute of Standards and Technology}}},\ }\href
  {https://dlmf.nist.gov/12.2} {\bibinfo {title} {{NIST Digital Library of
  Mathematical Functions}, chap.~12: Parabolic cylinder functions, sec.~12.2:
  Differential equations}} (\bibinfo {year} {2026}),\ \bibinfo {note} {release
  1.2.8, 15 September 2026; accessed 9 November 2026}\BibitemShut {NoStop}%
\bibitem [{\citenamefont {Olver}\ \emph {et~al.}(2010)\citenamefont {Olver},
  \citenamefont {Lozier}, \citenamefont {Boisvert},\ and\ \citenamefont
  {Clark}}]{Olver2010}%
  \BibitemOpen
  \bibinfo {editor} {\bibfnamefont {F.~W.~J.}\ \bibnamefont {Olver}}, \bibinfo
  {editor} {\bibfnamefont {D.~W.}\ \bibnamefont {Lozier}}, \bibinfo {editor}
  {\bibfnamefont {R.~F.}\ \bibnamefont {Boisvert}},\ and\ \bibinfo {editor}
  {\bibfnamefont {C.~W.}\ \bibnamefont {Clark}},\ eds.,\ \href
  {https://www.nist.gov/publications/nist-handbook-mathematical-functions}
  {\emph {\bibinfo {title} {{NIST Handbook of Mathematical Functions}}}}\
  (\bibinfo  {publisher} {Cambridge University Press},\ \bibinfo {address} {New
  York},\ \bibinfo {year} {2010})\BibitemShut {NoStop}%
\bibitem [{\citenamefont {{De Grandi}}\ and\ \citenamefont
  {Polkovnikov}(2010)}]{DeGrandiPolkovnikov2010}%
  \BibitemOpen
  \bibfield  {author} {\bibinfo {author} {\bibfnamefont {C.}~\bibnamefont {{De
  Grandi}}}\ and\ \bibinfo {author} {\bibfnamefont {A.}~\bibnamefont
  {Polkovnikov}},\ }\bibfield  {title} {\bibinfo {title} {Adiabatic
  perturbation theory: From {Landau--Zener} problem to quenching through a
  quantum critical point},\ }in\ \href
  {https://doi.org/10.1007/978-3-642-11470-0_4} {\emph {\bibinfo {booktitle}
  {Quantum Quenching, Annealing and Computation}}},\ \bibinfo {series} {Lecture
  Notes in Physics}, Vol.\ \bibinfo {volume} {802},\ \bibinfo {editor} {edited
  by\ \bibinfo {editor} {\bibfnamefont {A.~K.}\ \bibnamefont {Chandra}},
  \bibinfo {editor} {\bibfnamefont {A.}~\bibnamefont {Das}},\ and\ \bibinfo
  {editor} {\bibfnamefont {B.~K.}\ \bibnamefont {Chakrabarti}}}\ (\bibinfo
  {publisher} {Springer},\ \bibinfo {address} {Berlin, Heidelberg},\ \bibinfo
  {year} {2010})\ pp.\ \bibinfo {pages} {75--114}\BibitemShut {NoStop}%
\bibitem [{\citenamefont {{De Grandi}}\ \emph {et~al.}(2010)\citenamefont {{De
  Grandi}}, \citenamefont {Gritsev},\ and\ \citenamefont
  {Polkovnikov}}]{DeGrandi2010PRB}%
  \BibitemOpen
  \bibfield  {author} {\bibinfo {author} {\bibfnamefont {C.}~\bibnamefont {{De
  Grandi}}}, \bibinfo {author} {\bibfnamefont {V.}~\bibnamefont {Gritsev}},\
  and\ \bibinfo {author} {\bibfnamefont {A.}~\bibnamefont {Polkovnikov}},\
  }\bibfield  {title} {\bibinfo {title} {Quench dynamics near a quantum
  critical point},\ }\href {https://doi.org/10.1103/PhysRevB.81.012303}
  {\bibfield  {journal} {\bibinfo  {journal} {Phys. Rev. B}\ }\textbf {\bibinfo
  {volume} {81}},\ \bibinfo {pages} {012303} (\bibinfo {year}
  {2010})}\BibitemShut {NoStop}%
\bibitem [{\citenamefont {Fei}\ \emph {et~al.}(2020)\citenamefont {Fei},
  \citenamefont {Freitas}, \citenamefont {Cavina}, \citenamefont {Quan},\ and\
  \citenamefont {Esposito}}]{Fei2020}%
  \BibitemOpen
  \bibfield  {author} {\bibinfo {author} {\bibfnamefont {Z.}~\bibnamefont
  {Fei}}, \bibinfo {author} {\bibfnamefont {N.}~\bibnamefont {Freitas}},
  \bibinfo {author} {\bibfnamefont {V.}~\bibnamefont {Cavina}}, \bibinfo
  {author} {\bibfnamefont {H.~T.}\ \bibnamefont {Quan}},\ and\ \bibinfo
  {author} {\bibfnamefont {M.}~\bibnamefont {Esposito}},\ }\bibfield  {title}
  {\bibinfo {title} {Work statistics across a quantum phase transition},\
  }\href {https://doi.org/10.1103/PhysRevLett.124.170603} {\bibfield  {journal}
  {\bibinfo  {journal} {Phys. Rev. Lett.}\ }\textbf {\bibinfo {volume} {124}},\
  \bibinfo {pages} {170603} (\bibinfo {year} {2020})}\BibitemShut {NoStop}%
\bibitem [{\citenamefont {Bittel}\ \emph {et~al.}(2025)\citenamefont {Bittel},
  \citenamefont {Mele}, \citenamefont {Eisert},\ and\ \citenamefont
  {Leone}}]{Bittel2025}%
  \BibitemOpen
  \bibfield  {author} {\bibinfo {author} {\bibfnamefont {L.}~\bibnamefont
  {Bittel}}, \bibinfo {author} {\bibfnamefont {A.~A.}\ \bibnamefont {Mele}},
  \bibinfo {author} {\bibfnamefont {J.}~\bibnamefont {Eisert}},\ and\ \bibinfo
  {author} {\bibfnamefont {L.}~\bibnamefont {Leone}},\ }\bibfield  {title}
  {\bibinfo {title} {Optimal trace-distance bounds for free-fermionic states:
  Testing and improved tomography},\ }\href {https://doi.org/10.1103/pzx6-nkfb}
  {\bibfield  {journal} {\bibinfo  {journal} {PRX Quantum}\ }\textbf {\bibinfo
  {volume} {6}},\ \bibinfo {pages} {030341} (\bibinfo {year}
  {2025})}\BibitemShut {NoStop}%
\bibitem [{\citenamefont {Kormos}\ \emph {et~al.}(2014)\citenamefont {Kormos},
  \citenamefont {Bucciantini},\ and\ \citenamefont {Calabrese}}]{Kormos2014}%
  \BibitemOpen
  \bibfield  {author} {\bibinfo {author} {\bibfnamefont {M.}~\bibnamefont
  {Kormos}}, \bibinfo {author} {\bibfnamefont {L.}~\bibnamefont
  {Bucciantini}},\ and\ \bibinfo {author} {\bibfnamefont {P.}~\bibnamefont
  {Calabrese}},\ }\bibfield  {title} {\bibinfo {title} {Stationary entropies
  after a quench from excited states in the {Ising} chain},\ }\href
  {https://doi.org/10.1209/0295-5075/107/40002} {\bibfield  {journal} {\bibinfo
   {journal} {EPL}\ }\textbf {\bibinfo {volume} {107}},\ \bibinfo {pages}
  {40002} (\bibinfo {year} {2014})}\BibitemShut {NoStop}%
\bibitem [{\citenamefont {Fagotti}\ and\ \citenamefont
  {Essler}(2013)}]{FagottiEssler2013}%
  \BibitemOpen
  \bibfield  {author} {\bibinfo {author} {\bibfnamefont {M.}~\bibnamefont
  {Fagotti}}\ and\ \bibinfo {author} {\bibfnamefont {F.~H.~L.}\ \bibnamefont
  {Essler}},\ }\bibfield  {title} {\bibinfo {title} {Reduced density matrix
  after a quantum quench},\ }\href {https://doi.org/10.1103/PhysRevB.87.245107}
  {\bibfield  {journal} {\bibinfo  {journal} {Phys. Rev. B}\ }\textbf {\bibinfo
  {volume} {87}},\ \bibinfo {pages} {245107} (\bibinfo {year}
  {2013})}\BibitemShut {NoStop}%
\bibitem [{\citenamefont {Parez}\ and\ \citenamefont
  {Alba}(2026)}]{ParezAlba2026}%
  \BibitemOpen
  \bibfield  {author} {\bibinfo {author} {\bibfnamefont {G.}~\bibnamefont
  {Parez}}\ and\ \bibinfo {author} {\bibfnamefont {V.}~\bibnamefont {Alba}},\
  }\bibfield  {title} {\bibinfo {title} {Reduced fidelities for free fermions
  out of equilibrium: From dynamical quantum phase transitions to {Mpemba}
  effect},\ }\href {https://doi.org/10.1088/1742-5468/ae3380} {\bibfield
  {journal} {\bibinfo  {journal} {J. Stat. Mech.: Theory Exp.}\ }\textbf
  {\bibinfo {volume} {2026}}\bibinfo  {number} { (1)},\ \bibinfo {pages}
  {013103}}\BibitemShut {NoStop}%
\bibitem [{\citenamefont {Bravyi}(2005)}]{Bravyi2005}%
  \BibitemOpen
\bibfield  {number} {  }\bibfield  {author} {\bibinfo {author} {\bibfnamefont
  {S.}~\bibnamefont {Bravyi}},\ }\bibfield  {title} {\bibinfo {title}
  {Lagrangian representation for fermionic linear optics},\ }\href
  {https://doi.org/10.26421/QIC5.3-3} {\bibfield  {journal} {\bibinfo
  {journal} {Quantum Inf. Comput.}\ }\textbf {\bibinfo {volume} {5}},\ \bibinfo
  {pages} {216} (\bibinfo {year} {2005})}\BibitemShut {NoStop}%
\bibitem [{\citenamefont {Audenaert}\ \emph {et~al.}(2007)\citenamefont
  {Audenaert}, \citenamefont {Calsamiglia}, \citenamefont {Mu{\~n}oz-Tapia},
  \citenamefont {Bagan}, \citenamefont {Masanes}, \citenamefont {Ac{\'i}n},\
  and\ \citenamefont {Verstraete}}]{Audenaert2007}%
  \BibitemOpen
  \bibfield  {author} {\bibinfo {author} {\bibfnamefont {K.~M.~R.}\
  \bibnamefont {Audenaert}}, \bibinfo {author} {\bibfnamefont {J.}~\bibnamefont
  {Calsamiglia}}, \bibinfo {author} {\bibfnamefont {R.}~\bibnamefont
  {Mu{\~n}oz-Tapia}}, \bibinfo {author} {\bibfnamefont {E.}~\bibnamefont
  {Bagan}}, \bibinfo {author} {\bibfnamefont {L.}~\bibnamefont {Masanes}},
  \bibinfo {author} {\bibfnamefont {A.}~\bibnamefont {Ac{\'i}n}},\ and\
  \bibinfo {author} {\bibfnamefont {F.}~\bibnamefont {Verstraete}},\ }\bibfield
   {title} {\bibinfo {title} {Discriminating states: The quantum {Chernoff}
  bound},\ }\href {https://doi.org/10.1103/PhysRevLett.98.160501} {\bibfield
  {journal} {\bibinfo  {journal} {Phys. Rev. Lett.}\ }\textbf {\bibinfo
  {volume} {98}},\ \bibinfo {pages} {160501} (\bibinfo {year}
  {2007})}\BibitemShut {NoStop}%
\bibitem [{\citenamefont {Powers}\ and\ \citenamefont
  {St{\o}rmer}(1970)}]{PowersStormer1970}%
  \BibitemOpen
  \bibfield  {author} {\bibinfo {author} {\bibfnamefont {R.~T.}\ \bibnamefont
  {Powers}}\ and\ \bibinfo {author} {\bibfnamefont {E.}~\bibnamefont
  {St{\o}rmer}},\ }\bibfield  {title} {\bibinfo {title} {Free states of the
  canonical anticommutation relations},\ }\href
  {https://doi.org/10.1007/BF01645492} {\bibfield  {journal} {\bibinfo
  {journal} {Commun. Math. Phys.}\ }\textbf {\bibinfo {volume} {16}},\ \bibinfo
  {pages} {1} (\bibinfo {year} {1970})}\BibitemShut {NoStop}%
\bibitem [{\citenamefont {Ando}(1988)}]{Ando1988}%
  \BibitemOpen
  \bibfield  {author} {\bibinfo {author} {\bibfnamefont {T.}~\bibnamefont
  {Ando}},\ }\bibfield  {title} {\bibinfo {title} {Comparison of norms
  {$|\!|\!|f(A)-f(B)|\!|\!|$} and {$|\!|\!|f(|A-B|)|\!|\!|$}},\ }\href
  {https://doi.org/10.1007/BF01418338} {\bibfield  {journal} {\bibinfo
  {journal} {Math. Z.}\ }\textbf {\bibinfo {volume} {197}},\ \bibinfo {pages}
  {403} (\bibinfo {year} {1988})}\BibitemShut {NoStop}%
\bibitem [{\citenamefont {Watrous}(2018)}]{Watrous2018}%
  \BibitemOpen
  \bibfield  {author} {\bibinfo {author} {\bibfnamefont {J.}~\bibnamefont
  {Watrous}},\ }\href {https://doi.org/10.1017/9781316848142} {\emph {\bibinfo
  {title} {The Theory of Quantum Information}}}\ (\bibinfo  {publisher}
  {Cambridge University Press},\ \bibinfo {address} {Cambridge},\ \bibinfo
  {year} {2018})\BibitemShut {NoStop}%
\bibitem [{\citenamefont {Fuchs}\ and\ \citenamefont {{van de
  Graaf}}(1999)}]{FuchsVanDeGraaf1999}%
  \BibitemOpen
  \bibfield  {author} {\bibinfo {author} {\bibfnamefont {C.~A.}\ \bibnamefont
  {Fuchs}}\ and\ \bibinfo {author} {\bibfnamefont {J.}~\bibnamefont {{van de
  Graaf}}},\ }\bibfield  {title} {\bibinfo {title} {Cryptographic
  distinguishability measures for quantum-mechanical states},\ }\href
  {https://doi.org/10.1109/18.761271} {\bibfield  {journal} {\bibinfo
  {journal} {IEEE Trans. Inf. Theory}\ }\textbf {\bibinfo {volume} {45}},\
  \bibinfo {pages} {1216} (\bibinfo {year} {1999})}\BibitemShut {NoStop}%
\bibitem [{\citenamefont {Cheng}\ \emph {et~al.}(2025)\citenamefont {Cheng},
  \citenamefont {Datta}, \citenamefont {Liu}, \citenamefont {Nuradha},
  \citenamefont {Salzmann},\ and\ \citenamefont {Wilde}}]{Cheng2025}%
  \BibitemOpen
  \bibfield  {author} {\bibinfo {author} {\bibfnamefont {H.-C.}\ \bibnamefont
  {Cheng}}, \bibinfo {author} {\bibfnamefont {N.}~\bibnamefont {Datta}},
  \bibinfo {author} {\bibfnamefont {N.}~\bibnamefont {Liu}}, \bibinfo {author}
  {\bibfnamefont {T.}~\bibnamefont {Nuradha}}, \bibinfo {author} {\bibfnamefont
  {R.}~\bibnamefont {Salzmann}},\ and\ \bibinfo {author} {\bibfnamefont
  {M.~M.}\ \bibnamefont {Wilde}},\ }\bibfield  {title} {\bibinfo {title} {An
  invitation to the sample complexity of quantum hypothesis testing},\ }\href
  {https://doi.org/10.1038/s41534-025-00980-8} {\bibfield  {journal} {\bibinfo
  {journal} {npj Quantum Inf.}\ }\textbf {\bibinfo {volume} {11}},\ \bibinfo
  {pages} {94} (\bibinfo {year} {2025})}\BibitemShut {NoStop}%
\bibitem [{\citenamefont {Calsamiglia}\ \emph {et~al.}(2008)\citenamefont
  {Calsamiglia}, \citenamefont {Mu{\~n}oz-Tapia}, \citenamefont {Masanes},
  \citenamefont {Ac{\'i}n},\ and\ \citenamefont {Bagan}}]{Calsamiglia2008}%
  \BibitemOpen
  \bibfield  {author} {\bibinfo {author} {\bibfnamefont {J.}~\bibnamefont
  {Calsamiglia}}, \bibinfo {author} {\bibfnamefont {R.}~\bibnamefont
  {Mu{\~n}oz-Tapia}}, \bibinfo {author} {\bibfnamefont {L.}~\bibnamefont
  {Masanes}}, \bibinfo {author} {\bibfnamefont {A.}~\bibnamefont {Ac{\'i}n}},\
  and\ \bibinfo {author} {\bibfnamefont {E.}~\bibnamefont {Bagan}},\ }\bibfield
   {title} {\bibinfo {title} {Quantum {Chernoff} bound as a measure of
  distinguishability between density matrices: Application to qubit and
  {Gaussian} states},\ }\href {https://doi.org/10.1103/PhysRevA.77.032311}
  {\bibfield  {journal} {\bibinfo  {journal} {Phys. Rev. A}\ }\textbf {\bibinfo
  {volume} {77}},\ \bibinfo {pages} {032311} (\bibinfo {year}
  {2008})}\BibitemShut {NoStop}%
\bibitem [{\citenamefont {H{\"a}pp{\"o}l{\"a}}\ \emph
  {et~al.}(2012)\citenamefont {H{\"a}pp{\"o}l{\"a}}, \citenamefont
  {Hal{\'a}sz},\ and\ \citenamefont {Hamma}}]{Happola2012}%
  \BibitemOpen
  \bibfield  {author} {\bibinfo {author} {\bibfnamefont {J.}~\bibnamefont
  {H{\"a}pp{\"o}l{\"a}}}, \bibinfo {author} {\bibfnamefont {G.~B.}\
  \bibnamefont {Hal{\'a}sz}},\ and\ \bibinfo {author} {\bibfnamefont
  {A.}~\bibnamefont {Hamma}},\ }\bibfield  {title} {\bibinfo {title}
  {Universality and robustness of revivals in the transverse field {XY}
  model},\ }\href {https://doi.org/10.1103/PhysRevA.85.032114} {\bibfield
  {journal} {\bibinfo  {journal} {Phys. Rev. A}\ }\textbf {\bibinfo {volume}
  {85}},\ \bibinfo {pages} {032114} (\bibinfo {year} {2012})}\BibitemShut
  {NoStop}%
\bibitem [{\citenamefont {Najafi}\ and\ \citenamefont
  {Rajabpour}(2017)}]{NajafiRajabpour2017}%
  \BibitemOpen
  \bibfield  {author} {\bibinfo {author} {\bibfnamefont {K.}~\bibnamefont
  {Najafi}}\ and\ \bibinfo {author} {\bibfnamefont {M.~A.}\ \bibnamefont
  {Rajabpour}},\ }\bibfield  {title} {\bibinfo {title} {On the possibility of
  complete revivals after quantum quenches to a critical point},\ }\href
  {https://doi.org/10.1103/PhysRevB.96.014305} {\bibfield  {journal} {\bibinfo
  {journal} {Phys. Rev. B}\ }\textbf {\bibinfo {volume} {96}},\ \bibinfo
  {pages} {014305} (\bibinfo {year} {2017})}\BibitemShut {NoStop}%
\bibitem [{\citenamefont {Yoshinaga}(2021)}]{Yoshinaga2021}%
  \BibitemOpen
  \bibfield  {author} {\bibinfo {author} {\bibfnamefont {A.}~\bibnamefont
  {Yoshinaga}},\ }\bibfield  {title} {\bibinfo {title} {Ballistic propagation
  of a local impact in the one-dimensional {XY} model},\ }\href
  {https://doi.org/10.1088/1742-5468/abcd37} {\bibfield  {journal} {\bibinfo
  {journal} {J. Stat. Mech.: Theory Exp.}\ }\textbf {\bibinfo {volume}
  {2021}}\bibinfo  {number} { (1)},\ \bibinfo {pages} {013103}}\BibitemShut
  {NoStop}%
\bibitem [{\citenamefont {Pollock}\ \emph {et~al.}(2018)\citenamefont
  {Pollock}, \citenamefont {Rodr{\'i}guez-Rosario}, \citenamefont {Frauenheim},
  \citenamefont {Paternostro},\ and\ \citenamefont {Modi}}]{Pollock2018}%
  \BibitemOpen
\bibfield  {number} {  }\bibfield  {author} {\bibinfo {author} {\bibfnamefont
  {F.~A.}\ \bibnamefont {Pollock}}, \bibinfo {author} {\bibfnamefont
  {C.}~\bibnamefont {Rodr{\'i}guez-Rosario}}, \bibinfo {author} {\bibfnamefont
  {T.}~\bibnamefont {Frauenheim}}, \bibinfo {author} {\bibfnamefont
  {M.}~\bibnamefont {Paternostro}},\ and\ \bibinfo {author} {\bibfnamefont
  {K.}~\bibnamefont {Modi}},\ }\bibfield  {title} {\bibinfo {title}
  {Operational {Markov} condition for quantum processes},\ }\href
  {https://doi.org/10.1103/PhysRevLett.120.040405} {\bibfield  {journal}
  {\bibinfo  {journal} {Phys. Rev. Lett.}\ }\textbf {\bibinfo {volume} {120}},\
  \bibinfo {pages} {040405} (\bibinfo {year} {2018})}\BibitemShut {NoStop}%
\bibitem [{\citenamefont {Blanes}\ and\ \citenamefont
  {Moan}(2006)}]{BlanesMoan2006}%
  \BibitemOpen
  \bibfield  {author} {\bibinfo {author} {\bibfnamefont {S.}~\bibnamefont
  {Blanes}}\ and\ \bibinfo {author} {\bibfnamefont {P.~C.}\ \bibnamefont
  {Moan}},\ }\bibfield  {title} {\bibinfo {title} {Fourth- and sixth-order
  commutator-free {Magnus} integrators for linear and non-linear dynamical
  systems},\ }\href {https://doi.org/10.1016/j.apnum.2005.11.004} {\bibfield
  {journal} {\bibinfo  {journal} {Appl. Numer. Math.}\ }\textbf {\bibinfo
  {volume} {56}},\ \bibinfo {pages} {1519} (\bibinfo {year}
  {2006})}\BibitemShut {NoStop}%
\bibitem [{\citenamefont {Mosonyi}\ \emph {et~al.}(2008)\citenamefont
  {Mosonyi}, \citenamefont {Hiai}, \citenamefont {Ogawa},\ and\ \citenamefont
  {Fannes}}]{Mosonyi2008}%
  \BibitemOpen
  \bibfield  {author} {\bibinfo {author} {\bibfnamefont {M.}~\bibnamefont
  {Mosonyi}}, \bibinfo {author} {\bibfnamefont {F.}~\bibnamefont {Hiai}},
  \bibinfo {author} {\bibfnamefont {T.}~\bibnamefont {Ogawa}},\ and\ \bibinfo
  {author} {\bibfnamefont {M.}~\bibnamefont {Fannes}},\ }\bibfield  {title}
  {\bibinfo {title} {Asymptotic distinguishability measures for shift-invariant
  quasifree states of fermionic lattice systems},\ }\href
  {https://doi.org/10.1063/1.2953473} {\bibfield  {journal} {\bibinfo
  {journal} {J. Math. Phys.}\ }\textbf {\bibinfo {volume} {49}},\ \bibinfo
  {pages} {072104} (\bibinfo {year} {2008})}\BibitemShut {NoStop}%
\bibitem [{\citenamefont {Swingle}\ and\ \citenamefont
  {Wang}(2019)}]{SwingleWang2019}%
  \BibitemOpen
  \bibfield  {author} {\bibinfo {author} {\bibfnamefont {B.~G.}\ \bibnamefont
  {Swingle}}\ and\ \bibinfo {author} {\bibfnamefont {Y.}~\bibnamefont {Wang}},\
  }\bibfield  {title} {\bibinfo {title} {Recovery map for fermionic {Gaussian}
  channels},\ }\href {https://doi.org/10.1063/1.5093326} {\bibfield  {journal}
  {\bibinfo  {journal} {J. Math. Phys.}\ }\textbf {\bibinfo {volume} {60}},\
  \bibinfo {pages} {072202} (\bibinfo {year} {2019})}\BibitemShut {NoStop}%
\bibitem [{\citenamefont {Guo}\ \emph {et~al.}(2026)\citenamefont {Guo},
  \citenamefont {Rajabpour},\ and\ \citenamefont {Zhang}}]{Guo2026}%
  \BibitemOpen
  \bibfield  {author} {\bibinfo {author} {\bibfnamefont {Z.}~\bibnamefont
  {Guo}}, \bibinfo {author} {\bibfnamefont {M.~A.}\ \bibnamefont {Rajabpour}},\
  and\ \bibinfo {author} {\bibfnamefont {J.}~\bibnamefont {Zhang}},\ }\bibfield
   {title} {\bibinfo {title} {Efficient computation of average subsystem
  {Bures} distance between fermionic {Gaussian} states},\ }\href
  {https://doi.org/10.1103/gsrb-tsrg} {\bibfield  {journal} {\bibinfo
  {journal} {Phys. Rev. B}\ }\textbf {\bibinfo {volume} {113}},\ \bibinfo
  {pages} {205144} (\bibinfo {year} {2026})}\BibitemShut {NoStop}%
\end{thebibliography}%

\end{document}


\title{Supplemental Material for ``Mesoscopic Revivals despite Global Orthogonality at Criticality''}

\author{Jinfu Gu}
\affiliation{School of Physics Science and Engineering, Tongji University, Shanghai 200092, China}

\author{Xingze Qiu}
\email{xingze@tongji.edu.cn}
\affiliation{School of Physics Science and Engineering, Tongji University, Shanghai 200092, China}

\date{\today}

\maketitle

This Supplemental Material (SM) provides complete analytical proofs, generalizations, and numerical benchmarks supporting the main text. Throughout, unprefixed equation and figure numbers [Eqs.~(1)--(6) and Figs.~1 and~2] refer to the main text, whereas all sections, equations, figures, tables, theorems, and lemmas prefixed with ``S'' refer to this SM. Sections~\ref{app:prep} and~\ref{app:rephasing} establish the critical preparation spectrum, the global return probability and loss in Eqs.~(1) and~(2), and the mesoscopic cycle; Sec.~\ref{app:spatial} derives the revival bound in Eq.~(3), the discrimination scale and exact crossover in Eqs.~(4) and~(5), and the regional Gaussian measurement protocol; Sec.~\ref{app:control} proves uniform preservation of regional states and the minimum-jerk law in Eq.~(6); and Secs.~\ref{app:general} and~\ref{app:numerics} generalize the scaling law and give numerical benchmarks. For positive sequences, $x \ll y$, $x \sim y$, $x \lesssim y$, and $x \asymp y$ mean $x/y \to 0$, $x/y \to 1$, $x \le C y$, and $0 < \liminf(x/y) \le \limsup(x/y) < \infty$. We use trace norm $\|M\|_1 = \Tr\sqrt{M^\dagger M}$, Frobenius norm $\|M\|_{\Frob} = \sqrt{\Tr(M^\dagger M)}$, operator norm $\|M\|_{\opnorm}$, squared-overlap fidelities $F(\psi,\phi) = |\langle\psi|\phi\rangle|^2$ and $F_U(\rho,\sigma) = \|\sqrt{\rho}\sqrt{\sigma}\|_1^2$ (with $f_U = \sqrt{F_U}$), and affinity $\mathcal{A}(\rho,\sigma) = \Tr(\sqrt{\rho}\sqrt{\sigma})$. Generic positive constants $C$ may depend on the fixed parameters $m_i$ and $f$ (and subscripted parameters such as $u, q_{\max}, \eta, \zeta_{\mathrm{b}}, \theta, \gamma$), but never on $L, \xi, k$, or $\Delta$.

\tableofcontents

\section{Critical Preparation}
\label{app:prep}

This section characterizes the quantum state $\ket{\Psi(0)}$ prepared by ramping the transverse-field Ising ring to criticality ($g = 1$) at $t = 0$. We establish the two momentum regimes underlying the main text, namely the low-momentum Kibble--Zurek (KZ) core ($k \asymp \xi^{-1}$), where excitations and pair coherences remain order unity, and the post-KZ algebraic tail ($\xi^{-1} \ll k \ll 1$), where halting the linear ramp at finite slope leaves $p_k \sim (64\xi^4 k^4)^{-1}$.

\subsection{Mode decomposition and excitation bounds}
\label{subapp:gronwall}

In the conserved even-parity sector ($\Pi = \prod_{j=1}^L Z_j = +1$), introducing Jordan--Wigner (JW) fermions $f_j = (\prod_{r<j} Z_r)(X_j + \ii Y_j)/2$~\cite{LiebSchultzMattis1961} gives $Z_j = 1 - 2f_j^\dagger f_j$ and $X_j X_{j+1} = (f_j^\dagger - f_j)(f_{j+1}^\dagger + f_{j+1})$ for $j = 1, \dots, L - 1$, while the boundary bond acquires the parity factor $-\Pi$ and enforces antiperiodic Neveu--Schwarz ($\NS$) boundary conditions $f_{L+1} = -f_1$. Substituting these identities maps $H(g) = -\sum_{j=1}^L (X_j X_{j+1} + g Z_j)$ onto quadratic fermions. Preparation starts at $t = -\tau$ in the even-parity ground state at fixed $g_i = 1 + m_i > 1$, ramps the detuning $m(t) = g(t) - 1$ to criticality ($g = 1$) at $t = 0$, and then holds $g = 1$ fixed so that $\ket{\Psi(0)}$ evolves freely under $H(1)$ as $\ket{\Psi(t)} = {\rm exp}[-\ii H(1) t]\ket{\Psi(0)}$ for $t \ge 0$. Because $H(g)$ stays quadratic in fermions throughout both stages, $\ket{\Psi(t)}$ remains a pure fermionic Gaussian state at all times. Expanding over all positive and negative $\NS$ momenta,
\begin{equation}
    f_j = \frac{\ee^{-\ii\pi/4}}{\sqrt{L}}\sum_{k\in\NS} \ee^{\ii k j} c_k, \qquad
    k_\mu = \frac{(2\mu+1)\pi}{L}, \qquad \mu = 0, 1, \dots, \frac{L}{2} - 1,
    \label{eq:app_ns_fourier}
\end{equation}
with negative momenta $-k_\mu$ and spacing $\delta k = 2\pi/L$, diagonalizes the hopping and field terms while rotating the ordinary Fourier pairing term $-2\ii\sum_{k>0}\sin k(c_k^{(0)\dagger} c_{-k}^{(0)\dagger} - c_{-k}^{(0)} c_k^{(0)})$ (defined for $c_k^{(0)} = \ee^{-\ii\pi/4}c_k$) into real symmetric form via $c_k^{(0)\dagger} c_{-k}^{(0)\dagger} = \ii c_k^\dagger c_{-k}^\dagger$ and $c_{-k}^{(0)} c_k^{(0)} = -\ii c_{-k} c_k$, yielding
\begin{equation}
    H(g) = 2\sum_{k>0}\Bigl[(g - \cos k)\bigl(c_k^\dagger c_k + c_{-k}^\dagger c_{-k} - 1\bigr) + \sin k\bigl(c_k^\dagger c_{-k}^\dagger + c_{-k} c_k\bigr)\Bigr].
    \label{eq:app_full_mom_ham}
\end{equation}
Since $H(g)$ conserves $c_k^\dagger c_k - c_{-k}^\dagger c_{-k}$ and the initial ground state obeys $(c_k^\dagger c_k - c_{-k}^\dagger c_{-k})\ket{\Psi(-\tau)} = 0$, single-occupancy states remain unpopulated, and the evolution decouples into $L/2$ independent two-level momentum-pair blocks spanned by $\ket{\uparrow_k} = c_k^\dagger c_{-k}^\dagger\ket{0}$ and $\ket{\downarrow_k} = \ket{0}$. Each block obeys $\ii\partial_t\ket{\psi_k(t)} = H_k(t)\ket{\psi_k(t)}$ with
\begin{equation}
    H_k(t) = 2\bigl[z_k(t)\sigma_z + h_k\sigma_x\bigr], \qquad
    z_k(t) = m(t) + d_k, \qquad d_k = 1 - \cos k = 2\sin^2(k/2), \qquad h_k = \sin k,
    \label{eq:app_bdg_ham}
\end{equation}
where $\sigma_x, \sigma_z$ act on the pair subspace.

For $0 < k < \pi$ and $m(t) \ge 0$, the instantaneous single-quasiparticle energy is $\varepsilon_k(t) = 2\sqrt{z_k^2(t) + h_k^2}$, which reduces at criticality ($m = 0$) to $\varepsilon_k = 4\sin(k/2) = 2k - k^3/12 + O(k^5)$ (extended evenly to $k < 0$). Its linear branch sets the group velocity $v_g = 2$ and ballistic rephasing time $T = L/v_g = L/2$. The instantaneous pair gap is $\Omega_k(t) = 2\varepsilon_k(t)$, the mixing angle is $\theta_k(t) = \arctan[h_k/z_k(t)] \in (0, \pi/2)$, and the instantaneous eigenstates are $\ket{g_k(t)} = (-\sin[\theta_k(t)/2], \cos[\theta_k(t)/2])^{\mathsf{T}}$ and $\ket{e_k(t)} = (\cos[\theta_k(t)/2], \sin[\theta_k(t)/2])^{\mathsf{T}}$, which satisfy $\langle e_k(t)|\partial_t g_k(t)\rangle = -\dot{\theta}_k(t)/2$. Differentiating $\tan\theta_k(t) = h_k/[m(t) + d_k]$ gives $\dot{\theta}_k(t)/2 = -2h_k\dot{m}(t)/\varepsilon_k^2(t) \ge 0$. Expanding $\ket{\psi_k(t)} = a_{g,k}(t)\ee^{\ii\phi_k(t)/2}\ket{g_k(t)} + a_{e,k}(t)\ee^{-\ii\phi_k(t)/2}\ket{e_k(t)}$ with dynamical pair phase $\phi_k(t) = \int_{-\tau}^t \Omega_k(t')\,\dd t'$ yields (suppressing the subscript $k$ on $a_e, a_g$ at fixed $k$)
\begin{equation}
    \dot{a}_e = \frac{\dot{\theta}_k(t)}{2}\ee^{\ii\phi_k(t)} a_g, \qquad
    \dot{a}_g = -\frac{\dot{\theta}_k(t)}{2}\ee^{-\ii\phi_k(t)} a_e, \qquad
    \frac{\dot{\theta}_k(t)}{2} = -\frac{2 h_k \dot{m}(t)}{\varepsilon_k^2(t)} \ge 0,
    \label{eq:app_coupled_system}
\end{equation}
with $a_g(-\tau) = 1$, $a_e(-\tau) = 0$, and $|a_g(t)|^2 + |a_e(t)|^2 = 1$. At $t = 0$, writing $\ket{\psi_k(0)} = b_{g,k}\ket{g_k(0)} + b_{e,k}\ket{e_k(0)}$ defines the excited-pair probability $p_{\nu,k} = |b_{e,k}|^2 = |a_e(0)|^2$ and pair coherence $C_{\nu,k}(0) = b_{e,k}^* b_{g,k} = a_e(0)^* a_g(0)\ee^{\ii\phi_k(0)}$, where $\nu$ denotes either Protocol~I or any fixed terminal-smoothing profile $f$ (with Protocol~II corresponding to $f = P_5$), linked by pure-state normalization $|C_{\nu,k}(t)|^2 = p_{\nu,k}(1 - p_{\nu,k})$. Under free evolution under $H(1)$ for $t \ge 0$, $\ket{\psi_k(t)} = b_{g,k}\ee^{\ii\varepsilon_k t}\ket{g_k(0)} + b_{e,k}\ee^{-\ii\varepsilon_k t}\ket{e_k(0)}$, so every $p_{\nu,k}$ is conserved, $C_{\nu,k}(t) = C_{\nu,k}(0)\ee^{2\ii\varepsilon_k t}$, and the single-block return probability is
\begin{equation}
    F_k(t) = \bigl|\langle\psi_k(0)|\psi_k(t)\rangle\bigr|^2
    = \bigl|(1 - p_{\nu,k})\ee^{\ii\varepsilon_k t} + p_{\nu,k}\ee^{-\ii\varepsilon_k t}\bigr|^2
    = 1 - 4p_{\nu,k}(1 - p_{\nu,k})\sin^2(\varepsilon_k t),
    \label{eq:app_single_mode_echo}
\end{equation}
whose product over $k > 0$ gives Eq.~(1) of the main text with single-mode loss $x_{\nu,k}(t) \equiv 4p_{\nu,k}(1 - p_{\nu,k})\sin^2(\varepsilon_k t)$.

Away from the KZ momentum scale, the pair gap $\Omega_k(t)$ is much larger than the eigenbasis rotation rate $\dot{\theta}_k(t)$, so the phase factor $\ee^{\ii\phi_k(t)}$ oscillates rapidly. Defining the first-order adiabatic amplitude $B_1(t) \equiv \dot{\theta}_k(t)/[2\ii\Omega_k(t)] = \ii h_k\dot{m}(t)/\varepsilon_k^3(t)$ lets us rewrite the integrand of $\dot{a}_e$ as $\frac{\dot{\theta}_k}{2}\ee^{\ii\phi_k}a_g\,\dd t = B_1 a_g\,\dd(\ee^{\ii\phi_k})$. Integrating by parts on $[-\tau, t_*]$ ($t_* \in [-\tau, 0]$) and substituting $\dot{a}_g$ from Eq.~\eqref{eq:app_coupled_system} separates the endpoint boundary excitation from oscillatory interior evolution,
\begin{equation}
    a_e(t_*) = \eval{B_1(t)\ee^{\ii\phi_k(t)} a_g(t)}_{-\tau}^{t_*}
    - \int_{-\tau}^{t_*} \ee^{\ii\phi_k(t)} a_g(t)\,\dd B_1(t)
    + \int_{-\tau}^{t_*} B_1(t)\frac{\dot{\theta}_k(t)}{2} a_e(t)\,\dd t.
    \label{eq:app_exact_ibp}
\end{equation}
Let $\TV_{[-\tau,0]}(B_1) = \int_{-\tau}^0 |\dot{B}_1(t)|\,\dd t$ denote the total variation of $B_1$, and define $\mathcal{K}_1 \equiv \|B_1\|_\infty + |B_1(-\tau)| + \TV_{[-\tau,0]}(B_1)$ and $I_1 \equiv \int_{-\tau}^0 |B_1(t)\dot{\theta}_k(t)/2|\,\dd t$. Because $|a_g(t)| \le 1$, Eq.~\eqref{eq:app_exact_ibp} yields $|a_e(t_*)| \le \mathcal{K}_1 + \int_{-\tau}^{t_*} |B_1(t)\dot{\theta}_k(t)/2|\,|a_e(t)|\,\dd t$, and Gr{\"o}nwall's inequality immediately gives $\sup_{-\tau\le t_*\le 0}|a_e(t_*)| \le \mathcal{K}_1 \ee^{I_1}$.

Under Protocol~I ($m_{\mathrm{I}}(t) = -t/\xi^2$, $\xi = \sqrt{\tau/m_i}$) or any piecewise terminal schedule $m_f(t) = (\Delta/\xi^2)f(-t/\Delta)$ on $[-\Delta, 0]$ ($0 < \Delta \le \tau$; see Sec.~\ref{subapp:stieltjes_equivalence}) with a fixed monotone profile $f \in C^2([0, 1])$ satisfying $f(0) = 0$, $f(1) = f'(1) = 1$, and $f'(v) \ge 0$ (including Protocol~II), $m(t) \ge 0$ is nonincreasing with $\|\dot{m}\|_\infty \le V_{\max}/\xi^2$, where $V_{\max} \equiv \max(1, \|f'\|_\infty)$. For $0 < k \le k_0 = \pi/4$, where $h_k \asymp k$, changing variables to $z = m(t) + d_k$ ($|\dot{m}|\,\dd t = -\dd z$) bounds $I_1$ independently of $m_i$,
\begin{equation}
    I_1 = \int_{-\tau}^0 \frac{2 h_k^2 \dot{m}^2}{\varepsilon_k^5}\,\dd t
    \le \frac{V_{\max} h_k^2}{16\xi^2}\int_0^\infty \frac{\dd z}{(z^2 + h_k^2)^{5/2}}
    = \frac{V_{\max}}{24\xi^2 h_k^2}.
    \label{eq:app_I1_bound}
\end{equation}
Because $f'(1) = 1$ keeps $\dot{m}(t)$ and $B_1(t)$ continuous at the join $t = -\Delta$ and $\int_{-\Delta}^0 |\ddot{m}_f(t)|\,\dd t = \xi^{-2}\int_0^1 |f''(v)|\,\dd v$ is independent of $\Delta$, integrating $\dot{B}_1 = \ii h_k(\ddot{m}/\varepsilon_k^3 - 12 z_k\dot{m}^2/\varepsilon_k^5)$ with $\varepsilon_k \ge 2h_k$ bounds $\mathcal{K}_1 + I_1 \le C/(\xi^2 h_k^2)$ on $0 < k \le k_0$ uniformly in $\Delta$. On $k_0 < k < \pi$, $\varepsilon_k(t)$ stays bounded away from zero, giving $\mathcal{K}_1 \le C\sin k/\xi^2$ and $I_1 \le C\sin^2 k/\xi^2$. Combining unitarity ($|a_e| \le 1$, controlling the KZ core) with the Gr{\"o}nwall bound (controlling the post-KZ tail) yields a uniform full-band envelope across $0 < k < \pi$ and all ramp times $t \in [-\tau, 0]$ for Protocol~I and every such profile $f$,
\begin{equation}
    \sup_{-\tau \le t \le 0} |a_{e,\nu,k}(t)| \le C\min\bigl\{1, (\xi k)^{-2}\bigr\}, \qquad
    p_{\nu,k} \le C\min\bigl\{1, (\xi k)^{-4}\bigr\}.
    \label{eq:app_full_band_envelope}
\end{equation}

\subsection{Kibble--Zurek scaling limit}
\label{subapp:weber_matching}

We next determine the exact scaling limit of the prepared state on the low-momentum KZ core ($q = k\xi \in [0, q_{\max}]$), which controls the mesoscopic relaxation and revival cycle in Sec.~\ref{app:rephasing}. Rescaling time by $\tilde{t} = t/\xi \in [-m_i\xi, 0]$ converts the Protocol~I generator to
\begin{equation}
    \xi H_{q/\xi}(\xi\tilde{t})
    = 2\Bigl\{\bigl[-\tilde{t} + \xi\bigl(1 - \cos(q/\xi)\bigr)\bigr]\sigma_z + \xi\sin(q/\xi)\sigma_x\Bigr\},
    \label{eq:app_rescaled_generator}
\end{equation}
which converges to the continuum half-Landau--Zener generator $H_{\mathrm{KZ}}(q,\tilde{t}) = 2(-\tilde{t}\sigma_z + q\sigma_x)$ with uniform error $O_{q_{\max}}(\xi^{-1})$ on $[0, q_{\max}] \times [-S, 0]$ (continuously extending the lattice pair Hamiltonian and its prepared projector $\mathcal{P}_{\xi,\nu}(q)$ to $q = 0$ by their right-hand limits $q \downarrow 0$). For fixed $m_i > 0$, choose $S \ge 2q_{\max} + 1$ and $\xi > S/m_i$. Prior to $\tilde{t} = -S$, the instantaneous gap exceeds $2S/\xi$, so Eq.~\eqref{eq:app_exact_ibp} bounds the excited amplitude of both the lattice evolution and the incoming continuum solution at $\tilde{t} = -S$ by $O_{q_{\max}}(S^{-3} + \xi^{-3})$, while their instantaneous ground-state projectors differ by $O_{q_{\max}}((\xi S)^{-1})$. Integrating the unitary Duhamel formula across $[-S, 0]$ adds $C_{q_{\max}} S/\xi$, giving for $\mathcal{P}_{\xi,\nu}(q) = \ketbra{\psi_{q/\xi}(0)}$
\begin{equation}
    \sup_{0 \le q \le q_{\max}} \|\mathcal{P}_{\xi,\mathrm{I}}(q) - \mathcal{P}_*(q)\|_{\opnorm}
    \le C_{q_{\max}}\!\left(S^{-3} + \frac{1}{\xi S} + \frac{S}{\xi}\right) + C_{q_{\max},m_i}\xi^{-3}.
    \label{eq:app_projector_matching}
\end{equation}
Taking $\xi \to \infty$ at fixed $S$ and then $S \to \infty$ yields $\lim_{\xi\to\infty}\sup_{0 \le q \le q_{\max}} \|\mathcal{P}_{\xi,\mathrm{I}}(q) - \mathcal{P}_*(q)\|_{\opnorm} = 0$. For any fixed terminal profile $f$ satisfying the assumptions of Sec.~\ref{subapp:stieltjes_equivalence}, the terminal Duhamel estimate in Eq.~\eqref{eq:app_duhamel_terminal} shows $\sup_{0 \le q \le q_{\max}}\|\mathcal{P}_{\xi,\mathrm{I}}(q) - \mathcal{P}_{\xi,f}(q)\|_{\opnorm} \le 2c_f(\Delta/\xi)^2 \to 0$ whenever $\Delta \ll \xi$ (with $2c_{P_5} = 1/5$ for Protocol~II), yielding the same continuum KZ limit.

To obtain closed-form expressions for the continuum occupation $p_*(q)$ and complex pair coherence $C_*(q)$, write $\psi_q(\tilde{t}) = (u_q(\tilde{t}), v_q(\tilde{t}))^{\mathsf{T}}$ in the $\sigma_z$ basis. Solving the second component of $\ii\partial_{\tilde{t}}\psi_q = 2(-\tilde{t}\sigma_z + q\sigma_x)\psi_q$ for $u_q = (\ii\,\dd v_q/\dd\tilde{t} - 2\tilde{t}v_q)/(2q)$ and substituting into the first gives $\dd^2 v_q/\dd\tilde{t}^2 + (4\tilde{t}^2 + 4q^2 + 2\ii)v_q = 0$. Setting $z = -2\ee^{\ii\pi/4}\tilde{t}$ transforms this into Weber's parabolic cylinder equation $\dd^2 v_q/\dd z^2 + (\nu + 1/2 - z^2/4)v_q = 0$ of index $\nu = -\ii q^2$~\cite{BialonczykDamski2018,DLMF,Olver2010}. As $\tilde{t} \to -\infty$, $\arg z = \pi/4 \in (-3\pi/4, 3\pi/4)$, so $D_\nu(z) \sim \ee^{-z^2/4} z^\nu = \ee^{-\ii\tilde{t}^2} z^\nu$ yields $\ii\,\dd v_q/\dd\tilde{t} \sim 2\tilde{t}v_q$, canceling the leading term in $u_q$ and uniquely matching the incoming ground-state ray ($u_q/v_q \to 0$). At $\tilde{t} = 0$, $r_{\mathrm{W}}(q) \equiv u_q(0)/v_q(0) = -\ii\ee^{\ii\pi/4} q^{-1} D_\nu'(0)/D_\nu(0)$; applying $D_\nu(0) = 2^{\nu/2}\sqrt{\pi}/\Gamma[(1-\nu)/2]$, $D_\nu'(0) = -2^{(\nu+1)/2}\sqrt{\pi}/\Gamma(-\nu/2)$~\cite{DLMF}, and $\Gamma(1 + \ii q^2/2) = (\ii q^2/2)\Gamma(\ii q^2/2)$, and projecting $\psi_q(0) \propto (r_{\mathrm{W}}(q), 1)^{\mathsf{T}}$ onto the critical continuum eigenstates $\ket{g_*} = (-1, 1)^{\mathsf{T}}/\sqrt{2}$ and $\ket{e_*} = (1, 1)^{\mathsf{T}}/\sqrt{2}$ yields (defining $q = 0$ by $q \downarrow 0$)
\begin{equation}
    r_{\mathrm{W}}(q) = -\frac{q\ee^{\ii\pi/4}}{\sqrt{2}}
    \frac{\Gamma[(1 + \ii q^2)/2]}{\Gamma(1 + \ii q^2/2)}, \qquad
    p_*(q) = \frac{|1 + r_{\mathrm{W}}(q)|^2}{2\bigl[1 + |r_{\mathrm{W}}(q)|^2\bigr]}, \qquad
    C_*(q) = \frac{[1 + r_{\mathrm{W}}(q)]^*[1 - r_{\mathrm{W}}(q)]}{2\bigl[1 + |r_{\mathrm{W}}(q)|^2\bigr]}.
    \label{eq:app_weber_ratio}
\end{equation}
Setting $\zeta = q^2/2$ and applying the Gamma reflection identities $|\Gamma(1/2 + \ii\zeta)|^2 = \pi/\cosh(\pi\zeta)$ and $|\Gamma(1 + \ii\zeta)|^2 = \pi\zeta/\sinh(\pi\zeta)$ gives $|r_{\mathrm{W}}(q)|^2 = \tanh(\pi q^2/2)$, whence $(1 - \tanh\pi\zeta)/(1 + \tanh\pi\zeta) = \ee^{-2\pi\zeta} = \ee^{-\pi q^2}$ and
\begin{equation}
    \Re C_*(q) = \frac{1 - |r_{\mathrm{W}}(q)|^2}{2\bigl[1 + |r_{\mathrm{W}}(q)|^2\bigr]} = \frac{1}{2}\ee^{-\pi q^2}, \qquad
    |1 - 2p_*(q)| = \sqrt{1 - 4|C_*(q)|^2} \le \sqrt{1 - \ee^{-2\pi q^2}}.
    \label{eq:app_continuum_core_identities}
\end{equation}
At large $q$, Stirling's ratio expansion $\Gamma(1/2 + \ii\zeta)/\Gamma(1 + \ii\zeta) = (\ii\zeta)^{-1/2}[1 + \ii/(8\zeta) + O(\zeta^{-2})]$ gives $r_{\mathrm{W}}(q) = -1 - \ii/(4q^2) + O(q^{-4})$, showing that the continuum KZ spectrum already carries the algebraic tail $p_*(q) = (64q^4)^{-1} + O(q^{-6})$. These identities determine both the nonvanishing initial regional coherence ($\Re C_*$) and the asymmetric pulse waveform ($\Im C_*$) in Sec.~\ref{subapp:mesoscopic_cycle}. Establishing the algebraic tail uniformly on the moving lattice dephasing band requires the lattice analysis below.

\subsection{Algebraic excitation tail}
\label{subapp:moving_band}

For any monotone schedule obeying Eq.~\eqref{eq:app_full_band_envelope}, integrating the second equation of Eq.~\eqref{eq:app_coupled_system} directly with $\dot{\theta}_k \ge 0$ and $\int_{-\tau}^0 (\dot{\theta}_k/2)\,\dd t = [\theta_k(0) - \theta_k(-\tau)]/2 \le \pi/4$ gives a uniform bound on the ground-state amplitude across the entire ramp,
\begin{equation}
    \sup_{-\tau \le t \le 0} |a_{g,\nu,k}(t) - 1|
    \le \frac{\pi}{4}\sup_{-\tau \le t \le 0}|a_{e,\nu,k}(t)|
    = O\bigl((\xi k)^{-2}\bigr) \qquad (0 < k \le \pi/4).
    \label{eq:app_ag_uniform_bound}
\end{equation}
For Protocol~I ($\dot{m}_{\mathrm{I}} = -\xi^{-2}$, $\ddot{m}_{\mathrm{I}} = 0$), defining the second-order amplitude $B_2(t) \equiv \dot{B}_1(t)/[\ii\Omega_k(t)] = -6h_k z_k/(\xi^4\varepsilon_k^6)$ lets us write $\ee^{\ii\phi_k}\dot{B}_1\,\dd t = B_2\,\dd(\ee^{\ii\phi_k})$. Integrating the $\dd B_1$ term in Eq.~\eqref{eq:app_exact_ibp} by parts once more separates the critical stopping discontinuity at $t = 0$ from the starting boundary at $t = -\tau$,
\begin{equation}
    a_e(0) = \eval{(B_1 - B_2)\ee^{\ii\phi_k}a_g}_{-\tau}^{0^-}
    + \int_{-\tau}^0 \ee^{\ii\phi_k(t)}a_g(t)\,\dd B_2(t)
    + \int_{-\tau}^0 (B_1 - B_2)\frac{\dot{\theta}_k(t)}{2} a_e(t)\,\dd t.
    \label{eq:app_second_ibp}
\end{equation}
On $0 < k \le \pi/4$ with $\alpha_k \equiv (\xi h_k)^{-2} \le 1$, substituting $z = m_{\mathrm{I}}(t) + d_k$ ($\dd t = -\xi^2\dd z$, $\varepsilon_k = 2\sqrt{z^2 + h_k^2}$) bounds every interior variation and feedback integral uniformly by $O(\alpha_k^2)$. For example,
\begin{equation}
    \int_{-\tau}^0 |B_2(t)|\frac{\dot{\theta}_k(t)}{2}\,\dd t
    \le \frac{12 h_k^2}{256\xi^4}\int_0^\infty \frac{z\,\dd z}{(z^2 + h_k^2)^4}
    = \frac{1}{128(\xi h_k)^4} = O(\alpha_k^2),
    \label{eq:app_euler_beta_example}
\end{equation}
and the remaining $\dd B_2$ and $B_1 a_e$ integrals follow identically from convergent Euler beta integrals. At the gapped starting boundary $t = -\tau$, $\varepsilon_k(-\tau) \ge 2m_i > 0$ gives
\begin{equation}
    B_1(-\tau) = -\frac{\ii\sin k}{8\xi^2\bigl[(m_i + 1 - \cos k)^2 + \sin^2 k\bigr]^{3/2}}
    = O\!\left(\frac{|\sin k|}{\xi^2}\right).
    \label{eq:app_B1_start_mi}
\end{equation}
Relative to the critical-endpoint term $|B_1(0^-)| = h_k/[\xi^2\varepsilon_k^3] \sim (8\xi^2 k^2)^{-1}$, the starting term is suppressed by $(k/m_i)^3 \to 0$ whenever $k \to 0$. Combining Eq.~\eqref{eq:app_second_ibp} with Eq.~\eqref{eq:app_ag_uniform_bound} yields $a_e(0) = B_1(0^-)\ee^{\ii\phi_k(0)}a_g(0) + O(\alpha_k^2 + |\sin k|/\xi^2)$ and $|a_g(0)|^2 = 1 - O(\alpha_k^2)$. In $C_{\mathrm{I},k}(0) = a_e(0)^* a_g(0)\ee^{\ii\phi_k(0)}$, both $\ee^{\ii\phi_k(0)}$ and the phase of $a_g(0)$ cancel identically from the leading term. For any post-core momentum sequence satisfying $\xi^{-1} \ll k \ll 1$~\cite{DeGrandiPolkovnikov2010,DeGrandi2010PRB,Fei2020},
\begin{equation}
    p_{\mathrm{I},k} \sim \frac{1}{64\xi^4 k^4}, \qquad
    C_{\mathrm{I},k}(0) = \frac{\ii\sin k}{\xi^2[4\sin(k/2)]^3}
    + O\!\left[(\xi k)^{-4} + \frac{|\sin k|}{\xi^2}\right].
    \label{eq:app_moving_band_p_and_C}
\end{equation}
In particular, whenever $L \ll \xi^3$, Eq.~\eqref{eq:app_moving_band_p_and_C} holds uniformly across every compact moving band $y = k/k_c \in [y_{\min}, y_{\max}] \subset (0, \infty)$ with $k_c \equiv (24/L)^{1/3}$ defined in Sec.~\ref{subapp:loss_and_clock}. Physically, because the starting-boundary term vanishes relative to $B_1(0^-)$, the leading algebraic excitation tail is controlled locally by the finite ramp slope at criticality and is independent of the fixed initial detuning $m_i$.

\section{Global Loss and Mesoscopic Revival}
\label{app:rephasing}

This section derives the coexistence of global orthogonality and mesoscopic revival across $\xi^2 \ll L \ll \xi^3$. Section~\ref{subapp:loss_and_clock} computes the exact leading global return loss at $T = L/2$ and rules out removal by small time shifts; Sec.~\ref{subapp:parity_projection} bounds the effect of projecting the generalized Gibbs ensemble (GGE) onto the physical even-parity sector; and Sec.~\ref{subapp:mesoscopic_cycle} proves the full three-stage mesoscopic cycle on growing intervals $\ell \asymp \xi$.

\subsection{Global return loss}
\label{subapp:loss_and_clock}

At the first ballistic rephasing time $T = L/v_g = L/2$, every positive $\NS$ momentum $k_\mu = (2\mu+1)\pi/L$ satisfies $L k_\mu = (2\mu+1)\pi$, so $\sin^2(\varepsilon_{k_\mu} T) = \sin^2\delta_{k_\mu}$ isolates the cubic dispersion residual
\begin{equation}
    \delta_k \equiv \varepsilon_k T - Lk = -\frac{L k^3}{24} + O(L k^5), \qquad
    \eta_3 \equiv \frac{L}{24\xi^3},
    \label{eq:app_deltak_eta3_def}
\end{equation}
which vanishes across the KZ core ($|\delta_k| \asymp \eta_3 \to 0$) whenever $L \ll \xi^3$ and reaches order unity on the post-KZ dephasing band $k \asymp k_c \equiv (24/L)^{1/3}$.

\begin{theorem}[Global return loss and spectral distribution]
\label{thm:app_global_loss}
For Protocol~I with fixed $g_i = 1 + m_i > 1$, across $L \to \infty$ with $L \ll \xi^3$, the logarithmic return loss at $T = L/2$ obeys $\Lambda_{\mathrm{I}}(T) \sim L^2/(4608\,\xi^4)$. In particular, the following regimes arise.
\begin{enumerate}
    \item Across $\xi^2 \ll L \ll \xi^3$, Eq.~(2) of the main text holds, with $\Lambda_{\mathrm{I}}(T) \to \infty$, $F_{\mathrm{I}}(T) \to 0$, and $\xi\Lambda_{\mathrm{I}}(T)/L \to 0$.
    \item Along $L/\xi^2 \to \lambda \in (0, \infty)$, $\Lambda_{\mathrm{I}}(T) \to \lambda^2/4608$ and $F_{\mathrm{I}}(T) \to {\rm exp}(-\lambda^2/4608) \in (0, 1)$, whereas $L \ll \xi^2$ gives $F_{\mathrm{I}}(T) \to 1$.
\end{enumerate}
Whenever $L \to \infty$ and $L \ll \xi^3$, the cumulative loss fraction $W_L(y) \equiv \Lambda_{\mathrm{I}}^{-1}(T)\sum_{0<k_\mu\le y k_c} -\ln[1 - x_{\mathrm{I},k_\mu}(T)]$ converges uniformly on $y \in [0, \infty)$ to $W(y) = (6/\pi)\int_0^y z^{-4}\sin^2(z^3)\,\dd z = (2/\pi)[\operatorname{Si}(2y^3) - \sin^2(y^3)/y^3]$.
\end{theorem}

\begin{proof}
By Eqs.~\eqref{eq:app_full_band_envelope} and~\eqref{eq:app_deltak_eta3_def}, $\sin^2\delta_{k_\mu} \le C\min(1, L^2 k_\mu^6)$. On the core $k_\mu \le \xi^{-1}$, $p_{\mathrm{I},k_\mu} \le 1$ gives $x_{\mathrm{I},k_\mu}(T) \le C(L/\xi^3)^2 \le C'\eta_3^2$, whereas on the tail $k_\mu > \xi^{-1}$, $(\xi k_\mu)^{-4}\min(1, L^2 k_\mu^6)$ peaks at $k_\mu \asymp k_c$ with value $(\xi k_c)^{-4} = \eta_3^{4/3}$; hence $\max_\mu x_{\mathrm{I},k_\mu}(T) \le C(\eta_3^2 + \eta_3^{4/3}) \to 0$, and the elementary bracket
\begin{equation}
    \sum_{k>0} x_{\mathrm{I},k}(T) \le \Lambda_{\mathrm{I}}(T) \le \frac{\sum_{k>0} x_{\mathrm{I},k}(T)}{1 - \max_{k>0} x_{\mathrm{I},k}(T)}
    \label{eq:app_log_bracket}
\end{equation}
linearizes the logarithm. On the rescaled grid $y_\mu = k_\mu / k_c$ [$\delta y = 2\pi/(Lk_c) \to 0$], Eq.~\eqref{eq:app_full_band_envelope} and $L k_c^3 = 24$ provide a single integrable majorant across the entire positive $\NS$ grid $0 < k_\mu < \pi$; for $k_\mu \le \xi^{-1}$, $p_{\mathrm{I},k_\mu} \le 1$ gives $\xi^4 k_c^4 x_{\mathrm{I},k_\mu}(T) \le C(\xi k_\mu)^4 (L k_c^3)^2 y_\mu^2 \le C' y_\mu^2$, while for $k_\mu > \xi^{-1}$, $p_{\mathrm{I},k_\mu} \le C(\xi k_\mu)^{-4}$ gives $\xi^4 k_c^4 x_{\mathrm{I},k_\mu}(T) \le C'\min(y_\mu^2, y_\mu^{-4})$ (covering both $L \gg \xi$ and $L \lesssim \xi$ uniformly). By Eq.~\eqref{eq:app_moving_band_p_and_C}, $\xi^4 k_c^4 x_{\mathrm{I},k_\mu}(T)$ converges uniformly to $\sin^2(y_\mu^3)/(16 y_\mu^4)$ on every compact $[y_{\min}, y_{\max}] \subset (0, \infty)$. Taking $L \to \infty$ and then $y_{\min} \downarrow 0, y_{\max} \uparrow \infty$ gives
\begin{equation}
    \Lambda_{\mathrm{I}}(T) \sim \frac{L}{32\pi\xi^4 k_c^3}\int_0^\infty \frac{\sin^2(y^3)}{y^4}\,\dd y
    = \frac{L^2}{2304\pi\xi^4}\int_0^\infty \frac{\sin^2 z}{z^2}\,\dd z
    = \frac{L^2}{4608\,\xi^4},
    \label{eq:app_lambda_I_eval}
\end{equation}
via $z = y^3$ and $\int_0^\infty (\sin z / z)^2\,\dd z = \pi/2$, proving all regimes. Pointwise convergence of the monotone cumulative weights $W_L(y)$, continuity of $W$ with $W(0) = 0$ and $W(\infty) = 1$, and the uniform tail bounds then imply uniform convergence $W_L(y) \to W(y)$ on $[0, \infty)$. Substituting $z = u^{1/3}$ and integrating by parts once evaluates $W(y) = (2/\pi)\int_0^{y^3} u^{-2}\sin^2 u\,\dd u = (2/\pi)[\operatorname{Si}(2y^3) - \sin^2(y^3)/y^3]$, with $1 - W(1) \approx 0.4287$.
\end{proof}

\paragraph{KZ-core loss lower bound and Gaussian-core comparison.}
Fix any excited KZ subband $q = k\xi \in [a, b] \subset (0, \infty)$ (avoiding the divergent tail of $\int_0^\infty q^6 p_*(q)[1 - p_*(q)]\,\dd q$, since $p_*(q) = (64q^4)^{-1} + O(q^{-6})$ by Sec.~\ref{subapp:weber_matching}). Across $\xi \ll L \ll \xi^3$, uniform core convergence $p_{\mathrm{I},q/\xi} \to p_*(q)$ and $\delta_{q/\xi} = -(L q^3)/(24\xi^3)[1 + O(\xi^{-2})] \to 0$ yield
\begin{equation}
    \Lambda_{[a,b]}(T) = \sum_{a \le k_\mu\xi \le b} -\ln\bigl[1 - x_{\mathrm{I},k_\mu}(T)\bigr]
    \sim \frac{L^3}{288\pi\,\xi^7}\int_a^b q^6 p_*(q)\bigl[1 - p_*(q)\bigr]\,\dd q.
    \label{eq:app_core_lower_bound}
\end{equation}
Because the integral is strictly positive, the cumulative subband loss vanishes for $L \ll \xi^{7/3}$, remains finite and nonvanishing at $L \asymp \xi^{7/3}$, and diverges across $\xi^{7/3} \ll L \ll \xi^3$ (e.g., along $L \asymp \xi^{5/2}$, $\Lambda_{[a,b]}(T) \asymp \xi^{1/2}$ while $\Lambda_{\mathrm{I}}(T) \asymp \xi$). More generally, any independent-pair preparation whose coherence weights $p_k(1 - p_k)$ remain uniformly bounded away from zero on a fixed KZ subband $[a, b]$ under the same waiting Hamiltonian $H(1)$ inherits the same scaling $\Lambda_{[a,b]}(T) \asymp L^3/\xi^7$, setting $L \ll \xi^{7/3}$ as an intrinsic ceiling for restoring full global recurrence at $T$ without altering the KZ core (Sec.~\ref{app:control}). By contrast, replacing $4p_{\mathrm{I},k}(1-p_{\mathrm{I},k})$ by the Gaussian core ${\rm exp}(-\pi\xi^2 k^2)$ [Eq.~(64) of Ref.~\cite{BialonczykDamski2018}] suppresses the dephasing band exponentially, yielding $\Lambda_G(T) \sim 5L^3/(6144\pi^4\xi^7)$ and capturing only a fraction $\Lambda_G(T)/\Lambda_{\mathrm{I}}(T) \sim 15L/(4\pi^4\xi^3) \to 0$.

A natural question is whether global nonreturn at $T = L/2$ is merely a timing offset removable by slightly shifting the waiting time. Compensating an order-unity nonlinear phase on $k \asymp k_c$ requires a shift $\delta t \asymp w = k_c^{-1}$, which would induce a much larger KZ-core loss $\asymp (L/\xi)(w/\xi)^2 \asymp (\xi/w)\Lambda_{\mathrm{I}}(T) \gg \Lambda_{\mathrm{I}}(T)$. Theorem~\ref{thm:app_clock_retiming} concerns only an $O(\xi)$ neighborhood of $T$ and does not address late Poincar{\'e} recurrences.

\begin{theorem}[Stability under time shifts]
\label{thm:app_clock_retiming}
For Protocol~I across $\xi^2 \ll L \ll \xi^3$ and any fixed $c_t > 0$, $\inf_{|\delta t|\le c_t\xi}\Lambda_{\mathrm{I}}(T + \delta t) \sim L^2/(4608\,\xi^4) \to \infty$.
\end{theorem}

\begin{proof}
Any shift with $\delta t/\xi \to c \ne 0$ induces core loss $\asymp L/\xi$. Let $\delta t_* \in [-c_t\xi, c_t\xi]$ minimize $\Lambda_{\mathrm{I}}(T + \delta t)$, and set $z_* = 2\delta t_*/\xi \in [-2c_t, 2c_t]$ so that the linear phase shift on $q = k\xi$ is $\varepsilon_{q/\xi}\delta t_* \simeq z_* q$. Optimality implies $\xi\Lambda_{\mathrm{I}}(T + \delta t_*)/L \le \xi\Lambda_{\mathrm{I}}(T)/L \le C\eta_3 \to 0$. On $q \in [1/8, 1/4]$, containing $\asymp L/\xi$ modes with $p_{\mathrm{I},k}(1-p_{\mathrm{I},k}) \ge 7/64$ by Eq.~\eqref{eq:app_continuum_core_identities}, the reduced waiting phase is $\Theta_*(q) = z_* q - \eta_3 q^3 + O(\xi^{-2}(|z_*| + \eta_3))$. Any nonzero limit point of $z_*$ yields an $O(1)$ lower bound on $\xi\Lambda_{\mathrm{I}}(T + \delta t_*)/L$; hence $z_* \to 0$. Expanding $\sin^2\Theta_*(q)$ and using $(a - b)^2 \ge \frac{1}{2}a^2 - b^2$ gives $c_1 z_*^2 - c_2\eta_3^2 \le C\eta_3$, forcing $z_* = O(\eta_3^{1/2})$. On any compact moving band $0 < y_{\min} \le k/k_c \le y_{\max} < \infty$ ($\xi k_c = \eta_3^{-1/3}$), the extra phase $\varepsilon_{k_c y}\delta t_* = O_{y_{\max}}(z_*\xi k_c) = O_{y_{\max}}(\eta_3^{1/6}) \to 0$ vanishes uniformly. By nonnegativity of mode losses and Theorem~\ref{thm:app_global_loss}, $\liminf \Lambda_{\mathrm{I}}(T + \delta t_*)/\Lambda_{\mathrm{I}}(T) \ge W(y_{\max}) - W(y_{\min})$; taking $y_{\min} \downarrow 0, y_{\max} \uparrow \infty$ gives the lower bound $1$, matching $\delta t = 0$.
\end{proof}

\subsection{Regional states and parity projection}
\label{subapp:parity_projection}

For a connected spin interval $A = \{1, \dots, \ell\}$ (with complement $A^c = \{\ell + 1, \dots, L\}$), the local fermionic reduced state determines the full spin reduced density matrix $\rho_A$; when that fermionic state is Gaussian, its Majorana covariance matrix is sufficient to reconstruct $\rho_A$ completely. However, we choose the even-parity projection of the Gaussian occupation ensemble as our finite-volume GGE reference, which is generally non-Gaussian. Below we bound its trace distance to the unprojected Gaussian GGE, allowing us to apply Gaussian covariance bounds~\cite{Bittel2025} to the unprojected ensemble.

Cyclically relabel the ring so that $A = \{1, \dots, \ell\}$ avoids the JW cut. Because $\Pi = \Pi_A\Pi_{A^c}$, any globally parity-invariant state ($\Pi\rho\Pi = \rho$) satisfies $\Pi_A\rho_A\Pi_A = \Tr_{A^c}(\Pi_A\rho\Pi_A) = \Tr_{A^c}(\Pi_{A^c}\rho\Pi_{A^c}) = \rho_A$, so all parity-odd spin operators on $A$ have zero expectation value. In terms of the $2L$ Hermitian Majorana operators $a_{2j-1} = f_j + f_j^\dagger = (\prod_{r<j}Z_r)X_j$ and $a_{2j} = \ii(f_j^\dagger - f_j) = (\prod_{r<j}Z_r)Y_j$ ($\{a_m, a_n\} = 2\delta_{mn}$), the common prefix string cancels in every parity-even spin operator on $A$, placing it inside the local Majorana algebra generated by $\{a_1,\dots,a_{2\ell}\}$. Consequently, the fermionic reduced state on $\{a_1,\dots,a_{2\ell}\}$ determines the complete spin reduced density matrix $\rho_A$. Any parity-invariant state $\rho$ has real skew-symmetric covariance matrix $(\Gamma_\rho)_{mn} = \frac{\ii}{2}\Tr(\rho[a_m,a_n])$ ($\|\Gamma_\rho\|_{\opnorm} \le 1$, with $\Gamma_\rho^2 = -I$ iff $\rho$ is pure Gaussian), and any two Gaussian states on $A$ satisfy $D(\rho,\sigma) \le \frac{1}{4}\|\Gamma_\rho - \Gamma_\sigma\|_1$~\cite{Bittel2025}. Note that parity invariance alone does not imply that $\Gamma_\rho$ determines $\rho$ (for instance, $\rho_+ = \frac{1}{2}(\ketbra{00} + \ketbra{11})$ and $\rho_- = \frac{1}{2}(\ketbra{01} + \ketbra{10})$ on two modes both have $\Gamma = 0$ yet $D(\rho_+, \rho_-) = 1$).

Relative to this cut, let $n_k = \gamma_k^\dagger\gamma_k$ be the critical Bogoliubov quasiparticle number operator ($k \in \NS$), extending the occupations evenly to negative momenta by $p_{\nu,-k} = p_{\nu,k}$. Retaining only the conserved one-mode occupations $p_{\nu,k}$ and discarding pair coherences defines the Gaussian GGE $\sigma_{\nu,\NS} = \bigotimes_{k\in\NS}[(1 - p_{\nu,k})\ketbra{0_k} + p_{\nu,k}\ketbra{1_k}]$ (which reduces to $Z_\nu^{-1}{\rm exp}(-\sum_{k\in\NS}\ln[(1 - p_{\nu,k})/p_{\nu,k}]n_k)$ whenever $0 < p_{\nu,k} < 1$ for all $k$) and its even-parity projection $\sigma_{\nu,+} = P_+\sigma_{\nu,\NS}P_+/\Tr(P_+\sigma_{\nu,\NS})$, where $P_+ = (I+\Pi)/2$ and $\rho_A^{\mathrm{GGE}} \equiv \sigma_{\nu,+,\ell} = \Tr_{A^c}(\sigma_{\nu,+})$. Note that $\sigma_{\nu,\NS}$ is Gaussian with $\langle n_k n_{-k}\rangle = p_{\nu,k}^2$ (distinct from the pair-diagonal ensemble $(1 - p_{\nu,k})\ketbra{g_k} + p_{\nu,k}\ketbra{e_k}$ which has $\langle n_k n_{-k}\rangle = p_{\nu,k}$~\cite{Kormos2014}), whereas $\sigma_{\nu,+}$ is generally non-Gaussian because projecting onto $\Pi = +1$ violates Wick factorization (e.g., projecting two independent modes of occupation $p$ onto even parity gives $\langle n_1 n_2\rangle = q \ne q^2 = \langle n_1\rangle\langle n_2\rangle$ with $q = p^2/[p^2 + (1 - p)^2]$).

On growing intervals ($\ell = \lfloor u\xi \rfloor$, $2^\ell \to \infty$), convergence in normalized Hilbert--Schmidt or Frobenius metrics~\cite{FagottiEssler2013,ParezAlba2026} does not generally imply trace-distance convergence; comparing $\ketbra{0}^{\otimes \ell}$ with a product thermal state of excitation probability $p_0/\ell$ per mode gives $D \to 1 - \ee^{-p_0} > 0$, whereas the normalized Hilbert--Schmidt overlap satisfies $1 - \mathcal{F}_{\HS} \to 0$.

\begin{theorem}[Finite-volume parity projection bound]
\label{thm:app_parity_projection}
Fix the JW cut outside $A = \{1,\dots,\ell\}$, and let $\sigma_{\NS}$ be any Gaussian occupation state commuting with $\Pi = (-\ii)^L a_1\cdots a_{2L}$ whose covariance $\Gamma_{\NS}$ has at least $N_r \ge 1$ canonical eigenvalue pairs of modulus at most $r \in (0, 1)$. Then $\kappa_\ell \equiv D(\sigma_{+,\ell}, \sigma_{\NS,\ell})$ obeys
\begin{equation}
    \kappa_\ell \le \min\!\left\{1,\, \frac{2^\ell r^{N_r-\ell} + r^{N_r}}{2(1 - r^{N_r})}\right\}.
    \label{eq:app_parity_bound}
\end{equation}
For Protocol~I and any fixed terminal profile $f$ obeying Sec.~\ref{subapp:stieltjes_equivalence} across $L/\xi^2 \to \infty$ (with $\Delta/\xi \to 0$), the band $q \in [1/8, 1/4]$ provides $N_r \ge L/(8\pi\xi) - 2$ modes (counting both $+k$ and $-k$ modes) with $|1 - 2p_{\nu,k}| \le r = 3/4$, yielding for any $\ell \le u_0\xi$
\begin{equation}
    \kappa_\ell^\nu \le \exp\!\left[-\frac{\ln(4/3)}{8\pi}\frac{L}{\xi} + O(\xi)\right] \longrightarrow 0.
    \label{eq:app_kappa_decay}
\end{equation}
\end{theorem}

\begin{proof}
Write $\sigma = \sigma_{\NS}$, $\sigma_A = \Tr_{A^c}(\sigma)$, $\langle\Pi\rangle_\sigma = \Tr(\Pi\sigma)$, and $Y_A = \Tr_{A^c}(\Pi\sigma)$. Since $|\langle\Pi\rangle_\sigma| = |\Pf\Gamma_{\NS}| \le r^{N_r} < 1$, we have $\sigma_{+,A} - \sigma_A = (Y_A - \langle\Pi\rangle_\sigma\sigma_A)/(1 + \langle\Pi\rangle_\sigma)$. If $N_r < \ell$, the fraction in Eq.~\eqref{eq:app_parity_bound} exceeds $1$ and the bound holds trivially. Assume therefore $N_r \ge \ell$, and expand $Y_A$ in the $4^\ell$ orthogonal Hermitian Majorana monomials $M_J = \ii^{|J|(|J|-1)/2} a_{j_1}\cdots a_{j_{|J|}}$ ($J \subset \{1,\dots,2\ell\}$), which satisfy $\Tr_A(M_J M_{J'}) = 2^\ell\delta_{JJ'}$ and hence $\|Y_A\|_{\Frob}^2 = 2^{-\ell}\sum_J |\Tr_A(Y_A M_J)|^2$. Odd-$|J|$ terms vanish by $[\sigma, \Pi] = 0$. For $|J| = 2s$ ($s \le \ell$), $\Pi M_J = \pm M_{J^c}$ where $J^c = \{1,\dots,2L\} \setminus J$, so Wick's theorem gives $|\Tr_A(Y_A M_J)| = |\Tr(\Pi\sigma M_J)| = |\Tr(\sigma M_{J^c})| = |\Pf\Gamma_{\NS}^{(J)}|$. Deleting $2s$ Majorana coordinates from the Hermitian matrix $\ii\Gamma_{\NS}$ removes at most $2s$ eigenvalues from $[-r, r]$ by Cauchy interlacing, leaving at least $N_r - s \ge N_r - \ell$ canonical eigenvalue pairs of modulus at most $r$, whence $|\Pf\Gamma_{\NS}^{(J)}| \le r^{N_r - \ell}$. Summing over the $4^\ell/2$ even subsets gives $\|Y_A\|_{\Frob}^2 \le 2^{-\ell}(4^\ell/2) r^{2(N_r-\ell)} \le 2^\ell r^{2(N_r-\ell)}$ and thus $\|Y_A\|_1 \le \sqrt{2^\ell}\|Y_A\|_{\Frob} \le 2^\ell r^{N_r-\ell}$, proving Eq.~\eqref{eq:app_parity_bound}. Applying Eq.~\eqref{eq:app_continuum_core_identities} and the uniform continuum KZ convergence of Sec.~\ref{subapp:weber_matching} on $q \in [1/8, 1/4]$ yields Eq.~\eqref{eq:app_kappa_decay}, where the negative term dominates the $O(\xi)$ correction because $L/\xi^2 \to \infty$.
\end{proof}

\subsection{Relaxation and revival}
\label{subapp:mesoscopic_cycle}

During free evolution under $H(1)$, the mode occupations $p_k$ are conserved while the pair coherences $C_k(t) = C_k(0)\ee^{2\ii\varepsilon_k t}$ oscillate. Regional relaxation toward the GGE therefore occurs solely through real-space cancellation of coherence contributions; we now establish this three-stage cycle in trace distance on intervals growing with $\xi$.

Removing the phase in Eq.~\eqref{eq:app_ns_fourier} via $\tilde{f}_j = \ee^{\ii\pi/4}f_j$ applies the on-site orthogonal Majorana rotation $\widetilde{a} = (I_L \otimes R_0)a$ with $R_0 = \frac{1}{\sqrt{2}}\begin{psmallmatrix} 1 & -1 \\ 1 & 1 \end{psmallmatrix}$. With $n_c(k,t) = \langle c_k^\dagger c_k\rangle_t$, $s_k(t) = \langle c_k c_{-k}\rangle_t$, and $\vartheta_k = (\pi - k)/2$ ($0 < k < \pi$), inverting the critical Bogoliubov rotation yields
\begin{align}
    n_c(k,t) &= \sin^2(\vartheta_k/2) + p_k\cos\vartheta_k - \sin\vartheta_k \Re C_k(t), \nonumber \\
    s_k(t) &= \sin\vartheta_k(1/2 - p_k) - \cos\vartheta_k \Re C_k(t) + \ii\Im C_k(t),
    \label{eq:app_nc_fan}
\end{align}
extended to negative momenta by $n_c(-k,t) = n_c(k,t)$ and $s_{-k}(t) = -s_k(t)$. In the rotated basis $\widetilde{a}$, $\Gamma_{2i-2+\alpha, 2j-2+\beta}(t) = L^{-1}\sum_{k\in\NS}\ee^{\ii k(i-j)}\widehat{\Gamma}_{\alpha\beta}(k,t)$ has $2 \times 2$ momentum symbol
\begin{equation}
    \widehat{\Gamma}(k,t) = \begin{pmatrix}
        2\ii\Re s_k & 2n_c - 1 + 2\ii\Im s_k \\
        -(2n_c - 1) + 2\ii\Im s_k & -2\ii\Re s_k
    \end{pmatrix}, \qquad
    \widehat{\Gamma}(-k,t) = \overline{\widehat{\Gamma}(k,t)}.
    \label{eq:app_symbol_def}
\end{equation}
For two states sharing $p_k$ and differing by a coherence increment $z$ at $k > 0$, their symbol difference is
\begin{equation}
    \mathcal{L}_k(z) = 2\begin{pmatrix}
        -\ii\cos\vartheta_k \Re z & -\sin\vartheta_k \Re z + \ii\Im z \\
        \sin\vartheta_k \Re z + \ii\Im z & \ii\cos\vartheta_k \Re z
    \end{pmatrix}, \qquad
    \|\mathcal{L}_k(z)\|_1 = 4|z|, \qquad
    \|\mathcal{L}_k(z)\|_{\Frob}^2 = 8|z|^2,
    \label{eq:app_Lk_map}
\end{equation}
since $\mathcal{L}_k(z)^\dagger\mathcal{L}_k(z) = 4|z|^2 I_2$ (singular values $2|z|, 2|z|$). Restricting any $2 \times 2$ symbol $F(k)$ to $A = \{1,\dots,\ell\}$ gives $\mathcal{T}_{A,L}[F] = L^{-1}\sum_{k\in\NS} w_A(k)w_A(k)^\dagger \otimes F(k)$ with $w_A(k)_j = \ee^{\ii k j}$ ($\|w_A(k)\|_2^2 = \ell$). Because $\|w_A(k)w_A(k)^\dagger \otimes F(k)\|_1 = \ell\|F(k)\|_1$, the triangle inequality yields a dimension-independent compression bound controlling the entire $2\ell \times 2\ell$ regional covariance matrix,
\begin{equation}
    \|\mathcal{T}_{A,L}[F]\|_1 \le \frac{\ell}{L}\sum_{k\in\NS} \|F(k)\|_1.
    \label{eq:app_nuclear_compression}
\end{equation}
Combining $D(\rho,\sigma) \le \frac{1}{4}\|\Gamma_\rho - \Gamma_\sigma\|_1$ with Eqs.~\eqref{eq:app_Lk_map} and~\eqref{eq:app_nuclear_compression} gives, for $D_{\mathrm{eq}}(t) = D(\rho_A^{\mathrm{I}}(t), \sigma_{\mathrm{I},+,\ell})$ and $D_{\mathrm{rev}}(t) = D(\rho_A^{\mathrm{I}}(t), \rho_A^{\mathrm{I}}(0))$,
\begin{equation}
    \sup_{t \ge 0} D_{\mathrm{eq}}(t) \le C\!\left(\frac{\ell}{\xi} + \frac{\ell}{L}\right) + \kappa_\ell^{\mathrm{I}}, \qquad
    D_{\mathrm{rev}}(t) \le \min\!\left\{1,\, \frac{4\ell}{L}\sum_{k>0}|C_{\mathrm{I},k}(0)|\,|\sin(\varepsilon_k t)|\right\}.
    \label{eq:app_subkz_and_return}
\end{equation}
At $t = T$, Sec.~\ref{subapp:youla_certificates} establishes the tighter Gaussian regional bound~\eqref{eq:app_three_bounds_summary} quoted in Eq.~(3) of the main text, yielding $D_{\mathrm{rev}}(T) \le (\sqrt{u}/48)\sqrt{L/\xi^3}\,[1 + o(1)]$.

To witness KZ-core coherence and midperiod sign inversion on $A$, define the normalized wave-packet mode $f_A = \ell^{-1/2}\sum_{j=1}^\ell f_j$ ($\{f_A, f_A^\dagger\} = 1$) centered at zero momentum, together with its parity-even occupation $N_A = f_A^\dagger f_A$ (eigenvalues $0, 1$, so $\|N_A - I/2\|_{\opnorm} = 1/2$). Its momentum weight $|\sum_{j=1}^\ell \ee^{\ii k j}|^2 = [\sin(\ell k/2)/\sin(k/2)]^2$ concentrates on $k \asymp \ell^{-1} \asymp \xi^{-1}$, directly probing the KZ core. Define
\begin{equation}
    B(u) \equiv \frac{1}{4\pi u}\int_0^u\int_0^u \ee^{-(x-y)^2/(4\pi)}\,\dd x\,\dd y
    = \frac{1}{2}\operatorname{erf}\!\left(\frac{u}{2\sqrt{\pi}}\right) - \frac{1 - \ee^{-u^2/(4\pi)}}{u} > 0,
    \label{eq:app_Bwp_def}
\end{equation}
with $B(1) \approx 0.0785$ and $\lim_{u\to\infty} B(u) = 1/2$. The projected and unprojected wave-packet occupation shifts relative to the GGE, $\delta N_\ell^{(+)}(t) \equiv \Tr\{N_A[\rho_A^{\mathrm{I}}(t) - \sigma_{\mathrm{I},+,\ell}]\}$ and $\widetilde{\delta N}_\ell(t) \equiv \Tr\{N_A[\rho_A^{\mathrm{I}}(t) - \sigma_{\mathrm{I},\NS,\ell}]\}$, satisfy $|\delta N_\ell^{(+)}(t) - \widetilde{\delta N}_\ell(t)| \le \kappa_\ell^{\mathrm{I}}$, $|\delta N_\ell^{(+)}(t)| \le D_{\mathrm{eq}}(t)$, and $|\widetilde{\delta N}_\ell(t) - \widetilde{\delta N}_\ell(0)| \le D_{\mathrm{rev}}(t)$.

\begin{theorem}[Complete mesoscopic cycle on $0 \le t \le T$]
\label{thm:app_mesoscopic_cycle}
For Protocol~I with fixed $g_i > 1$ across $\xi^2 \ll L \ll \xi^3$, let $\ell = \lfloor u\xi \rfloor$ ($u > 0$ fixed) and $d_L(t) = \min\{t,\, |t - T/2|,\, T - t\}$. Then
\begin{equation}
    \lim_{M_R\to\infty}\limsup_{\xi\to\infty}\sup_{\substack{0 \le t \le T \\ d_L(t) \ge M_R\xi}} D_{\mathrm{eq}}(t) = 0, \qquad
    \lim_{\xi\to\infty} D_{\mathrm{rev}}(T) = 0,
    \label{eq:app_meso_upper}
\end{equation}
together with the nonvanishing departure, off-pulse non-revival, and inversion lower bounds
\begin{equation}
    \begin{aligned}
        \liminf_{\xi\to\infty} D_{\mathrm{eq}}(t_{\mathrm{p}}) &\ge B(u) \quad (t_{\mathrm{p}} \in \{0, T/2, T\}), \qquad
        \liminf_{\xi\to\infty} D_{\mathrm{rev}}(T/2) \ge 2B(u), \\
        &\liminf_{M_R\to\infty}\liminf_{\xi\to\infty}\inf_{\substack{0 \le t \le T \\ d_L(t) \ge M_R\xi}} D_{\mathrm{rev}}(t) \ge B(u).
    \end{aligned}
    \label{eq:app_meso_lower_bounds}
\end{equation}
On $t = t_{\mathrm{p}} + \xi\tilde{t} \in [0, T]$ ($|\tilde{t}| \le S$), both $\delta N_\ell^{(+)}(t)$ and $\widetilde{\delta N}_\ell(t)$ converge uniformly to $\pm\mathcal{N}_u(\tilde{t})$ ($+$ at $t_{\mathrm{p}} = 0, T$; $-$ at $t_{\mathrm{p}} = T/2$), where $\mathcal{N}_u(0) = -B(u)$.
\end{theorem}

\begin{proof}
\emph{Step 1 (Initial core shift).} Pairing $\pm k$ in Eq.~\eqref{eq:app_nc_fan} gives $\widetilde{\delta N}_\ell(0) = -\frac{2}{L\ell}\sum_{k>0}\sin\vartheta_k\Re C_{\mathrm{I},k}(0)[\sin(\ell k/2)/\sin(k/2)]^2$. By Eq.~\eqref{eq:app_full_band_envelope}, uniform compact convergence $C_{\mathrm{I},q/\xi}(0) \to C_*(q)$ on $\delta q = 2\pi\xi/L$, $\sin\vartheta_{q/\xi} \to 1$, and $\Re C_*(q) = \ee^{-\pi q^2}/2$, writing $|2\sin(uq/2)/q|^2 = \int_0^u\int_0^u \ee^{\ii q(x-y)}\,\dd x\,\dd y$ and integrating over $q$ yields $\widetilde{\delta N}_\ell(0) \to -(2\pi u)^{-1}\int_0^\infty [2\sin(uq/2)/q]^2\ee^{-\pi q^2}\,\dd q = -B(u)$. Theorem~\ref{thm:app_parity_projection} then gives $\liminf D_{\mathrm{eq}}(0) \ge B(u)$.

\emph{Step 2 (Off-pulse equilibration via shifted Poisson summation).} For any smooth compactly supported $\varphi_0 \in C_c^\infty(\mathbb{R})$, its Fourier transform $\widehat{\varphi}_0(x) = (2\pi)^{-1}\int_{\mathbb{R}} \varphi_0(q)\ee^{\ii q x}\,\dd q$ and all its derivatives decay faster than any power of $|x|$. Fix a smooth window $\chi_u(x, y)$ equal to $1$ on $[0, u]^2$ and supported inside $[-u, 2u]^2$, and expand $\chi_u(x, y)\widehat{\varphi}_0(x - y + s)$ on $[-u, 2u]^2$ in a 2D Fourier series $\sum_{m,n\in\mathbb{Z}} \hat{c}_{m,n}(s)\ee^{\ii\frac{2\pi}{3u}(mx + ny)}$. Repeated integration by parts shows $|\hat{c}_{m,n}(s)| \le C_{\varphi_0,u,s_0}(1 + |m|)^{-2}(1 + |n|)^{-2}(1 + |s|)^{-s_0}$ for every $s_0 > 1$. Sampling at $x_i = i/\xi, y_j = j/\xi$ expresses the $\ell \times \ell$ matrix $[\xi^{-1}\widehat{\varphi}_0((i - j)/\xi + s)]_{i,j\in A}$ as a sum of rank-one matrices of trace norm $\ell/\xi \le u$ (independent of Hilbert-space dimension $2^\ell$), giving
\begin{equation}
    \Bigl\|\bigl[\xi^{-1}\widehat{\varphi}_0\bigl((i - j)/\xi + s\bigr)\bigr]_{i,j\in A}\Bigr\|_1
    \le C_{\varphi_0,u,s_0}(1 + |s|)^{-s_0}.
    \label{eq:app_schwartz_nuclear}
\end{equation}
Given $\epsilon > 0$, first choose a fixed smooth compactly supported $\varphi \in C_c^\infty(\mathbb{R}\setminus\{0\})$ approximating the continuum function $C_*(q)$ on $q > 0$ so that $\int_0^\infty |C_*(q) - \varphi(q)|\,\dd q < \epsilon$. By compact uniform convergence $C_{\mathrm{I},q/\xi}(0) \to C_*(q)$ and Eq.~\eqref{eq:app_full_band_envelope}, the sampled lattice error obeys $\delta q\sum_{k>0}|C_{\mathrm{I},k}(0) - \varphi(\xi k)| \le \epsilon + o(1)$ ($\delta q = 2\pi\xi/L$). Because $\Re C_k(t) = \frac{1}{2}[C_k(0)\ee^{2\ii\varepsilon_k t} + \overline{C_k(0)}\ee^{-2\ii\varepsilon_k t}]$ and $\Im C_k(t) = \frac{1}{2\ii}[C_k(0)\ee^{2\ii\varepsilon_k t} - \overline{C_k(0)}\ee^{-2\ii\varepsilon_k t}]$, forming even and odd extensions of both $\varphi$ and $\overline{\varphi}$ [$\varphi_{\mathrm{e}}(-q) = \varphi(q)$, $\varphi_{\mathrm{o}}(-q) = -\varphi(q)$, and similarly for $\overline{\varphi}$] expresses every matrix element of the linearized ($k \to 0$, $2\varepsilon_{q/\xi}t \simeq 4qt/\xi$) covariance contrast on $A$ as a linear combination of scalar sums of the form $L^{-1}\sum_{k\in\NS}\psi(\xi k)\ee^{\ii k(r \pm 4t)}$ ($\psi \in \{\varphi_{\mathrm{e}}, \varphi_{\mathrm{o}}, \overline{\varphi}_{\mathrm{e}}, \overline{\varphi}_{\mathrm{o}}\}$, up to trace-norm errors $(4u/\pi)\epsilon + O_{\varphi,u}(\xi^{-1} + L/\xi^3)$). Since $\varphi$ has fixed compact support in $q$, its sampled support lies strictly inside the first Brillouin zone for sufficiently large $\xi$, allowing extension of the finite $\NS$ sum to the full shifted lattice $k_\mu = (2\mu + 1)\pi/L$ ($\mu \in \mathbb{Z}$). Shifted Poisson summation then rewrites each momentum superposition as a train of counterpropagating real-space wave packets wrapping around the ring with an antiperiodic sign $(-1)^m$ per lap,
\begin{equation}
    \frac{1}{L}\sum_{k\in\NS} \psi(\xi k)\ee^{\ii k(r \pm 4t)}
    = \frac{1}{\xi}\sum_{m\in\mathbb{Z}} (-1)^m \widehat{\psi}\!\left(\frac{r \pm 4t + mL}{\xi}\right).
    \label{eq:app_poisson_history}
\end{equation}
For $d_L(t) \ge M_R\xi$, the nearest ballistic image $m_*$ has shift parameter $|s_{m_*}| = |\pm 4t + m_* L|/\xi \ge 4M_R$, while every other image has shift parameter of magnitude at least $(|m - m_*| - 1/2)L/\xi$. Applying Eq.~\eqref{eq:app_schwartz_nuclear} gives
\begin{equation}
    \sup_{\substack{0 \le t \le T \\ d_L(t) \ge M_R\xi}} D_{\mathrm{eq}}(t)
    \le \kappa_\ell^{\mathrm{I}} + \frac{u}{\pi}\epsilon + o(1)
    + C_{\varphi,u,s_0}\!\left[\xi^{-1} + \frac{L}{\xi^3} + (1 + 4M_R)^{-s_0} + \left(\frac{\xi}{L}\right)^{s_0}\right].
    \label{eq:app_off_pulse_bound}
\end{equation}
Taking $\xi \to \infty$, then $M_R \to \infty$, and finally $\epsilon \downarrow 0$ proves the first limit of Eq.~\eqref{eq:app_meso_upper}, while the triangle inequality $D_{\mathrm{rev}}(t) \ge D_{\mathrm{eq}}(0) - D_{\mathrm{eq}}(t)$ yields the second-line bound in Eq.~\eqref{eq:app_meso_lower_bounds}.

\emph{Step 3 (Full-period revival and midperiod coherence inversion).} At $t = T$, $|\sin(\varepsilon_{q/\xi}T)| \le \min(1, \eta_3 q^3)$ bounds the summand in Eq.~\eqref{eq:app_subkz_and_return} by $C\omega_{\eta_3}(q) = C\min(1, q^{-2})\min(1, \eta_3 q^3)$, whose integral (split at $q = 1$ and $q = \eta_3^{-1/3}$) is at most $\frac{3}{2}\eta_3^{1/3}$, giving midpoint sum $\le \frac{3}{2}\eta_3^{1/3} + 2\delta q$ and proving $D_{\mathrm{rev}}(T) \to 0$. At $t = T/2$, $\ee^{2\ii\varepsilon_{k_\mu}T/2} = -\ee^{\ii\delta_{k_\mu}}$; comparing $\rho_A^{\mathrm{I}}(T/2)$ with the coherence-inverted state $\rho_A^{\mathrm{inv}}$ ($C_{\mathrm{I},k} \mapsto -C_{\mathrm{I},k}$) replaces $\eta_3$ by $\eta_3/2$ and gives $D(\rho_A^{\mathrm{I}}(T/2), \rho_A^{\mathrm{inv}}) \to 0$, yielding the remaining bounds in Eq.~\eqref{eq:app_meso_lower_bounds}.

\emph{Step 4 (Wave-packet pulse waveform).} Pairing $\pm k$ in Eq.~\eqref{eq:app_nc_fan} yields uniform convergence on $t = t_{\mathrm{p}} + \xi\tilde{t} \in [0, T]$ ($|\tilde{t}| \le S$) to $\pm\mathcal{N}_u(\tilde{t}) \equiv \pm[-(\pi u)^{-1}\int_0^\infty (2\sin(uq/2)/q)^2\Re(C_*(q)\ee^{4\ii q\tilde{t}})\,\dd q]$, where $\Im C_*(q)$ generates an odd-in-$\tilde{t}$ asymmetry around $t_{\mathrm{p}}$ and $\mathcal{N}_u(0) = -B(u)$.
\end{proof}

\section{Spatial Distinguishability}
\label{app:spatial}

This section answers four sequential questions, namely (i) how global return loss bounds the regional trace distance (Sec.~\ref{subapp:youla_certificates}), (ii) how two complementary purifications bracket the logarithmic discrimination exponents and drive the limiting trace distance to the pure-state bound (Sec.~\ref{subapp:rigidity}), (iii) why short-range localization makes both bounds asymptotic to $\chi = \ell/b_L$ for $\ell \gg w$ (Sec.~\ref{subapp:torus_tightness}), and (iv) how independent regional Gaussian measurements on each copy attain the leading quantum Chernoff exponent (Sec.~\ref{subapp:gaussian_readout}).

\subsection{Gaussian distance bounds}
\label{subapp:youla_certificates}

Let $\ket{\psi_0}, \ket{\psi_1}$ be equal-parity pure fermionic Gaussian states on an $L$-site ring ($\Gamma_0^2 = \Gamma_1^2 = -I$) with covariance contrast $K = \Gamma_1 - \Gamma_0$ satisfying $\varepsilon_K \equiv \|K\|_{\opnorm} < 2$. Since the relative orthogonal map $R = -\Gamma_1\Gamma_0 \in \mathrm{SO}(2L)$ obeys $\|R - I\|_{\opnorm} = \varepsilon_K < 2$, its principal logarithm $G = \frac{1}{2}\ln R$ is well-defined and real skew-symmetric. Because $\Gamma_0 R \Gamma_0^{-1} = -\Gamma_0\Gamma_1 = R^{-1}$, uniqueness of the principal logarithm implies $\Gamma_0 G \Gamma_0^{-1} = -G$, whence $\ee^G\Gamma_0\ee^{-G} = \ee^{2G}\Gamma_0 = R\Gamma_0 = \Gamma_1$. Thus $G$ generates the quadratic Gaussian rotation $U_G = \ee^{-\ii\mathcal{O}_G}$ ($\mathcal{O}_G = \frac{\ii}{4}a^{\mathsf{T}} G a$) mapping $\ket{\psi_0}$ to $\ket{\psi_1}$ up to a phase. (For $\ket{\psi_0} = \ket{\Psi(0)}$ and $\ket{\psi_1} = \ket{\Psi(T)}$ in the main text, $U_G$ is the translation-invariant Gaussian rotation whose squared generator norm $\|G\|_{\Frob}^2 \sim 4\Lambda(T)$ scales with the global return loss.) This subsection establishes three foundational bounds linking $\Lambda = -\ln F$ to $Q \equiv \|K\|_{\Frob}^2$, $\|G\|_{\Frob}^2$, and the regional trace distance $D_A \equiv D(\rho_{1,A}, \rho_{0,A})$,
\begin{equation}
    \frac{Q}{16} \le \Lambda \le \frac{Q}{16(1 - \varepsilon_K^2/4)}, \qquad
    \frac{Q}{4} \le \|G\|_{\Frob}^2 \le \frac{Q}{4(1 - \varepsilon_K^2/4)}, \qquad
    D_A^2 \le \frac{2\ell\Lambda}{L(1 - \varepsilon_K^2/4)},
    \label{eq:app_three_bounds_summary}
\end{equation}
where the third inequality assumes common signed site-translation invariance (directly proving Eq.~(3) of the main text).

\paragraph{Global covariance geometry.}
Because $\|R - I\|_{\opnorm} = \varepsilon_K < 2$, $-1 \notin \mathrm{spec}(R)$, and the real orthogonal spectral decomposition of $R \in \mathrm{SO}(2L)$ decouples $R$ into $L$ orthogonal real two-dimensional planar rotations of angles $\phi_j \in (-\pi, \pi)$ (with eigenvalues $\ee^{\pm\ii\phi_j}$). Combining the pure-Gaussian overlap determinant identity $F = \sqrt{\det[(I + R)/2]}$~\cite{Bravyi2005,Bittel2025} with $Q = \Tr(2I - R - R^{\mathsf{T}})$ and $G = \frac{1}{2}\ln R$, and setting $\mu_j = \sin^2(\phi_j/2) \le \varepsilon_K^2/4 < 1$ (which measures the elementary rotation mismatch between $\ket{\psi_0}$ and $\ket{\psi_1}$, distinct from the ramp occupations $p_k$), gives
\begin{equation}
    F = \sqrt{\det\!\left(\frac{I + R}{2}\right)} = \prod_{j=1}^L (1 - \mu_j)^{1/2}, \qquad
    \Lambda = -\frac{1}{2}\sum_{j=1}^L \ln(1 - \mu_j), \qquad
    Q = 8\sum_{j=1}^L \mu_j, \qquad
    \|G\|_{\Frob}^2 = \frac{1}{2}\sum_{j=1}^L \phi_j^2.
    \label{eq:app_youla_identities}
\end{equation}
Applying $\mu \le -\ln(1 - \mu) \le \mu/(1 - \mu)$ and $\mu \le (\arcsin\sqrt{\mu})^2 \le \mu/(1 - \mu)$ yields the first two inequalities in Eq.~\eqref{eq:app_three_bounds_summary} (reducing to $Q \sim 16\Lambda$ and $\|G\|_{\Frob}^2 \sim 4\Lambda$ as $\varepsilon_K \to 0$).

\paragraph{Regional lower and upper bounds.}
For any real skew-symmetric $M$ and Gaussian covariance $\Gamma$, $\langle\mathcal{O}_M\rangle_\Gamma = -\frac{1}{4}\Tr(M\Gamma)$ for $\mathcal{O}_M = \frac{\ii}{4}a^{\mathsf{T}} M a$, and Wick's theorem gives a variance bound depending solely on $\|M\|_{\Frob}^2$ (independent of Hilbert-space dimension $2^\ell$),
\begin{equation}
    \Var_\Gamma(\mathcal{O}_M) = \frac{1}{8}\bigl[\|M\|_{\Frob}^2 - \Tr(M\Gamma M\Gamma)\bigr] \le \frac{1}{4}\|M\|_{\Frob}^2.
    \label{eq:app_wick_variance}
\end{equation}
On $A = \{1,\dots,\ell\}$ with $K_A = \Gamma_{1,A} - \Gamma_{0,A}$ and $Q_A = \|K_A\|_{\Frob}^2$, measuring $\mathcal{O}_{K_A}$ yields outcome distributions $p_0(x), p_1(x)$ with means $\bar{x}_0, \bar{x}_1$ separated by $\Delta\bar{x} = \bar{x}_1 - \bar{x}_0 = Q_A/4$ and variances $V_0, V_1 \le Q_A/4$. Centering at the midpoint $\bar{m} = (\bar{x}_0 + \bar{x}_1)/2$ and applying Cauchy--Schwarz to $\Delta\bar{x} = \sum_x (x - \bar{m})[p_1(x) - p_0(x)]$ using $|p_1 - p_0| = \sqrt{|p_1 - p_0|}\sqrt{|p_1 - p_0|} \le \sqrt{|p_1 - p_0|}\sqrt{p_1 + p_0}$ and $\sum_x |p_1(x) - p_0(x)| \le 2D_A$ gives
\begin{equation}
    \frac{Q_A^2}{16} = (\Delta\bar{x})^2 \le 2 D_A\!\left[V_0 + V_1 + \frac{(\Delta\bar{x})^2}{2}\right]
    \le 2 D_A\!\left(\frac{Q_A}{2} + \frac{Q_A^2}{32}\right)
    \quad \Longrightarrow \quad D_A \ge \frac{Q_A}{16 + Q_A}.
    \label{eq:app_cs_witness}
\end{equation}
Conversely, placing the JW cut at a boundary of $A$ makes both $A$ and its complement $E = A^c$ connected. Partitioning $G = \begin{psmallmatrix} G_{AA} & G_{AE} \\ -G_{AE}^{\mathsf{T}} & G_{EE} \end{psmallmatrix}$ and setting $G_E = 0_A \oplus G_{EE}$, the common JW prefix string $\prod_{r\in A} Z_r$ cancels identically in the parity-even quadratic operator $\mathcal{O}_{G_E}$, so $\ee^{\ii\zeta\mathcal{O}_{G_E}}$ acts exclusively on spin operators supported on $E$. Even when $[G, G_E] \ne 0$, undoing the $E$-confined rotation along $\ket{\phi(\zeta)} = \ee^{\ii\zeta \mathcal{O}_{G_E}}\ee^{-\ii\zeta \mathcal{O}_G}\ket{\psi_0}$ ($\zeta \in [0, 1]$) gives a path of pure Gaussian states purifying $\rho_{0,A}$ at $\zeta = 0$ and $\rho_{1,A}$ at $\zeta = 1$, with instantaneous generator $H_{\mathrm{path}}(\zeta) = \ee^{\ii\zeta\mathcal{O}_{G_E}}(\mathcal{O}_G - \mathcal{O}_{G_E})\ee^{-\ii\zeta\mathcal{O}_{G_E}}$. By unitary invariance of the variance and Eq.~\eqref{eq:app_wick_variance}, its Fubini--Study speed is bounded by $\frac{1}{2}\|G - G_E\|_{\Frob} = \sqrt{E_A}$, where $E_A \equiv \frac{1}{4}(\|G_{AA}\|_{\Frob}^2 + 2\|G_{AE}\|_{\Frob}^2)$. By Uhlmann's theorem, $\arccos\sqrt{F_U} \le \sqrt{E_A}$, so $\cos^2\theta \ge (1 - \theta^2)_+$ yields
\begin{equation}
    F_U(\rho_{1,A}, \rho_{0,A}) \ge (1 - E_A)_+, \qquad
    \frac{Q_A}{16 + Q_A} \le D_A \le \min\!\left\{1,\, \sqrt{1 - F},\, \sqrt{E_A},\, \frac{1}{4}\|K_A\|_1\right\},
    \label{eq:app_regional_certs}
\end{equation}
where $(x)_+ = \max(x, 0)$. Under common periodic or antiperiodic signed site translation, the squared Frobenius norm of the rows of $G$ supported on $A$ equals $(\ell/L)\|G\|_{\Frob}^2$, so $D_A^2 \le E_A \le \frac{\ell}{2L}\|G\|_{\Frob}^2$, establishing the third inequality in Eq.~\eqref{eq:app_three_bounds_summary}.

\subsection{Discrimination exponents}
\label{subapp:rigidity}

We now upgrade Eq.~\eqref{eq:app_regional_certs} to logarithmic discrimination exponents using two complementary purifications. Purifying $\rho_{j,A}$ by pairing each mode on $A$ with an auxiliary mode converts the unavoidable regional covariance contrast into a lower bound on $-\ln\mathcal{A}$, while the environment-counter-rotated global purification removes $A^c$-confined rotations to upper-bound $-\ln F_U$. We then prove that when affinity and squared fidelity converge to the same nonzero limit, the trace distance approaches the pure-state bound independently of Hilbert-space dimension.

\begin{theorem}[Bounds from two purifications]
\label{thm:app_double_purification}
Under the hypotheses of Sec.~\ref{subapp:youla_certificates} with $d_A \equiv \|G - G_E\|_{\opnorm} < 1$, the regional affinity $\mathcal{A} = \Tr(\sqrt{\rho_{1,A}}\sqrt{\rho_{0,A}})$, quantum Chernoff exponent $C_Q(A) = -\ln\inf_{0<s<1}\Tr(\rho_{1,A}^s \rho_{0,A}^{1-s})$~\cite{Audenaert2007}, and squared Uhlmann fidelity $F_U = \|\sqrt{\rho_{1,A}}\sqrt{\rho_{0,A}}\|_1^2$ satisfy
\begin{equation}
    \frac{Q_A}{16} \le -\ln\mathcal{A} \le C_Q(A) \le -\ln F_U \le \frac{E_A}{1 - d_A^2}.
    \label{eq:app_double_purification}
\end{equation}
\end{theorem}

\begin{proof}
For the lower bound, purify $\rho_{j,A}$ ($j = 0, 1$) by pairing each fermion mode $c_m$ on $A$ with an auxiliary mode $d_m$ via $\ket{\Phi_j} = (\sqrt{\rho_{j,A}} \otimes I)\prod_{m=1}^\ell (1 + c_m^\dagger d_m^\dagger)\ket{0}$ (normalized since $\Tr\rho_{j,A} = 1$). Because $\prod_{m=1}^\ell (1 + c_m^\dagger d_m^\dagger)\ket{0} = {\rm exp}(\sum_{m=1}^\ell c_m^\dagger d_m^\dagger)\ket{0}$ is Gaussian and $\sqrt{\rho_{j,A}} = Z_j^{-1/2}\ee^{-H_{\mathrm{quad},j}/2}$ preserves Gaussian form for full-rank states, each $\ket{\Phi_j}$ is a pure even-parity Gaussian state (extending continuously to pure modes) with overlap $\langle\Phi_1|\Phi_0\rangle = \mathcal{A}$ ($\Lambda_\Phi = -2\ln\mathcal{A}$). Reordering the interleaved modes $(c_m, d_m)$ so that all auxiliary modes appear last introduces the fermionic exchange sign $(-1)^{N_{\mathrm{aux}}(N_{\mathrm{aux}} - 1)/2}$, giving the auxiliary reduced state $W\rho_{j,A}^{\mathsf{T}} W^\dagger$ with $W = \ee^{\ii\pi N_{\mathrm{aux}}/2}(\Pi_{\mathrm{even}} - \ii\Pi_{\mathrm{odd}})$. Because $\rho_{j,A}$ is parity-invariant, the parity-dependent factor commutes with $\rho_{j,A}^{\mathsf{T}}$, leaving the local Majorana rotation $\ee^{\ii\pi N_{\mathrm{aux}}/2}$ combined with occupation-basis transposition, which yields $\Gamma_{\mathrm{aux},j} = -\Sigma_x\Gamma_{j,A}\Sigma_x^{\mathsf{T}}$ ($\Sigma_x = I_\ell \otimes \sigma_x$). Both diagonal blocks ($A$ and auxiliary) contribute $Q_A$ to $\|\Delta_\Phi\|_{\Frob}^2 \ge 2Q_A$. The lower bound $\Lambda_\Phi \ge \|\Delta_\Phi\|_{\Frob}^2/16$ from Eq.~\eqref{eq:app_three_bounds_summary} extends continuously up to $\|\Delta_\Phi\|_{\opnorm} = 2$ (and holds trivially with $\Lambda_\Phi = +\infty$ if $\mathcal{A} = 0$), giving $-2\ln\mathcal{A} = \Lambda_\Phi \ge 2Q_A/16$.

Evaluating $C_Q(A)$ at $s = 1/2$ gives $-\ln\mathcal{A} \le C_Q(A)$. Writing $\rho_{1,A}^{1/2}\rho_{0,A}^{1/2} = \rho_{1,A}^{(1-s)/2}(\rho_{1,A}^{s/2}\rho_{0,A}^{(1-s)/2})\rho_{0,A}^{s/2}$ and applying three-factor Schatten--H{\"o}lder with exponents $(2/(1-s), 2, 2/s)$ yields $\|\rho_{1,A}^{1/2}\rho_{0,A}^{1/2}\|_1 \le (\Tr\rho_{1,A})^{(1-s)/2}[{\rm Tr}(\rho_{1,A}^s\rho_{0,A}^{1-s})]^{1/2}(\Tr\rho_{0,A})^{s/2}$, so $F_U \le \Tr(\rho_{1,A}^s\rho_{0,A}^{1-s})$ for all $s \in (0, 1)$ and thus $C_Q(A) \le -\ln F_U$.

For the upper bound, $\ket{\psi_0}$ and $\ket{\widetilde{\psi}_1} = \ee^{\ii\mathcal{O}_{G_E}}\ee^{-\ii\mathcal{O}_G}\ket{\psi_0}$ purify $\rho_{0,A}$ and $\rho_{1,A}$, with $R_E = \ee^{-G_E}\ee^G$ mapping $\Gamma_0 \mapsto \widetilde{\Gamma}_1 = R_E\Gamma_0 R_E^{\mathsf{T}}$. By Duhamel's identity $R_E - I = \int_0^1 \ee^{-\zeta G_E}(G - G_E)\ee^{\zeta G}\,\dd\zeta$, $\|R_E - I\| \le \|G - G_E\|$ in every unitarily invariant norm, giving $\widetilde{\varepsilon}_K \le 2d_A < 2$ and $\widetilde{Q} \le 4\|G - G_E\|_{\Frob}^2 = 16E_A$. Uhlmann's theorem and Eq.~\eqref{eq:app_three_bounds_summary} yield $-\ln F_U \le -\ln|\langle\psi_0|\widetilde{\psi}_1\rangle|^2 \le E_A/(1 - d_A^2)$, with $d_A \le 2\|G\|_{\opnorm} = 2\arcsin(\varepsilon_K/2) \to 0$ as $\varepsilon_K \to 0$.
\end{proof}

Why does $\mathcal{A} \approx F_U$ drive a pair of mixed states to the pure-state trace distance? Intuitively, the unitary $U$ aligning the polar decomposition of $\sqrt{\rho}\sqrt{\sigma}$ can saturate Cauchy--Schwarz between $\mathcal{A}$ and $F_U$ only if it rotates $\sqrt{\sigma}$ almost onto $\sqrt{\rho}$; after a common isometric embedding, the discrimination problem therefore approaches that of a two-dimensional pure qubit pair of overlap $f_U$ tensored with a common mixed factor $\rho$ (leaving $\rho$ and $\sigma$ mixed in general).

\begin{lemma}[Trace distance from affinity and fidelity]
\label{lem:app_rigidity}
Let $(\rho_m, \sigma_m)$ be density-matrix pairs of arbitrary growing dimension with affinities $\mathcal{A}_m = \Tr(\sqrt{\rho_m}\sqrt{\sigma_m})$ and root fidelities $f_{U,m} = \sqrt{F_{U,m}} = \|\sqrt{\rho_m}\sqrt{\sigma_m}\|_1$. If $\delta_{\mathrm{af},m} \equiv \mathcal{A}_m - f_{U,m}^2 \to 0$ and $f_{U,m}^2 \to F_* \in (0, 1)$, then $D(\rho_m, \sigma_m) \to \sqrt{1 - F_*}$.
\end{lemma}

\begin{proof}
\emph{Step 1 (Polar alignment).} Suppressing $m$, let $S_0 = \sqrt{\rho}$, $S_1 = \sqrt{\sigma}$, and choose a unitary $U$ such that $M_{01} \equiv S_0 S_1 U \ge 0$ (so $\Tr M_{01} = f_U$). Set $\widetilde{S}_1 = U^\dagger S_1 U \ge 0$, $X = S_1^{1/2} S_0^{1/2}$, and $Y = S_1^{1/2} U S_0^{1/2}$. Then $\langle X, Y\rangle_{\Frob} = f_U$, $\|X\|_{\Frob}^2 = \mathcal{A}$, and $\|Y\|_{\Frob}^2 = \mathfrak{b} \equiv \Tr(S_0 \widetilde{S}_1) \le 1$. Cauchy--Schwarz gives $f_U^2 \le \mathcal{A}\mathfrak{b}$, so $e_{\mathrm{g}} \equiv \|\widetilde{S}_1 - S_0\|_{\Frob} = \sqrt{2(1 - \mathfrak{b})} \le \sqrt{2\delta_{\mathrm{af}}/\mathcal{A}} \to 0$ and $\|X - f_U Y\|_{\Frob}^2 \le \delta_{\mathrm{af}}$.

\emph{Step 2 (Block Gram matrix convergence).} By the Powers--St{\o}rmer and Ando estimate $\|\sqrt{T_1} - \sqrt{T_2}\|_{2p}^2 \le \|T_1 - T_2\|_p$ ($p \in \{1, 2\}$)~\cite{PowersStormer1970,Ando1988}, $\|\widetilde{S}_1^{1/2} - S_0^{1/2}\|_4 \le \sqrt{e_{\mathrm{g}}}$. Writing $U^\dagger(X - f_U Y) = S_0^{1/2}(U^\dagger - f_U I)S_0^{1/2} + (\widetilde{S}_1^{1/2} - S_0^{1/2})(U^\dagger - f_U I)S_0^{1/2}$ and applying H{\"o}lder's inequality with $\|S_0^{1/2}\|_4 = (\Tr\rho)^{1/4} = 1$ gives $\|S_0^{1/2}(U^\dagger - f_U I)S_0^{1/2}\|_{\Frob} \le \sqrt{\delta_{\mathrm{af}}} + (1 + f_U)\sqrt{e_{\mathrm{g}}}$. Multiplying left and right by $S_0^{1/2}$ with H{\"o}lder exponents $(4, 2, 4)$ then yields $\|S_0 U S_0 - f_U\rho\|_1 \le \sqrt{\delta_{\mathrm{af}}} + (1 + f_U)\sqrt{e_{\mathrm{g}}}$. Combined with $\|M_{01} - S_0 U S_0\|_1 = \|S_0 U(\widetilde{S}_1 - S_0)\|_1 \le e_{\mathrm{g}}$ and $\|\widetilde{S}_1^2 - \rho\|_1 \le 2e_{\mathrm{g}}$, the block Gram matrix $\mathcal{M} \equiv B^\dagger B = \begin{psmallmatrix} \rho & M_{01} \\ M_{01} & \widetilde{S}_1^2 \end{psmallmatrix}$ of $B \equiv [S_0, S_1 U]$ satisfies
\begin{equation}
    \|\mathcal{M} - \mathcal{M}_0\|_1 \le 2\sqrt{\delta_{\mathrm{af}}} + 2(1 + f_U)\sqrt{e_{\mathrm{g}}} + 4e_{\mathrm{g}} \longrightarrow 0, \qquad
    \mathcal{M}_0 \equiv M_2 \otimes \rho, \qquad
    M_2 \equiv \begin{pmatrix} 1 & f_U \\ f_U & 1 \end{pmatrix}.
    \label{eq:app_gram_convergence}
\end{equation}

\emph{Step 3 (Reduction to a two-dimensional pure-state pair).} Let $B = V\sqrt{\mathcal{M}}$ be the polar decomposition of $B$, where $V$ is a partial isometry obeying $V^\dagger V = P_{\supp\mathcal{M}}$. With $\mathsf{Q}_1 = \diag(I, 0)$ and $\mathsf{Q}_2 = \diag(0, I)$ ($\mathsf{Q}_1 - \mathsf{Q}_2 = \sigma_z \otimes I$), we have $\rho - \sigma = B(\mathsf{Q}_1 - \mathsf{Q}_2)B^\dagger = V \mathcal{X} V^\dagger$, where $\mathcal{X} \equiv \sqrt{\mathcal{M}}(\mathsf{Q}_1 - \mathsf{Q}_2)\sqrt{\mathcal{M}}$ satisfies $\mathcal{X} = P_{\supp\mathcal{M}} \mathcal{X} P_{\supp\mathcal{M}}$ and thus $D(\rho, \sigma) = \frac{1}{2}\|V \mathcal{X} V^\dagger\|_1 = \frac{1}{2}\|\mathcal{X}\|_1$. By Powers--St{\o}rmer, $\|\sqrt{\mathcal{M}} - \sqrt{\mathcal{M}_0}\|_{\Frob}^2 \le \|\mathcal{M} - \mathcal{M}_0\|_1$, so replacing $\mathcal{M}$ by $\mathcal{M}_0$ shifts the trace distance by at most $\sqrt{2\|\mathcal{M} - \mathcal{M}_0\|_1} \to 0$. For $M_2$, writing $\sqrt{M_2} = a_+ I_2 + a_- \sigma_x$ with $a_\pm = (\sqrt{1 + f_U} \pm \sqrt{1 - f_U})/2$ gives $\sqrt{M_2}\sigma_z\sqrt{M_2} = (a_+^2 - a_-^2)\sigma_z = \sqrt{1 - f_U^2}\,\sigma_z$. Taking the trace norm of $(\sqrt{M_2}\sigma_z\sqrt{M_2}) \otimes \rho$ gives $\frac{1}{2}\sqrt{1 - f_U^2}\|\sigma_z\|_1\|\rho\|_1 = \sqrt{1 - f_U^2}$. Combining the Fuchs--van de Graaf upper bound $D(\rho, \sigma) \le \sqrt{1 - F_U}$ with Eq.~\eqref{eq:app_gram_convergence} yields the explicit dimension-independent error control $0 \le \sqrt{1 - F_U} - D(\rho, \sigma) \le [4\sqrt{\delta_{\mathrm{af}}} + 4(1 + f_U)\sqrt{e_{\mathrm{g}}} + 8e_{\mathrm{g}}]^{1/2}$, proving $D(\rho_m, \sigma_m) \to \sqrt{1 - F_*}$.
\end{proof}

\subsection{Exact spatial crossover}
\label{subapp:torus_tightness}

The geometric mechanism behind the exact crossover is elementary pair counting. On a ring of length $L$, each displacement $r$ occurs $L$ times globally, whereas inside a connected interval $A$ of length $\ell$ it occurs $n_\ell(r) = (\ell - |r|)_+ + (\ell - L + |r|)_+$ times. When the squared-norm weight of a kernel concentrates on displacements $|r| \asymp w \ll \ell$, the fraction of the squared-norm weight lost across the two boundaries of $A$ tends to zero, so the squared regional Frobenius norm is asymptotic to $(\ell/L)$ times the squared global Frobenius norm up to vanishing boundary corrections.

\begin{theorem}[Spatial localization and exact crossover]
\label{thm:app_gaussian_localization}
Consider a sequence of even rings ($L \to \infty$) carrying equal-parity pure Gaussian states $\ket{\psi_0}, \ket{\psi_1}$ whose covariances $\Gamma_0, \Gamma_1$ commute with a common periodic or antiperiodic signed site translation, with $\varepsilon_K \to 0$ and $\Lambda \to \infty$. Suppose there exists a localization width $w \ge 1$ with $w = o(L/\Lambda)$ such that the $2 \times 2$ contrast kernel $K(r)$ on the centered torus $\mathcal{R}_L = \{-L/2,\dots,L/2-1\}$ is localized on scale $w$ in the squared-norm sense,
\begin{equation}
    \lim_{M_R\to\infty}\limsup_{L\to\infty}\frac{\sum_{|r| > M_R w}\|K(r)\|_{\Frob}^2}{\sum_{r\in\mathcal{R}_L}\|K(r)\|_{\Frob}^2} = 0.
    \label{eq:app_tightness_def}
\end{equation}
Then for any connected interval $A$ of length $\ell$ with $\chi \equiv \ell\Lambda/L$, $D_A \to 0 \Longleftrightarrow \chi \to 0$, $\chi \to \infty \Longrightarrow D_A \to 1$, and at $\chi \to c > 0$, $c/(1+c) \le \liminf D_A \le \limsup D_A \le \min(1, \sqrt{2c})$. If $G(r)$ also satisfies Eq.~\eqref{eq:app_tightness_def} on the same width $w$, then for all $\ell \gg w$,
\begin{equation}
    -\ln\mathcal{A} \sim C_Q(A) \sim -\ln F_U \sim \chi, \qquad
    \chi \to c \in (0, \infty) \;\Longrightarrow\; D_A \to \sqrt{1 - \ee^{-c}}.
    \label{eq:app_exact_crossover_thm}
\end{equation}
\end{theorem}

\begin{proof}
Common signed site translation gives $Q = L\sum_{r\in\mathcal{R}_L}\|K(r)\|_{\Frob}^2$ and $Q_A = \sum_{r\in\mathcal{R}_L} n_\ell(r)\|K(r)\|_{\Frob}^2$. Splitting the sum at $|r| = M_R w$ (where $1 - n_\ell(r)/\ell \le M_R w/\ell$ for $|r| \le M_R w$) gives
\begin{equation}
    0 \le 1 - \frac{Q_A}{(\ell/L)Q}
    \le \frac{M_R w}{\ell} + \frac{\sum_{|r| > M_R w}\|K(r)\|_{\Frob}^2}{\sum_{r\in\mathcal{R}_L}\|K(r)\|_{\Frob}^2}.
    \label{eq:app_triangular_deficit}
\end{equation}
Taking $L \to \infty$ for $\ell \gg w$ and then $M_R \to \infty$ gives $Q_A \sim (\ell/L)Q \sim 16\chi$. By Eq.~\eqref{eq:app_three_bounds_summary}, $D_A^2 \le [2 + o(1)]\chi$, so $\chi \to 0 \Longrightarrow D_A \to 0$ (without requiring localization). Conversely, if $\chi \not\to 0$, some subsequence satisfies $\chi \ge c_0 > 0$; since $w = o(L/\Lambda)$, this forces $\ell/w = \chi(L/\Lambda)/w \to \infty$, whence $Q_A \sim 16\chi$ and Eq.~\eqref{eq:app_regional_certs} gives $\liminf D_A \ge c_0/(1 + c_0) > 0$, proving $D_A \to 0 \Longleftrightarrow \chi \to 0$. Similarly, $\chi \to \infty$ forces $Q_A \to \infty$ and $D_A \to 1$, while $\chi \to c > 0$ gives the stated bracket. Note that this discrimination threshold uses only localization of $K(r)$. If $G(r)$ also satisfies Eq.~\eqref{eq:app_tightness_def} on width $w$, applying Eq.~\eqref{eq:app_triangular_deficit} to $G(r)$ for $\ell \gg w$ gives $\|G_{AA}\|_{\Frob}^2 \sim 4\chi$ and $\|G_{AE}\|_{\Frob}^2 = o(\chi)$, so $E_A \sim \chi$; Theorem~\ref{thm:app_double_purification} and Lemma~\ref{lem:app_rigidity} then establish Eq.~\eqref{eq:app_exact_crossover_thm}.
\end{proof}

\paragraph{Localization of $K$ and $G$ for Protocol~I.}
At $t = T = L/2$, the real-space two-point fermion correlation difference $K(r)$ between $\ket{\Psi(T)}$ and $\ket{\Psi(0)}$ has momentum symbol $\Delta\widehat{\Gamma}(k)$, where Eq.~\eqref{eq:app_Lk_map} gives $\|\Delta\widehat{\Gamma}(k)\|_{\Frob}^2 = 8x_{\mathrm{I},k}(T)$ and $Q \sim 16\Lambda_{\mathrm{I}}(T)$. Setting $k_c = (24/L)^{1/3}$, $\alpha_c \equiv (8\xi^2 k_c^2)^{-1} \to 0$, and $y = k/k_c$, Eq.~\eqref{eq:app_moving_band_p_and_C} shows $\Delta\widehat{\Gamma}(k_c y)/\alpha_c \to \widehat{K}_*(y)$ uniformly on compact subsets of $y \ne 0$, where
\begin{equation}
    \widehat{K}_*(y) = \begin{pmatrix} 0 & -2\overline{\zeta(y)} \\ 2\zeta(y) & 0 \end{pmatrix}, \qquad
    \zeta(y) = \ii\sgn(y)\frac{\ee^{-2\ii y^3} - 1}{y^2} \quad (y \ne 0), \qquad
    \widehat{K}_*(0) = 0,
    \label{eq:app_Kstar_symbol}
\end{equation}
with $\|\widehat{K}_*\|_{L^2}^2 = 32\pi/3$, majorant $\|\Delta\widehat{\Gamma}(k_c y)/\alpha_c\|_{\Frob} \le C\min(|y|, |y|^{-2})$, and $\varepsilon_K = O(\alpha_c) \to 0$. Uniform compact convergence and this integrable majorant yield the discrete sampled $L^2$ limit $\delta y\sum_{k\in\NS}\|\Delta\widehat{\Gamma}(k)/\alpha_c - \widehat{K}_*(k/k_c)\|_{\Frob}^2 \to 0$ [$\delta y = 2\pi/(L k_c)$]. Spatial localization of $K(r)$ on $w = k_c^{-1} \ll \xi$ then follows in three steps. First, approximate $\widehat{K}_*$ in $L^2(\mathbb{R})$ to arbitrary precision by a smooth compactly supported symbol $\Phi$ and define the scaled symbol $\widehat{K}_\Phi(k) \equiv \alpha_c\Phi(k/k_c)$; second, convert the momentum-space error to real space via discrete Parseval's identity $\sum_{r\in\mathcal{R}_L}\|K(r) - K_\Phi(r)\|_{\Frob}^2 = L^{-1}\sum_{k\in\NS}\|\Delta\widehat{\Gamma}(k) - \widehat{K}_\Phi(k)\|_{\Frob}^2$; and third, evaluate $K_\Phi(r)$ via shifted Poisson summation, whose winding images are separated by $L \gg w$ and decay rapidly on width $w = k_c^{-1}$, proving Eq.~\eqref{eq:app_tightness_def} for $K(r)$.

For $G = \frac{1}{2}\ln(I - K\Gamma_0)$, expanding $\ln(I - K\Gamma_0) + K\Gamma_0 = -\sum_{m=2}^\infty (K\Gamma_0)^m/m$ with $\|K\Gamma_0\|_{\opnorm} = \varepsilon_K$ yields $\|G + \frac{1}{2}K\Gamma_0\|_{\Frob} \le \frac{\varepsilon_K}{4(1 - \varepsilon_K)}\|K\|_{\Frob} = o(\|K\|_{\Frob})$. On compact subsets of $y \ne 0$, $p_{\mathrm{I},k_c y} \to 0$, $C_{\mathrm{I},k_c y}(0) \to 0$, and $\vartheta_{k_c y} \to \pi/2$ in Eqs.~\eqref{eq:app_nc_fan} and~\eqref{eq:app_symbol_def} give $\widehat{\Gamma}_0(k_c y) \to \Gamma_\infty(y) \equiv \ii\sgn(y)\sigma_z$, yielding sampled $L^2$ convergence $\delta y\sum_{k\in\NS}\|\widehat{G}(k)/\alpha_c - \widehat{G}_*(k/k_c)\|_{\Frob}^2 \to 0$ with $\widehat{G}_*(y) \equiv -\frac{1}{2}\widehat{K}_*(y)\Gamma_\infty(y) \in L^2(\mathbb{R})$ (where the $\sgn(y)$ factors cancel across $y = 0$). Repeating the same three-step Fourier approximation establishes Eq.~\eqref{eq:app_tightness_def} for $G(r)$ on $w = k_c^{-1}$. Since $w/[L/\Lambda_{\mathrm{I}}(T)] \asymp (L/\xi^3)^{4/3} \to 0$, Theorem~\ref{thm:app_gaussian_localization} yields Eqs.~(4) and~(5) of the main text.

\paragraph{Multi-copy trade-off and exact sample complexity.}
Independently repeating the preparation and waiting protocol generates $n$ identical copies, $\rho_{1,A}^{\otimes n}$ versus $\rho_{0,A}^{\otimes n}$. Fidelity multiplicativity~\cite{Watrous2018}, the Fuchs--van de Graaf bounds $1 - \sqrt{F_U} \le D \le \sqrt{1 - F_U}$~\cite{FuchsVanDeGraaf1999}, and Eq.~\eqref{eq:app_cs_witness} applied to the additive $n$-copy observable $\sum_{j=1}^n \mathcal{O}_{K_A}^{(j)}$ give
\begin{equation}
    \frac{n Q_A}{16 + n Q_A} \le D_n \le \sqrt{1 - (1 - E_A)_+^n} \le \min\bigl\{1,\, \sqrt{n E_A}\bigr\}.
    \label{eq:app_multicopy_brackets}
\end{equation}
Under localization of both $K$ and $G$ with $\ell \gg w$, multiplicativity of $\mathcal{A}$ and $F_U$ with Lemma~\ref{lem:app_rigidity} yields $D_n \to \sqrt{1 - \ee^{-c}}$ as $n\chi \to c > 0$. In the weak-signal regime $\chi \to 0$ with $\ell \gg w$, exponent matching $-\ln F_U \sim C_Q \sim \chi$ alone (combining $D_n \le \sqrt{1 - F_U^n}$ with the Chernoff bound $P_{\mathrm{err}}^{\mathrm{opt}}(n) \le \frac{1}{2}\ee^{-n C_Q}$) brackets the minimum copy number $n_{\mathrm{crit}}(\epsilon)$ for equal-prior error probability $\epsilon \in (0, 1/2)$ only as $-\ln[4\epsilon(1 - \epsilon)] \le \liminf n_{\mathrm{crit}}\chi \le \limsup n_{\mathrm{crit}}\chi \le -\ln(2\epsilon)$ (e.g., $[1.0217, 1.6094]$ at $\epsilon = 0.1$). Because $P_{\mathrm{err}}^{\mathrm{opt}}(n)$ is nonincreasing in $n$ and the limiting error function $(1 - \sqrt{1 - \ee^{-c}})/2$ is strictly decreasing in $c$, Lemma~\ref{lem:app_rigidity} closes this gap, showing that these high-dimensional mixed reduced states attain the exact pure-state sample-complexity prefactor~\cite{Cheng2025},
\begin{equation}
    n_{\mathrm{crit}}(\epsilon) \sim -\ln\bigl[4\epsilon(1 - \epsilon)\bigr]\frac{b_L}{\ell}
    \sim \frac{4608\bigl\{-\ln\bigl[4\epsilon(1 - \epsilon)\bigr]\bigr\}}{u}\frac{\xi^3}{L}
    \qquad (\ell = \lfloor u\xi \rfloor).
    \label{eq:app_sample_complexity}
\end{equation}
The condition $\ell \gg w$ cannot be omitted, as seen by comparing $\ket{\psi_0}$ with $\ket{\psi_\theta} = \prod_{k>0} 2^{-1/2}(1 + \ee^{\ii\theta} c_k^\dagger c_{-k}^\dagger)\ket{0}$ at $\theta = L^{-1/4}$, which gives global overlap $F = \cos^L(\theta/2)$ ($\Lambda \sim L\theta^2/8 \to \infty$) with contrast localized on $w = 1 = o(L/\Lambda)$, yet every single-site reduced state is maximally mixed ($\rho_{\theta,\ell=1} = I_2/2$), yielding $D_n \equiv 0$ even when $n\chi \to \infty$.

\subsection{Gaussian measurements}
\label{subapp:gaussian_readout}

Let $P_j(x)$ ($j = 0, 1$) be the probability of observing the fermionic occupation string $x \in \{0, 1\}^\ell$ on $A$ after a parity-preserving Gaussian transformation supported on $A$, yielding classical Chernoff exponent $C_{\mathrm{G}} = -\ln\inf_{0 < s < 1}\sum_x P_1^s(x) P_0^{1-s}(x)$~\cite{Audenaert2007,Calsamiglia2008}. Physically, because the dephasing-band modes have tiny excitation amplitude in $\ket{\Psi(0)}$, we construct a single-copy regional Gaussian transformation on $A$ (obtained by truncating an idealized band-filtered amplitude-cancellation readout and eliminating its auxiliary modes) whose acceptance effect $\mathsf{M}_\infty$ is diagonal in a regional Gaussian occupation basis. Classical (possibly randomized) postprocessing of the occupation outcomes then implements a binary test with false-click probability $\widetilde{q}_0 \equiv 1 - \widetilde{p}_0 = o(\chi)$ and click probability $\widetilde{q}_1 \equiv 1 - \widetilde{p}_1 = 1 - {\rm exp}[-r_{\eta,\theta}\chi + o(\chi)]$. Note that this Gaussian transformation acts jointly across modes inside $A$ on each copy (no claim of constant circuit depth or single-site readout), while requiring no entangling operations across copies.

Whenever $\widetilde{q}_0 > 0$ and $\widetilde{q}_1 > 0$ on a fixed finite ring, the naive any-click rule has exact equal-prior error $P_{\mathrm{err}}^{\mathrm{any}} = \frac{1}{2}[1 - (1 - \widetilde{q}_0)^n + (1 - \widetilde{q}_1)^n] \to 1/2$ as $n \to \infty$; instead, the optimal likelihood-ratio test on the $n$-copy binary click record achieves the classical Chernoff exponent $C_{\mathrm{bin}}$ (approaching $C_Q \sim \chi$), while the full $\ell$-bit occupation string retains at least as much discrimination information ($C_{\mathrm{G}} \ge C_{\mathrm{bin}}$). In the distinct weak-signal limit $n\chi \to c > 0$, $P_{\mathrm{err}}^{\mathrm{any}} \to \frac{1}{2}{\rm exp}(-r_{\eta,\theta} c)$ ($\approx 0.18394$ at $c = 1, r_{\eta,\theta} \to 1$), strictly above the joint optimum $(1 - D_n)/2 \to (1 - \sqrt{1 - \ee^{-c}})/2$ ($\approx 0.10247$); whether the full occupation string also matches $(1 - D_n)/2$ at $n\chi \to c$ remains open.

The construction proceeds in three steps. First, in a site-like basis adapted to the dephasing band, we define an idealized passband coupling to vacuum auxiliary modes inside an interior subinterval $A_{\mathrm{int}} \subset A$ and control its boundary correction (Lemma~\ref{lem:app_boundary_comm}); second, we rewrite this coupling back in the original site-fermion basis and truncate it strictly to $A$ with negligible shift in click probabilities; and third, we eliminate the auxiliary modes via full-rank Gaussian regularization and compactness, reducing the measurement to a single $A$-supported Gaussian rotation followed by occupation counting.

In the momentum basis, an independent-pair Gaussian state ${\rm exp}(\frac{1}{2}\sum_{k,k'} Z_{k,k'}\tilde{b}_k^\dagger \tilde{b}_{k'}^\dagger)\ket{0}$ has antisymmetric pairing matrix $Z_{k,k'} = z(k)\delta_{k',-k}$ with $z(-k) = -z(k)$. Transforming to the corresponding site-like basis $\tilde{b}_j = L^{-1/2}\sum_{k\in\NS}\ee^{\ii k j}\tilde{b}_k$ yields the antisymmetric translation-invariant matrix $Z_{jl} = L^{-1}\sum_{k\in\NS}\ee^{\ii k(j-l)}z(k)$ ($Z_{lj} = -Z_{jl}$), placing $Z$, the Fourier multiplier $F_\eta$, and the spatial projector $\mathsf{P}$ in a single compatible representation.

\begin{lemma}[Boundary correction for filtered Gaussian counting]
\label{lem:app_boundary_comm}
Assume $k_c = w^{-1} \to 0$ with $L k_c \to \infty$. Let $F_\eta$ be the Fourier multiplier on the $\NS$ ring of a smooth real even filter $\eta \in C_c^\infty(\mathbb{R}\setminus\{0\})$ obeying $0 \le \eta(y) \le 1$ and scaled by $k_c$, and let $\mathsf{P}$ be the spatial projector onto an interior interval $A_{\mathrm{int}} \subset A$ ($\mathsf{P}^\perp \equiv I - \mathsf{P}$). Choose a fixed real even smooth extension $\eta_{\mathrm{ext}} \in C_c^\infty(\mathbb{R}\setminus\{0\})$ depending only on $\eta$ and equal to $1$ on $\supp\eta$, let $\zeta_{\mathrm{b}}$ be any fixed odd function smooth on $\supp\eta_{\mathrm{ext}}$, and let $Z_{\mathrm{ext}}$ be the antisymmetric operator in the site-like basis with odd passband symbol $\alpha_c\eta_{\mathrm{ext}}(k/k_c)\zeta_{\mathrm{b}}(k/k_c)$. Set $\mathsf{T}_\theta \equiv \cos(\theta\sqrt{F_\eta\mathsf{P} F_\eta})$ for $\theta \in (0, \pi/2)$. Then
\begin{equation}
    \frac{1}{2}\Bigl(\|Z_{\mathrm{ext}}\|_{\Frob}^2 - \|\mathsf{T}_\theta Z_{\mathrm{ext}} \mathsf{T}_\theta^{\mathsf{T}}\|_{\Frob}^2\Bigr)
    = \frac{|A_{\mathrm{int}}|}{2L}\sum_{k\in\NS} |\alpha_c\zeta_{\mathrm{b}}(k/k_c)|^2\bigl[1 - \cos^4\bigl(\theta\eta(k/k_c)\bigr)\bigr] + O_{\eta,\zeta_{\mathrm{b}}}(\alpha_c^2).
    \label{eq:app_boundary_lemma}
\end{equation}
\end{lemma}

\begin{proof}
\emph{Step 1 (Cross-boundary norm bounds).} By shifted Poisson summation, $|F_\eta(r)| \le C_{m_0} k_c(1 + k_c|r|)^{-m_0} + O_{m_0}(k_c(k_c L)^{-m_0})$ for every integer $m_0 \ge 2$. Since at most $2|r|$ site pairs of displacement $r$ cross the two boundaries of $A_{\mathrm{int}}$,
\begin{equation}
    \|\mathsf{P}^\perp F_\eta \mathsf{P}\|_{\Frob}^2
    \le 2\sum_{r\in\mathcal{R}_L} |r|\,|F_\eta(r)|^2
    \le C_\eta k_c^2\sum_{r\in\mathbb{Z}} |r|(1 + k_c|r|)^{-2m_0} + o(1) = O_\eta(1),
    \label{eq:app_uniform_cross_boundary}
\end{equation}
uniformly in $L$ and $|A_{\mathrm{int}}|$, whence $\|[\mathsf{P}, F_\eta]\|_{\Frob} = \sqrt{2}\|\mathsf{P}^\perp F_\eta\mathsf{P}\|_{\Frob} = O_\eta(1)$ and identically $\|[\mathsf{P}, Z_{\mathrm{ext}}]\|_{\Frob} = O_{\eta,\zeta_{\mathrm{b}}}(\alpha_c)$ (since $\eta_{\mathrm{ext}}\zeta_{\mathrm{b}} \in C_c^\infty(\mathbb{R}\setminus\{0\})$ depends only on $\eta$ and $\zeta_{\mathrm{b}}$), while $\|F_\eta\|_{\opnorm} \le 1$ (since $0 \le \eta \le 1$) and $\|Z_{\mathrm{ext}}\|_{\opnorm} = O_{\eta,\zeta_{\mathrm{b}}}(\alpha_c)$.

\emph{Step 2 (Closed-trace expansion and boundary terms).} Because $\eta$ is real and even on the symmetric $\NS$ grid, $F_\eta$ and $B \equiv F_\eta\mathsf{P} F_\eta$ are real symmetric, so $\mathsf{T}_\theta^{\mathsf{T}} = \mathsf{T}_\theta^\dagger = \mathsf{T}_\theta$. Writing $\mathsf{T}_\theta^2 = \sum_{m=0}^\infty c_m B^m$ with $c_0 = 1$ and $c_m = (-1)^m (2\theta)^{2m}/[2(2m)!]$ ($m \ge 1$) cancels the $m = n = 0$ term and gives
\begin{equation}
    \frac{1}{2}\Bigl(\|Z_{\mathrm{ext}}\|_{\Frob}^2 - \|\mathsf{T}_\theta Z_{\mathrm{ext}} \mathsf{T}_\theta^{\mathsf{T}}\|_{\Frob}^2\Bigr)
    = -\frac{1}{2}\sum_{\substack{m,n \ge 0 \\ m + n \ge 1}} c_m c_n \Tr\bigl(B^m Z_{\mathrm{ext}}^\dagger B^n Z_{\mathrm{ext}}\bigr).
    \label{eq:app_boundary_series}
\end{equation}
For each pair with $r \equiv m + n \ge 1$, expanding $B = F_\eta\mathsf{P} F_\eta$ and cycling one factor of $\mathsf{P}$ to the left writes $\Tr(B^m Z_{\mathrm{ext}}^\dagger B^n Z_{\mathrm{ext}}) = \Tr(\mathsf{P} X_1 \mathsf{P} X_2 \cdots \mathsf{P} X_r)$, where the $X_j$ contain in total $2r$ factors of $F_\eta$ together with one $Z_{\mathrm{ext}}^\dagger$ and one $Z_{\mathrm{ext}}$. Substituting $\mathsf{P} = I - \mathsf{P}^\perp$ in the remaining $r - 1$ factors yields the bulk trace $\Tr(\mathsf{P} X_1 \cdots X_r)$ plus $2^{r-1} - 1$ boundary traces $(-1)^{|S|}\Tr(\mathsf{P} Y_1 \mathsf{P}^\perp \cdots \mathsf{P}^\perp Y_{|S|+1})$ ($\emptyset \ne S \subseteq \{2,\dots,r\}$). Because every such closed trace exits and re-enters $\mathsf{P}$, it contains two distinct cross-boundary factors $W_1 = \mathsf{P} Y_1 \mathsf{P}^\perp$ and $W_{\mathrm{last}} = \mathsf{P}^\perp Y_{|S|+1} \mathsf{P}$. Expanding $\mathsf{P}(A_1\cdots A_q)\mathsf{P}^\perp = \sum_{j=1}^q \mathsf{P} A_1\cdots A_{j-1}[\mathsf{P}, A_j]A_{j+1}\cdots A_q\mathsf{P}^\perp$ and applying $|\Tr(W_1\cdots W_q)| \le \|W_1\|_{\Frob}\|W_q\|_{\Frob}\prod_{i=2}^{q-1}\|W_i\|_{\opnorm}$ collects $\alpha_c^2$ from the two factors $Z_{\mathrm{ext}}^\dagger, Z_{\mathrm{ext}}$ and bounds every nonempty-$S$ trace by $C_{\eta,\zeta_{\mathrm{b}}}'(r + 1)^2\alpha_c^2$. Using the uniform bound $|c_m c_n| \le (2\theta)^{2r}/[(2m)!(2n)!]$ (valid for all $m, n \ge 0$, including $m = 0$ or $n = 0$), summing over $2^{r-1} - 1 \le 2^r$ subsets $S$ and over $m, n$ converges absolutely to $O_{\eta,\zeta_{\mathrm{b}}}(\alpha_c^2)$ because the factorial denominators dominate $2^r (r + 1)^2 (2\theta)^{2r}$.

\emph{Step 3 (Translation-invariant bulk contribution).} Because $F_\eta$ is even in $k$, it commutes identically with $Z_{\mathrm{ext}}$ and $Z_{\mathrm{ext}}^\dagger$; resumming the bulk terms yields $\frac{1}{2}\Tr\{\mathsf{P}[I - \cos^4(\theta F_\eta)]Z_{\mathrm{ext}}^\dagger Z_{\mathrm{ext}}\}$, which equals the leading sum in Eq.~\eqref{eq:app_boundary_lemma} by translation invariance.
\end{proof}

\begin{theorem}[Regional Gaussian measurements]
\label{thm:app_gaussian_readout}
For Protocol~I at $t = T = L/2$ across $\xi^2 \ll L \ll \xi^3$, whenever $\liminf(\ell/\xi) > 0$ and $\limsup\chi < \infty$ (i.e., $\xi \lesssim \ell \lesssim b_L$, covering both $\chi \to c \in (0, \infty)$ and $\chi \to 0$ with $\liminf(\ell/\xi) > 0$), there exists a sequence of parity-preserving Gaussian transformations supported on $A$ followed by occupation counting whose classical Chernoff exponent satisfies $C_{\mathrm{G}}/C_Q(A) \to 1$.
\end{theorem}

\begin{proof}
We first establish $\liminf C_{\mathrm{G}}/C_Q(A) \ge r_{\eta,\theta}$ for any fixed filter $\eta$ and angle $\theta \in (0, \pi/2)$ along any sequence satisfying either $\chi \to c \in (0, \infty)$ or $\chi \to 0$ with $\liminf(\ell/\xi) > 0$, and then pass to the general bounded-$\chi$ sequence in Step~3.

\emph{Step 1 (Basis adapted to the dephasing band and ideal auxiliary-mode readout).} Set $N_w = \ell/w$ and $\alpha_c = (8\xi^2 k_c^2)^{-1} = \eta_3^{2/3}/8$, so $\chi \sim N_w\alpha_c^2/3 \asymp N_w\eta_3^{4/3}$. Fix a smooth even filter $0 \le \eta(y) \le 1$ supported on $\{y \mid y_{\min} \le |y| \le 2y_{\max}\}$ and equal to $1$ on $\{y \mid 2y_{\min} \le |y| \le y_{\max}\}$, splitting the single-particle space into $\mathcal{V} = \mathcal{V}_{\mathrm{in}} \oplus \mathcal{V}_{\mathrm{out}}$ with orthogonal projector $\mathsf{P}_\eta$ onto $\mathcal{V}_{\mathrm{in}} = \supp\eta$. For $k = k_c y$ ($y > 0$) in $\mathcal{V}_{\mathrm{in}}$, write each critical pair state as $\ket{\psi_k} \propto \ket{g_k} + r_k\ket{e_k}$ with $r_k = b_{e,k}/b_{g,k}$. By Eq.~\eqref{eq:app_moving_band_p_and_C}, $r_k(0) = -\ii\alpha_c/y^2 + o(\alpha_c)$ and $r_k(T) = r_k(0)\ee^{-2\ii\varepsilon_k T} = -\ii(\alpha_c/y^2)\ee^{2\ii y^3} + o(\alpha_c)$. Setting $\beta_k = -\ii\alpha_c/y^2$ and rotating to the orthonormal pair basis $\ket{g'_k} = (\ket{g_k} + \beta_k\ket{e_k})/\sqrt{1 + |\beta_k|^2}$, $\ket{e'_k} = (\ket{e_k} - \overline{\beta_k}\ket{g_k})/\sqrt{1 + |\beta_k|^2}$ transforms $r_k \mapsto r'_k = (r_k - \beta_k)/(1 + \overline{\beta_k}r_k)$, canceling the leading prepared amplitude so that $r'_k(0) = o(\alpha_c)$ and $r'_k(T) = -\ii(\alpha_c/y^2)(\ee^{2\ii y^3} - 1) + o(\alpha_c)$. Extending oddly to $y < 0$, the normalized in-band Gaussian pair states $\ket{Z_{\mathrm{in}}} = [\det(I_{\mathrm{in}} + Z_{\mathrm{in}}^\dagger Z_{\mathrm{in}})]^{-1/4}{\rm exp}(\frac{1}{2}\tilde{b}_{\mathrm{in}}^\dagger Z_{\mathrm{in}}\tilde{b}_{\mathrm{in}}^\dagger)\ket{0}$ have symbols $Z_{\mathrm{in},0}(y) = o(\alpha_c)$ and $Z_{\mathrm{in},1}(y) = \alpha_c\zeta_{\mathrm{b}}(y) + o(\alpha_c)$ uniformly on $\supp\eta$, where $\zeta_{\mathrm{b}}(y) = -\ii\sgn(y)(\ee^{2\ii|y|^3} - 1)/y^2$ and $\|Z_{\mathrm{in},j}\|_{\opnorm} = O(\alpha_c) \to 0$.

Trim a buffer $L_{\mathrm{buf}} = \lfloor w\eta_3^{-1/6}\rfloor$ from each end of $A$ to obtain $A_{\mathrm{int}} \subset A$ with projector $\mathsf{P}$. Because $w/\xi = \eta_3^{1/3}$, we have $L_{\mathrm{buf}}/\xi \asymp \eta_3^{1/6} \to 0$, so $w \ll L_{\mathrm{buf}} \ll \ell$ and $\alpha_c^2/\chi = O(N_w^{-1}) \to 0$ under either hypothesis. Coupling the filtered interior modes $L_\eta\tilde{b} = \mathsf{P} F_\eta\tilde{b}$ to vacuum auxiliaries $a_{\mathrm{aux}}$ via the beamsplitter generator $\ii(a_{\mathrm{aux}}^\dagger L_\eta\tilde{b} - \tilde{b}^\dagger L_\eta^\dagger a_{\mathrm{aux}})$ at angle $\theta \in (0, \pi/2)$ maps $\tilde{b}^\dagger \mapsto \tilde{b}^\dagger\mathsf{T}_\theta + \cdots$ (with $\mathsf{T}_\theta = \mathsf{T}_{\mathrm{in}} \oplus I_{\mathrm{out}}$). Projecting the auxiliary modes onto their vacuum state therefore transforms $Z_{\mathrm{in}} \mapsto \mathsf{T}_{\mathrm{in}} Z_{\mathrm{in}} \mathsf{T}_{\mathrm{in}}^{\mathsf{T}}$, while out-of-band determinants cancel identically in the vacuum acceptance probability,
\begin{equation}
    p_{\mathrm{acc}}^2(Z_{\mathrm{in}}) = \frac{\det[I_{\mathrm{in}} + (\mathsf{T}_{\mathrm{in}} Z_{\mathrm{in}} \mathsf{T}_{\mathrm{in}}^{\mathsf{T}})^\dagger(\mathsf{T}_{\mathrm{in}} Z_{\mathrm{in}} \mathsf{T}_{\mathrm{in}}^{\mathsf{T}})]}{\det(I_{\mathrm{in}} + Z_{\mathrm{in}}^\dagger Z_{\mathrm{in}})}.
    \label{eq:app_vac_acceptance}
\end{equation}
Define the zero-extended pairing matrices $\overline{Z}_j \equiv Z_{\mathrm{in},j} \oplus 0_{\mathrm{out}}$ on the full single-particle space $\mathcal{V}$ (so $\mathsf{P}_\eta \overline{Z}_j \mathsf{P}_\eta = \overline{Z}_j$) and the unified positive semidefinite quadratic form $\mathcal{E}(Z) \equiv \frac{1}{2}(\|Z\|_{\Frob}^2 - \|\mathsf{T}_\theta Z \mathsf{T}_\theta^{\mathsf{T}}\|_{\Frob}^2)$ on $\mathcal{V}$, which satisfies $\mathcal{E}(\overline{Z}_j) = \frac{1}{2}(\|Z_{\mathrm{in},j}\|_{\Frob}^2 - \|\mathsf{T}_{\mathrm{in}} Z_{\mathrm{in},j} \mathsf{T}_{\mathrm{in}}^{\mathsf{T}}\|_{\Frob}^2)$. Because $\mathsf{T}_{\mathrm{in}}$ is a contraction, the singular values satisfy $s_j(\mathsf{T}_{\mathrm{in}} Z_{\mathrm{in}} \mathsf{T}_{\mathrm{in}}^{\mathsf{T}}) \le s_j(Z_{\mathrm{in}})$; applying $(x - y)/(1 + x) \le \ln(1 + x) - \ln(1 + y) \le x - y$ to each squared singular value gives $\mathcal{E}(\overline{Z}_j)/(1 + \|\overline{Z}_j\|_{\opnorm}^2) \le -\ln p_{\mathrm{acc}}(Z_{\mathrm{in},j}) \le \mathcal{E}(\overline{Z}_j)$.

On the common space $\mathcal{V}$, define the remainder $R \equiv \overline{Z}_1 - Z_{\mathrm{ext}}$, where $Z_{\mathrm{ext}}$ is the extended passband operator of Lemma~\ref{lem:app_boundary_comm}. Since $F_\eta$ annihilates modes outside $\supp\eta$, $I - \mathsf{T}_\theta^2 = \mathsf{P}_\eta(I - \mathsf{T}_\theta^2)\mathsf{P}_\eta$. Because $\eta_{\mathrm{ext}} = 1$ on $\supp\eta$, $R$ is antisymmetric, and $\mathsf{P}_\eta$ is real symmetric on the $\pm k$-symmetric passband, $\|\mathsf{P}_\eta R\|_{\opnorm} = \|R^{\mathsf{T}}\mathsf{P}_\eta\|_{\opnorm} = \|R\mathsf{P}_\eta\|_{\opnorm} = o(\alpha_c)$. Using $\mathsf{T}_\theta = \mathsf{T}_\theta^\dagger = \mathsf{T}_\theta^{\mathsf{T}} \le I$ and $I - \mathsf{T}_\theta^2 = \sin^2(\theta\sqrt{F_\eta\mathsf{P} F_\eta}) \le \theta^2 F_\eta\mathsf{P} F_\eta$,
\begin{equation}
    \mathcal{E}(R) = \frac{1}{2}\Tr\bigl[R^\dagger(I - \mathsf{T}_\theta^2)R + \mathsf{T}_\theta R(I - \mathsf{T}_\theta^2)R^\dagger \mathsf{T}_\theta\bigr]
    \le \|R\mathsf{P}_\eta\|_{\opnorm}^2\,\theta^2\Tr(F_\eta\mathsf{P} F_\eta)
    = o(\alpha_c^2\,\ell/w) = o(\chi).
    \label{eq:app_E_remainder}
\end{equation}
Because $\mathcal{E}$ is a positive semidefinite quadratic form on $\mathcal{V}$, Cauchy--Schwarz gives $|\mathcal{E}(\overline{Z}_1) - \mathcal{E}(Z_{\mathrm{ext}})| \le 2\sqrt{\mathcal{E}(Z_{\mathrm{ext}})\mathcal{E}(R)} + \mathcal{E}(R) = o(\chi)$, and the same estimate yields $\mathcal{E}_0 \equiv \mathcal{E}(\overline{Z}_0) = o(\chi)$. Applying Lemma~\ref{lem:app_boundary_comm} gives $\mathcal{E}_1 \equiv \mathcal{E}(\overline{Z}_1) = r_{\eta,\theta}\chi + O_{\eta,\zeta_{\mathrm{b}}}(\alpha_c^2) + o(\chi)$, where
\begin{equation}
    r_{\eta,\theta} = \frac{3}{2\pi}\int_0^\infty \frac{4\sin^2(y^3)}{y^4}\bigl[1 - \cos^4\bigl(\theta\eta(y)\bigr)\bigr]\,\dd y.
    \label{eq:app_readout_fraction}
\end{equation}

\emph{Step 2 (Truncation to $A$ in the site-fermion basis).} To obtain an operation strictly localized on $A$, we express the ideal coupling back in the original site-fermion Nambu basis $(f_j, f_j^\dagger)$ and truncate all coefficients outside $A$. The map from site fermions to $\tilde{b}$ is a momentum-space $2 \times 2$ unitary $U_L(k)$ equal to the product of the critical Bogoliubov rotation (angle $\vartheta_k = (\pi - k)/2$, smooth away from $k = 0$) and the pair rotation (parameter $\beta_k = -\ii\alpha_c/y^2$ for $y > 0$, extended smoothly to $y < 0$ by particle--hole symmetry, with all derivatives bounded uniformly in $L$ on $\supp\eta \subset \{y \mid y_{\min} \le |y| \le 2y_{\max}\}$). Hence $\mathcal{B}_L(y) \equiv \eta(y)U_L(k_c y)$ satisfies $\sup_y \|\partial_y^m \mathcal{B}_L(y)\|_{\opnorm} \le C_m$ for every integer $m \ge 0$, uniformly in $L$. Repeated integration by parts and shifted Poisson summation yield $\|\mathcal{B}_L(r)\|_{\opnorm} \le C_{m_0} k_c(1 + k_c|r|)^{-m_0} + O_{m_0}(k_c(k_c L)^{-m_0})$ on $|r| \le L/2$. Truncating the operator coefficients of $L_\eta\tilde{b}$ strictly to $A$ discards sites at distance at least $L_{\mathrm{buf}}$ from $A_{\mathrm{int}}$, giving discarded squared Frobenius norm $\mathcal{T} \le C_{m_0} N_w(w/L_{\mathrm{buf}})^{m_0} = O_{m_0}(N_w \eta_3^{m_0/6})$, so $\mathcal{T}/\chi \lesssim \eta_3^{m_0/6 - 4/3} \to 0$ for any $m_0 > 8$.

Let $H_{\mathrm{id}}$ and $H_{\mathrm{tr}}$ denote the ideal and truncated quadratic coupling generators, with Majorana coefficient matrices $M_{\mathrm{id}}$ and $M_{\mathrm{tr}}$ satisfying $\|M_{\mathrm{id}} - M_{\mathrm{tr}}\|_{\Frob}^2 = O(\mathcal{T})$, and let $\ket{\psi_j^{\mathrm{dil}}} = \ee^{-\ii\theta H_{\mathrm{id}}}\ket{\Psi_j}\otimes\ket{0}_{\mathrm{aux}}$ and $\ket{\phi_j^{\mathrm{dil}}} = \ee^{-\ii\theta H_{\mathrm{tr}}}\ket{\Psi_j}\otimes\ket{0}_{\mathrm{aux}}$ be the dilated pure states on the full ring plus auxiliary modes, where $\ket{\Psi_0} = \ket{\Psi(0)}$ and $\ket{\Psi_1} = \ket{\Psi(T)}$. Along the pure Gaussian path $\ket{\phi_j(s)} = \ee^{\ii s H_{\mathrm{tr}}}\ee^{-\ii s H_{\mathrm{id}}}\ket{\Psi_j}\otimes\ket{0}_{\mathrm{aux}}$ ($s \in [0, \theta]$), the instantaneous generator $H_{\mathrm{path}}(s) = \ee^{\ii s H_{\mathrm{tr}}}(H_{\mathrm{id}} - H_{\mathrm{tr}})\ee^{-\ii s H_{\mathrm{tr}}}$ has variance bounded by $\frac{1}{4}\|M_{\mathrm{id}} - M_{\mathrm{tr}}\|_{\Frob}^2 = O(\mathcal{T})$ via Eq.~\eqref{eq:app_wick_variance}, giving $D(\ket{\psi_j^{\mathrm{dil}}}, \ket{\phi_j^{\mathrm{dil}}}) \le \frac{\theta}{2}\|M_{\mathrm{id}} - M_{\mathrm{tr}}\|_{\Frob} = O(\sqrt{\mathcal{T}})$ independently of $L$. Letting $\Pi_{\mathrm{rej}} \equiv I_{\mathrm{ring}} \otimes (I_{\mathrm{aux}} - \ketbra{0}_{\mathrm{aux}})$ be the non-vacuum click projector, so $q_j = 1 - p_{\mathrm{acc},j} = \|\Pi_{\mathrm{rej}}\ket{\psi_j^{\mathrm{dil}}}\|^2$ and $\widetilde{q}_j = 1 - \widetilde{p}_j = \|\Pi_{\mathrm{rej}}\ket{\phi_j^{\mathrm{dil}}}\|^2$, the triangle inequality yields
\begin{equation}
    \bigl|\sqrt{q_j} - \sqrt{\widetilde{q}_j}\bigr|
    \le \min_{\varphi}\bigl\|\Pi_{\mathrm{rej}}\bigl(\ket{\psi_j^{\mathrm{dil}}} - \ee^{\ii\varphi}\ket{\phi_j^{\mathrm{dil}}}\bigr)\bigr\|
    \le \sqrt{2}\,D\bigl(\ket{\psi_j^{\mathrm{dil}}}, \ket{\phi_j^{\mathrm{dil}}}\bigr)
    = O(\sqrt{\mathcal{T}}) = o(\sqrt{\chi}).
    \label{eq:app_sqrt_click_shift}
\end{equation}
Because $q_0 = o(\chi)$ and $q_1 = O(\chi)$ (for $\chi \to 0$) or $q_1 \to 1 - \ee^{-r_{\eta,\theta} c}$ (for $\chi \to c > 0$), multiplying Eq.~\eqref{eq:app_sqrt_click_shift} by $\sqrt{q_j} + \sqrt{\widetilde{q}_j}$ yields $\widetilde{q}_0 = o(\chi)$ and $\widetilde{q}_1 = q_1 + o(\chi)$, hence $-\ln\widetilde{p}_0 = o(\chi)$ and $-\ln\widetilde{p}_1 = r_{\eta,\theta}\chi + o(\chi)$ in both regimes. Now fix any $s \in (0, 1)$ in the binary Chernoff sum $Q_{\mathrm{bin}}(s) = (1 - \widetilde{q}_1)^s (1 - \widetilde{q}_0)^{1-s} + \widetilde{q}_1^s \widetilde{q}_0^{1-s}$. When $\chi \to 0$, the first term is $1 - s r_{\eta,\theta}\chi + o(\chi)$ while the second is $\chi(\widetilde{q}_1/\chi)^s(\widetilde{q}_0/\chi)^{1-s} = o(\chi)$, giving $\liminf C_{\mathrm{bin}}/\chi \ge -\limsup\chi^{-1}\ln Q_{\mathrm{bin}}(s) = s r_{\eta,\theta}$; when $\chi \to c > 0$, $Q_{\mathrm{bin}}(s) \to \ee^{-s r_{\eta,\theta} c}$ gives the identical bound $\liminf C_{\mathrm{bin}}/\chi \ge s r_{\eta,\theta}$. Since $s \in (0, 1)$ was arbitrary, letting $s \uparrow 1$ last yields $\liminf C_{\mathrm{bin}}/\chi \ge r_{\eta,\theta}$.

\emph{Step 3 (Elimination of auxiliaries and parameter selection along the sequence).} After truncation, the coupling unitary $U_{\mathrm{tr}} = \ee^{-\ii\theta H_{\mathrm{tr}}}$ acts exclusively on $A$ and the auxiliary modes. As a full-rank Gaussian regularization on each fixed finite ring producing a strictly positive Gaussian operator amenable to Bravyi's diagonalization theorem~\cite{Bravyi2005}, replace the auxiliary vacuum projectors by full-rank thermal states $\tau_{\beta_{\mathrm{aux}}} = \ee^{-\beta_{\mathrm{aux}} N_{\mathrm{aux}}}/\Tr(\ee^{-\beta_{\mathrm{aux}} N_{\mathrm{aux}}})$ ($\beta_{\mathrm{aux}} > 0$). The acceptance effect on $A$,
\begin{equation}
    \mathsf{M}_{\beta_{\mathrm{aux}}} = \Tr_{\mathrm{aux}}\bigl[(I_A \otimes \tau_{\beta_{\mathrm{aux}}}^{1/2}) U_{\mathrm{tr}}^\dagger (I_A \otimes \tau_{\beta_{\mathrm{aux}}}) U_{\mathrm{tr}} (I_A \otimes \tau_{\beta_{\mathrm{aux}}}^{1/2})\bigr], \qquad
    0 < \mathsf{M}_{\beta_{\mathrm{aux}}} \le I_A,
    \label{eq:app_Mbeta_effect}
\end{equation}
normalizes to the reduced state on $A$ of a strictly positive even Gaussian operator, hence preserves even Gaussian form~\cite{Bravyi2005} and is diagonalized by a parity-preserving rotation $R_{\beta_{\mathrm{aux}}} \in \mathrm{SO}(2\ell)$ in an occupation basis on $A$. As $\beta_{\mathrm{aux}} \to \infty$ on the fixed finite ring, $\mathsf{M}_{\beta_{\mathrm{aux}}}$ converges in operator norm to the exact vacuum acceptance effect $\mathsf{M}_\infty$ (satisfying $\Tr(\mathsf{M}_\infty \rho_{j,A}) = \widetilde{p}_j$). Passing to a convergent subsequence $R_{\beta_m} \to R_* \in \mathrm{SO}(2\ell)$ by compactness shows that $\mathsf{M}_\infty$ is diagonal in the limiting Gaussian occupation basis $R_*$, with diagonal entries in $[0, 1]$. Placing the JW cut at a boundary of $A$ ensures that the parity-preserving transformation $R_*$ and occupation counting act strictly on spin operators supported on $A$, with no auxiliary modes needed in the final measurement; implementing the binary test by classical (possibly randomized) postprocessing of the occupation outcomes gives $C_{\mathrm{G}}(R_*) \ge C_{\mathrm{bin}}$ via classical data processing.

For any fixed parameter triple $(y_{\min}^{(m)}, y_{\max}^{(m)}, \theta^{(m)})$ with $r_{\eta^{(m)},\theta^{(m)}} \ge 1 - 1/m$, let $C_{\mathrm{G}}^{(m)}$ denote the resulting classical Chernoff exponent along a general ring sequence satisfying $\liminf(\ell/\xi) > 0$ and $\limsup\chi < \infty$. Because $\chi$ is bounded, every subsequence achieving $\liminf C_{\mathrm{G}}^{(m)}/C_Q(A)$ admits a further subsequence along which either $\chi \to c \in (0, \infty)$ or $\chi \to 0$, so Steps~1--3 yield $\liminf C_{\mathrm{G}}^{(m)}/C_Q(A) \ge 1 - 1/m$ along the full sequence. Advancing $m$ sufficiently slowly along the ring sequence then yields a single sequence of $A$-supported Gaussian measurements satisfying $\liminf C_{\mathrm{G}}/C_Q(A) \ge 1$; quantum data processing ($C_{\mathrm{G}} \le C_Q \sim \chi$) completes the proof.
\end{proof}

\section{Terminal Control}
\label{app:control}

This section proves that rounding off only the brief terminal layer $t \in [-\Delta, 0]$ ($w \ll \Delta \ll \xi$) decouples global recurrence from mesoscopic dynamics. Section~\ref{subapp:stieltjes_equivalence} shows that every single-time KZ-scale reduced state stays asymptotically unchanged and derives the smoothed high-momentum envelope; Sec.~\ref{subapp:minimum_jerk_proof} derives the exact minimum-jerk return loss in Eq.~(6) and its unique quintic minimizer $P_5$; and Sec.~\ref{subapp:hermite_family} analyzes higher-order smoothing profiles and explains why sufficiently brief smoothing can increase the global return loss.

\subsection{Preservation of mesoscopic dynamics}
\label{subapp:stieltjes_equivalence}

Let $\mathcal{S}$ denote the admissible class of fixed (parameter-independent) monotone profiles $f \in H^3(0, 1)$ satisfying $0 \le f(v) \le v$, $f'(v) \ge 0$ on $[0, 1]$, and the six $C^2$ endpoint constraints
\begin{equation}
    f(0) = f'(0) = f''(0) = 0, \qquad
    f(1) = 1, \quad f'(1) = 1, \quad f''(1) = 0.
    \label{eq:app_six_hermite}
\end{equation}
For any fixed $f \in C^4([0, 1]) \cap \mathcal{S}$, define $m_f(t) = -t/\xi^2$ on $[-\tau, -\Delta]$ and $m_f(t) = (\Delta/\xi^2)f(-t/\Delta)$ on $(-\Delta, 0]$ ($0 < \Delta \le \tau/2$), reducing to Protocol~II of the main text for $f = P_5(v) = 6v^3 - 8v^4 + 3v^5$.

\paragraph{Uniform preservation of regional states.}
Because $m_{\mathrm{I}}(t)$ and $m_f(t)$ coincide on $[-\tau, -\Delta]$, they enter $[-\Delta, 0]$ in the identical state at $t = -\Delta$. Across $[-\Delta, 0]$, $H_{\mathrm{I},k}(t) - H_{f,k}(t) = 2[m_{\mathrm{I}}(t) - m_f(t)]\sigma_z$. Setting $c_f \equiv \int_0^1 [v - f(v)]\,\dd v \in [0, 1/2]$ (with $c_{P_5} = 1/10$ via $v - P_5(v) = v(1-v)^3(1+3v)$), Duhamel's formula bounds the pair propagators uniformly in $k$,
\begin{equation}
    \|U_{\mathrm{I},k} - U_{f,k}\|_{\opnorm}
    \le \int_{-\Delta}^0 2|m_{\mathrm{I}}(t) - m_f(t)|\,\dd t
    = \frac{2 c_f \Delta^2}{\xi^2} \equiv d_{\Delta,f}.
    \label{eq:app_duhamel_terminal}
\end{equation}
For $t \ge 0$, both protocols evolve under the identical waiting Hamiltonian $H(1)$, so each pair projector transforms by common unitary conjugation, $\mathcal{P}_\nu(k,t) = U_k(t)\mathcal{P}_\nu(k,0)U_k^\dagger(t)$. Consequently, the pair projector error does not accumulate with waiting time, and using $\|\ketbra{\psi} - \ketbra{\phi}\|_{\opnorm} \le \|\ket{\psi} - \ket{\phi}\|_2 \le d_{\Delta,f}$ together with Eq.~\eqref{eq:app_full_band_envelope} gives $\delta_k^{\mathcal{P}}(t) \equiv \|\mathcal{P}_{\mathrm{I}}(k,t) - \mathcal{P}_f(k,t)\|_{\opnorm} = \delta_k^{\mathcal{P}}(0) \le \min(d_{\Delta,f}, C_0 q^{-2})$ ($q = k\xi$). By Eq.~\eqref{eq:app_nc_fan}, both singular values of the $2 \times 2$ covariance symbol difference equal $2\delta_k^{\mathcal{P}}$ (trace norm $4\delta_k^{\mathcal{P}}$). Splitting at $q_* = \sqrt{C_0/d_{\Delta,f}}$ evaluates $\int_0^\infty \min(d_{\Delta,f}, C_0 q^{-2})\,\dd q = 2\sqrt{C_0 d_{\Delta,f}}$, so Eq.~\eqref{eq:app_nuclear_compression} gives
\begin{equation}
    \sup_{t \ge 0} D\bigl(\rho_A^{\mathrm{I}}(t), \rho_A^f(t)\bigr)
    \le \frac{2\ell}{L}\sum_{k>0} \delta_k^{\mathcal{P}}
    \le \frac{\ell}{\pi\xi}\bigl(2\sqrt{C_0 d_{\Delta,f}} + \delta q\,d_{\Delta,f}\bigr)
    \le C_{u,f}\!\left(\frac{\Delta}{\xi} + \frac{\xi}{L}\right) \longrightarrow 0,
    \label{eq:app_all_time_proof}
\end{equation}
on $\ell = \lfloor u\xi \rfloor$ whenever $\Delta \ll \xi \ll L$. By the triangle inequality, $\sup_{t\ge 0}|D_{\mathrm{rev}}^{\mathrm{I}}(t) - D_{\mathrm{rev}}^f(t)| \le 2\sup_{t\ge 0} D(\rho_A^{\mathrm{I}}(t), \rho_A^f(t)) \to 0$, preserving the entire single-time mesoscopic revival curve. Similarly, $|p_{\mathrm{I},k} - p_{f,k}| \le \min(d_{\Delta,f}, C_1 q^{-4})$ gives $\int_0^\infty \min(d_{\Delta,f}, C_1 q^{-4})\,\dd q = \frac{4}{3} C_1^{1/4} d_{\Delta,f}^{3/4} = O((\Delta/\xi)^{3/2})$, yielding $D(\sigma_{\mathrm{I},+,\ell}, \sigma_{f,+,\ell}) \le C_{u,f}[(\Delta/\xi)^{3/2} + \xi/L] + \kappa_\ell^{\mathrm{I}} + \kappa_\ell^f \to 0$ when $\Delta \ll \xi$ and $L \gg \xi^2$ by Theorem~\ref{thm:app_parity_projection}.

\paragraph{Excitation bounds for smooth endpoints.}
Because $C^2$ endpoint matching eliminates jumps in the first two adiabatic amplitudes (whose highest-derivative terms are proportional to $\dot{m}$ and $\ddot{m}$) at both $t = -\Delta$ and $t = 0^-$, the leading terminal-boundary contributions begin at third adiabatic order (containing $m^{(3)}$, which may jump at the $C^2$ join $t = -\Delta$), while the gapped starting boundary at $t = -\tau$ remains separately controlled. Split Eq.~\eqref{eq:app_coupled_system} into $J_k(0) = \int_{-\tau}^0 \frac{\dot{\theta}_k(t)}{2}\ee^{\ii\phi_k(t)}\,\dd t$ and the feedback remainder $a_{e,f}(k) - J_k(0) = \int_{-\tau}^0 B_1(t)g(t)\,\dd(\ee^{\ii\phi_k(t)})$, where $g(t) \equiv a_g(t) - 1$. On $0 < k \le k_0 = \pi/4$ ($\alpha_k = (\xi h_k)^{-2}$), Eq.~\eqref{eq:app_ag_uniform_bound} gives $\sup_t |g(t)| = O(\alpha_k)$ and $\int_{-\tau}^0 |\dot{g}(t)|\,\dd t = O(\alpha_k)$, while Sec.~\ref{subapp:gronwall} gives $\|B_1\|_\infty + \TV_{[-\tau,0]}(B_1) = O(\alpha_k)$; one integration by parts immediately yields $|a_{e,f}(k) - J_k(0)| = O(\alpha_k^2) = O((\xi k)^{-4})$. Defining recursively $B_{j+1}(t) = \dot{B}_j(t)/[\ii\Omega_k(t)]$ ($B_1 = \ii b_1, B_2 = b_2, B_3 = -\ii b_3$), we obtain
\begin{align}
    b_1 &= \frac{h_k\dot{m}}{\varepsilon_k^3}, \qquad
    b_2 = \frac{h_k}{2}\!\left(\frac{\ddot{m}}{\varepsilon_k^4} - \frac{12 z_k\dot{m}^2}{\varepsilon_k^6}\right), \nonumber \\
    b_3 &= \frac{h_k}{4}\!\left(\frac{m^{(3)}}{\varepsilon_k^5} - \frac{40 z_k\dot{m}\ddot{m}}{\varepsilon_k^7} - \frac{12\dot{m}^3}{\varepsilon_k^7} + \frac{288 z_k^2\dot{m}^3}{\varepsilon_k^9}\right),
    \label{eq:app_b123_explicit}
\end{align}
and $|\dot{b}_3| \le C h_k[|m^{(4)}|/\varepsilon_k^5 + (|\dot{m}m^{(3)}| + \ddot{m}^2)/\varepsilon_k^6 + \dot{m}^2|\ddot{m}|/\varepsilon_k^7 + \dot{m}^4/\varepsilon_k^8]$. Because $m_f^{(3)}$ may have a finite jump at the $C^2$ join $t = -\Delta$, writing three integrations by parts in Riemann--Stieltjes form handles smooth variations and any interior jump $[B_3]_{-\Delta}$ simultaneously,
\begin{equation}
    J_k(0) = \eval{(B_1 - B_2 + B_3)\ee^{\ii\phi_k}}_{-\tau}^{0^-}
    - \int_{(-\tau, 0)} \ee^{\ii\phi_k(t)}\,\dd B_3(t).
    \label{eq:app_stieltjes_ibp}
\end{equation}
On $0 < k \le k_0$ with $k\Delta \ge 1$ and $1 \le \Delta \le \xi$, set $\Upsilon_k \equiv (\xi^2\Delta^2 h_k^4)^{-1}$ (matching the leading term $h_k m^{(3)}/(4\varepsilon_k^5) = O(\Upsilon_k)$ in $b_3$) and $\mu_k \equiv \Delta/(\xi^2 h_k) = O((\Delta/\xi)^2/(k\Delta)) = O(1)$. On $(-\Delta, 0)$, integrating $|\dot{b}_3|$ with $\varepsilon_k \ge 2h_k$ bounds $\TV_{(-\Delta,0)}(b_3) \le C\Upsilon_k(1 + \mu_k + \mu_k^2 + \mu_k^3)$, and both $|b_3(0^-)|$ and $|[b_3]_{-\Delta}|$ are $O(\Upsilon_k)$. On the linear segment $(-\tau, -\Delta)$, only the $\dot{m}^4/\varepsilon_k^8$ term is nonzero; substituting $z = m(t) + d_k$ bounds its integral by $O((\xi h_k)^{-6}) = O(\mu_k^2\Upsilon_k)$ independently of $\tau$, while the feedback remainder $O((\xi k)^{-4}) = O((\Delta/\xi)^2\Upsilon_k)$ is absorbed into $C\Upsilon_k$. Combining with Eqs.~\eqref{eq:app_full_band_envelope} and~\eqref{eq:app_B1_start_mi} (and the gapped range $k_0 < k < \pi$) establishes the uniform full-band bound across $0 < k < \pi$ and $1 \le \Delta \le \xi$,
\begin{equation}
    |a_{e,f}(k)| \le C\min\!\left\{1,\, \frac{1}{\xi^2 k^2}\min\bigl[1, (k\Delta)^{-2}\bigr]\right\}
    + C\frac{|\sin k|}{\xi^2}.
    \label{eq:app_general_C4_envelope}
\end{equation}

\subsection{Minimum-jerk return loss}
\label{subapp:minimum_jerk_proof}

Let $\widehat{g}(\omega) \equiv \int_0^1 g(v)\ee^{-\ii\omega v}\,\dd v$ denote the Fourier transform on $[0, 1]$, and define the terminal spectral filter $\mathcal{H}_f(\omega) \equiv \widehat{f''}(\omega) = \int_0^1 f''(v)\ee^{-\ii\omega v}\,\dd v$. Here $\omega = 4k\Delta$ is the dynamical pair phase accumulated across $[-\Delta, 0]$. Whereas the linear ramp stops with an abrupt velocity drop at $t = 0$ (giving unit filter weight at all frequencies), rounding off the endpoint over $[-\Delta, 0]$ keeps $\mathcal{H}_f(0) = f'(1) - f'(0) = 1$ for slow modes ($k\Delta \ll 1$) while suppressing fast modes ($k\Delta \gg 1$) as $|\mathcal{H}_f(\omega)| = O(\omega^{-2})$, shifting the dominant residual loss down to $k \asymp \Delta^{-1}$.

\begin{theorem}[Exact minimum-jerk asymptotics and recovery window]
\label{thm:app_exact_minimum_jerk}
Let $f \in C^4([0, 1]) \cap \mathcal{S}$ be any fixed monotone profile satisfying Eq.~\eqref{eq:app_six_hermite} and $0 \le f(v) \le v$, and fix $g_i = 1 + m_i > 1$.
\begin{enumerate}
    \item In the joint limit $L/\xi^2 \to \infty$ and $w \ll \Delta \ll \xi$, the finite-ring logarithmic return loss at $T = L/2$ obeys Eq.~(6) of the main text,
    \begin{equation}
        \Lambda_f(T) \sim \frac{L^3}{1179648\,\xi^4\Delta^3}\,J[f], \qquad
        J[f] \equiv \int_0^1 [f'''(v)]^2\,\dd v \ge J[P_5] = 192,
        \label{eq:app_exact_jerk_thm}
    \end{equation}
    with equality if and only if $f = P_5$.
    \item Across $\xi^2 \ll L \ll \xi^3$, for any terminal layer sequence satisfying $\Delta \ll \xi$, full global return ($F_f(T) \to 1$) holds if and only if $\Delta \gg L/\xi^{4/3}$, which is compatible with $\Delta \ll \xi$ if and only if $L \ll \xi^{7/3}$.
\end{enumerate}
\end{theorem}

\begin{proof}
Define the filtered amplitude $b_f^{(0)}(k) \equiv -\frac{\ii}{8\xi^2 k^2}\mathcal{H}_f(4k\Delta)$ and $V_0 \equiv L^3/(\xi^4\Delta^3)$.

\emph{Step 1 (Terminal excitation filter, uniform down to $\omega = 0$).} For any sequence of momenta satisfying $\xi^{-1} \ll k \ll 1$ and $\omega \equiv 4k\Delta \le \omega_{\max} < \infty$ (allowing both $\omega \to 0$ and $\omega \in [\omega_{\min}, \omega_{\max}]$), across $[-\Delta, 0]$ we have $m_f(t)/k \le \Delta/(\xi^2 k) = (k\Delta)/(\xi k)^2 \to 0$, giving $\varepsilon_k(t) = 2k[1 + O(k^2 + \Delta/(\xi^2 k))]$ and $\phi_k(t) - \phi_k(0) = -\omega v + O(k^3\Delta + (\Delta/\xi)^2) = -\omega v + o(1)$ ($v = -t/\Delta$). Second-order integration by parts on $[-\tau, -\Delta]$ (as in Sec.~\ref{subapp:moving_band}) with $a_g(-\Delta) = 1 + O((\xi k)^{-2})$ [Eq.~\eqref{eq:app_ag_uniform_bound}] and $B_1(-\Delta) = -\frac{\ii}{8\xi^2 k^2}[1 + O(k^2 + \Delta/(\xi^2 k))]$ yields the join amplitude $\ee^{-\ii\phi_k(0)}a_e(-\Delta) = -\frac{\ii}{8\xi^2 k^2}\ee^{-\ii\omega} + o((\xi k)^{-2})$. Directly integrating Eq.~\eqref{eq:app_coupled_system} across $[-\Delta, 0]$ using $v = -t/\Delta$ and Eq.~\eqref{eq:app_ag_uniform_bound} (without dividing by $\omega$) gives $\ee^{-\ii\phi_k(0)}[a_{e,f}(0) - a_e(-\Delta)] = \frac{\omega}{8\xi^2 k^2}\int_0^1 f'(v)\ee^{-\ii\omega v}\,\dd v + o((\xi k)^{-2})$. Integrating $\mathcal{H}_f(\omega) = \widehat{f''}(\omega)$ by parts once with $f'(1) = 1, f'(0) = 0$ gives
\begin{equation}
    \mathcal{H}_f(\omega) = \ee^{-\ii\omega} + \ii\omega\int_0^1 f'(v)\ee^{-\ii\omega v}\,\dd v,
    \label{eq:app_filter_ibp}
\end{equation}
combining the join and terminal contributions without division by $\omega$,
\begin{equation}
    8\xi^2 k^2\,\ee^{-\ii\phi_k(0)}a_{e,f}(k) = -\ii\mathcal{H}_f(4k\Delta) + o(1),
    \label{eq:app_compact_omega_conv}
\end{equation}
uniformly across $0 < 4k\Delta \le \omega_{\max}$ whenever $\xi k \to \infty$ and $k \to 0$. In particular, for $w \ll \Delta \ll \xi$ and $k_\omega = \omega/(4\Delta)$ on any compact $[\omega_{\min}, \omega_{\max}] \subset (0, \infty)$, the error in Eq.~\eqref{eq:app_compact_omega_conv} is $O_{\omega_{\min},\omega_{\max}}((\Delta/\xi)^2 + \Delta^{-2} + \Delta^{-3}) \to 0$.

\emph{Step 2 (Leading lattice loss and remainder control).} Assume $L/\xi^2 \to \infty$ and $w \ll \Delta \ll \xi$. On the positive $\NS$ frequencies $\omega_\mu = 4k_\mu\Delta = \delta\omega(\mu + 1/2)$ ($\delta\omega = 8\pi\Delta/L \to 0$, upper cutoff $4\pi\Delta \to \infty$), multiplying $4|b_f^{(0)}(k)|^2 = (16\xi^4 k^4)^{-1}|\mathcal{H}_f(4k\Delta)|^2$ by $\sin^2\delta_k \simeq L^2 k^6/576$ gives $[L^2/(9216\cdot 16\,\xi^4\Delta^2)]\omega^2|\mathcal{H}_f(\omega)|^2$. Since $|\mathcal{H}_f(\omega)| \le C\min(1, \omega^{-2})$ gives the integrable majorant $C\min(\omega^2, \omega^{-2})$ and $\sin^2\delta_{\omega/(4\Delta)} / [L^2(\omega/(4\Delta))^6/576]$ is uniformly bounded and converges to $1$ on compact $\omega$ intervals (as $\Delta \to \infty$ and $L/\Delta^3 \to 0$), dominated midpoint Riemann-sum convergence with $1 = [L/(8\pi\Delta)]\delta\omega$, $9216 \times 16 \times 8 = 1\,179\,648$, $\widehat{f'''}(\omega) = \ii\omega\mathcal{H}_f(\omega)$ [using $f''(0) = f''(1) = 0$], and Parseval's identity yields
\begin{equation}
    \sum_{k>0} 4\bigl|b_f^{(0)}(k)\bigr|^2 \sin^2\delta_k
    \sim \frac{V_0}{1179648\,\pi}\int_0^\infty \omega^2|\mathcal{H}_f(\omega)|^2\,\dd\omega
    = \frac{V_0}{1179648\,\pi}\int_0^\infty |\widehat{f'''}(\omega)|^2\,\dd\omega
    = \frac{V_0}{1179648}\,J[f].
    \label{eq:app_halfgrid_parseval}
\end{equation}

For $R_{\mathrm{tot},f}(k) \equiv \ee^{-\ii\phi_k(0)}a_{e,f}(k) - b_f^{(0)}(k)$, we partition $\sum_{k>0} 4\sin^2\delta_k|R_{\mathrm{tot},f}(k)|^2$ into four regions, namely (i) on the KZ core $k < \xi^{-1}$, $|a_{e,f}(k)| \le 1$ gives $\sum_{k<\xi^{-1}} |a_{e,f}(k)|^2\sin^2\delta_k \lesssim L^3\int_0^{\xi^{-1}} k^6\,\dd k = O(L^3/\xi^7)$, while boundedness of $\mathcal{H}_f$ gives $\sum_{k<\xi^{-1}} |b_f^{(0)}(k)|^2\sin^2\delta_k \lesssim (L^3/\xi^4)\int_0^{\xi^{-1}} k^2\,\dd k = O(L^3/\xi^7)$, so the core contributes $O(L^3/\xi^7) = V_0\cdot O((\Delta/\xi)^3) = o(V_0)$; (ii) the starting-boundary term in Eq.~\eqref{eq:app_general_C4_envelope} contributes $O(L/\xi^4) = V_0\cdot O(\Delta^3/L^2) = o(V_0)$, since $\Delta \ll \xi$ and $L \gg \xi^2$ give $\Delta^3/L^2 \ll \xi^3/\xi^4 = \xi^{-1} \to 0$; (iii) on $k \ge \xi^{-1}$, Eq.~\eqref{eq:app_general_C4_envelope} and $|\mathcal{H}_f(\omega)| \le C\min(1, \omega^{-2})$ provide the integrable majorant $C V_0\,\delta\omega\min(\omega_\mu^2, \omega_\mu^{-2})$, bounding the tails $\omega < \omega_{\min}$ and $\omega > \omega_{\max}$ by $O(V_0(\omega_{\min}^3 + \delta\omega^3 + \omega_{\max}^{-1}))$; and (iv) on $[\omega_{\min}, \omega_{\max}]$, Step~1 gives $o_{\omega_{\min},\omega_{\max}}(V_0)$. Taking the joint limit first and then $\omega_{\min} \downarrow 0, \omega_{\max} \uparrow \infty$ yields $\sum_{k>0} 4\sin^2\delta_k|R_{\mathrm{tot},f}(k)|^2 = o(V_0)$, and Cauchy--Schwarz bounds the cross term with $b_f^{(0)}(k)$ by $o(V_0)$. Moreover, $p_{f,k}^2 \le C\min(1, (\xi k)^{-8})$ and $\sin^2\delta_k \le C L^2 k^6$ yield
\begin{equation}
    \sum_{k>0} p_{f,k}^2\sin^2\delta_k
    \le C L^3\!\left(\int_0^{\xi^{-1}} k^6\,\dd k + \xi^{-8}\int_{\xi^{-1}}^\pi k^{-2}\,\dd k\right)
    = O\!\left(\frac{L^3}{\xi^7}\right) = o(V_0),
    \label{eq:app_quartic_corr}
\end{equation}
while $\max_{k>0} x_{f,k}(T) \to 0$. Linearizing the logarithm via Eq.~\eqref{eq:app_log_bracket} proves Eq.~\eqref{eq:app_exact_jerk_thm}.

\emph{Step 3 (Variational minimum).} First note that $P_5 \in \mathcal{S}$, since it satisfies Eq.~\eqref{eq:app_six_hermite}, $P_5'(v) = v^2(18 - 32v + 15v^2) \ge 0$, and $v - P_5(v) = v(1 - v)^3(1 + 3v) \ge 0$ on $[0, 1]$. For any $f \in \mathcal{S} \subset H^3(0, 1)$, writing $f = P_5 + h$ with $h, h', h''$ vanishing at $v = 0, 1$, three integrations by parts and $P_5^{(6)} \equiv 0$ eliminate the cross term $\int_0^1 P_5''' h'''\,\dd v$, giving
\begin{equation}
    J[P_5 + h] = J[P_5] + \int_0^1 [h'''(v)]^2\,\dd v \ge J[P_5] = 192,
    \label{eq:app_P5_orthog}
\end{equation}
with equality iff $h \equiv 0$. Directly integrating $P_5'''(v) = 12(15v^2 - 16v + 3)$ confirms $J[P_5] = 192$ and $192/1\,179\,648 = 1/6144$, yielding $\Lambda_{\mathrm{II}}(T) \sim L^3/(6144\,\xi^4\Delta^3)$.

\emph{Step 4 (Absence of recovery for $\Delta = O(w)$ and necessary-and-sufficient recovery window).} Suppose instead that $k_c\Delta \to d \in [0, \infty)$ across $\xi^2 \ll L \ll \xi^3$. On any compact moving band $y = k/k_c \in [y_{\min}, y_{\max}] \subset (0, \infty)$, Step~1 applies directly (including $d = 0$) and yields the uniform additive limit $64\xi^4 k_c^4 y^4 p_{f,k_c y} = |\mathcal{H}_f(4dy)|^2 + o(1)$ (remaining valid even at zeros of $\mathcal{H}_f$). Dominated convergence using Eq.~\eqref{eq:app_full_band_envelope} yields
\begin{equation}
    \Lambda_f(T) \sim \frac{L^2}{4608\,\xi^4}\,R_f(d), \qquad
    R_f(d) \equiv \frac{6}{\pi}\int_0^\infty \frac{\sin^2(y^3)}{y^4}\,|\mathcal{H}_f(4dy)|^2\,\dd y.
    \label{eq:app_delta_Ow}
\end{equation}
Because $\mathcal{H}_f(0) = f'(1) - f'(0) = 1$ and $\mathcal{H}_f$ is continuous, $R_f(d) > 0$ for every finite $d \ge 0$ (with $R_f(0) = 1$), so $\Lambda_f(T) \to \infty$. Consequently, if any sequence $\Delta \ll \xi$ fails to satisfy $\Delta \gg w$, it has a subsequence with $k_c\Delta \to d \in [0, \infty)$ along which $F_f(T) \to 0$; full global return $F_f(T) \to 1$ therefore necessitates $\Delta \gg w$, whereupon Part~1 forces $V_0 \to 0$, i.e., $\Delta \gg L/\xi^{4/3}$. Conversely, whenever $L \gg \xi^2$, the ratio $(L/\xi^{4/3})/w = 24^{1/3}(L/\xi^2)^{2/3} \to \infty$, so $\Delta \gg L/\xi^{4/3}$ automatically implies $\Delta \gg w$ and Part~1 gives $\Lambda_f(T) \to 0$ ($F_f(T) \to 1$), establishing Part~2.
\end{proof}

Defining the crossover duration $\Delta_* \equiv L/\xi^{4/3}$, Theorem~\ref{thm:app_exact_minimum_jerk} shows that across $\xi^2 \ll L \ll \xi^3$ with $\Delta \ll \xi$, $F_f(T) \to 0$ for $\Delta/\Delta_* \to 0$, $F_f(T) \to {\rm exp}[-J[f]/(1179648\,a^3)]$ for $\Delta/\Delta_* \to a \in (0, \infty)$, and $F_f(T) \to 1$ for $\Delta/\Delta_* \to \infty$, clarifying the scaling boundary in Fig.~2(b). Moreover, the short-layer function $R_f(d)$ in Eq.~\eqref{eq:app_delta_Ow} matches the minimum-jerk law rigorously as $d \to \infty$; setting $\omega = 4dy$ gives $d^3 R_f(d) = \frac{3}{32\pi}\int_0^\infty \omega^2|\mathcal{H}_f(\omega)|^2[\sin((\omega/4d)^3)/(\omega/4d)^3]^2\,\dd\omega$, and since $|\sin x / x| \le 1$ and $\omega^2|\mathcal{H}_f(\omega)|^2 \in L^1(0, \infty)$, dominated convergence and Parseval's identity yield $d^3 R_f(d) \to \frac{3}{32}J[f]$; substituting $d^3 = 24\Delta^3/L$ reproduces Eq.~\eqref{eq:app_exact_jerk_thm} exactly.

\subsection{Higher-order smoothing}
\label{subapp:hermite_family}

Generalizing $P_5$ to odd degrees $M \in \{3, 5, 7, \dots\}$ with $C^{(M-1)/2}$ endpoint matching [$P_M^{(j)}(0) = 0$ for $0 \le j \le (M-1)/2$; $P_M(1) = P_M'(1) = 1$, $P_M^{(j)}(1) = 0$ for $2 \le j \le (M-1)/2$] uniquely selects
\begin{equation}
    P_M(v) = v I_v\!\left(\frac{M - 1}{2},\, \frac{M + 1}{2}\right)
    = \sum_{j=(M+1)/2}^M \frac{j}{M}\binom{M}{j} v^j (1 - v)^{M-j},
    \label{eq:app_PM_def}
\end{equation}
where $I_v$ is the regularized incomplete beta function ($P_3(v) = 2v^2 - v^3$, $P_5(v) = 6v^3 - 8v^4 + 3v^5$). Every $P_M$ is monotone with $0 \le P_M(v) \le v$. Letting $X \sim \mathrm{Beta}((M - 1)/2, (M + 1)/2)$ so that $I_v = \Pr(X \le v)$, the Duhamel area factor evaluates directly as $c_M = \int_0^1 v(1 - I_v)\,\dd v = \frac{1}{2}\mathbb{E}[X^2] = (M - 1)/(8M)$. As $M \to \infty$ (within the fixed-profile family, distinct from size-dependent schedules $M_L \to \infty$), forcing higher endpoint derivatives to vanish compresses roughly half the field drop into an interior transition layer of width $\asymp \Delta/\sqrt{M}$ around $v = (M+1)/(2M)$, increasing the peak ramp velocity to $\max_v P_M'(v) \asymp \sqrt{M}$ (physical speed $\asymp \xi^{-2}\sqrt{M}$).

For any smooth monotone $f$ with $f(0) = f'(0) = 0$, $f(1) = f'(1) = 1$, and $0 \le f(v) \le v$ ($f \not\equiv v$), expanding $\ee^{-\ii\omega v} = 1 - \ii\omega v - \frac{1}{2}\omega^2 v^2 + O(\omega^3)$ in $\mathcal{H}_f(\omega) = \int_0^1 f''(v)\ee^{-\ii\omega v}\,\dd v$ and integrating by parts gives $\int_0^1 v f''(v)\,\dd v = [v f'(v) - f(v)]_0^1 = 0$ and $-\frac{1}{2}\int_0^1 v^2 f''(v)\,\dd v = \frac{1}{2} - \int_0^1 f(v)\,\dd v = \int_0^1 [v - f(v)]\,\dd v$, yielding
\begin{equation}
    \mathcal{H}_f(\omega) = 1 + c_f \omega^2 + O(\omega^3), \qquad
    |\mathcal{H}_f(\omega)|^2 = 1 + 2c_f\omega^2 + o(\omega^2), \qquad
    c_f \equiv \int_0^1 [v - f(v)]\,\dd v > 0.
    \label{eq:app_low_freq_enhance}
\end{equation}
Because $\bigl||\mathcal{H}_f(\omega)|^2 - 1\bigr| \le C_f\min(\omega^2, 1)$, the difference quotient $[R_f(d) - 1]/d^2$ in Eq.~\eqref{eq:app_delta_Ow} has the integrable majorant $C_f y^{-2}\sin^2(y^3)$. Dominated convergence and the integral $I_{3,2} = \int_0^\infty y^{-2}\sin^2(y^3)\,\dd y = \pi 2^{-2/3}/[3\Gamma(4/3)]$ from Eq.~\eqref{eq:app_tonelli_Irbeta} yield the small-$d$ expansion of the fixed-$d$ limiting function,
\begin{equation}
    R_f(d) = 1 + \frac{64\cdot 2^{-2/3}}{\Gamma(4/3)}\,c_f d^2 + o(d^2)
    \qquad \bigl(R_{P_5}(d) = 1 + 4.51494\,d^2 + o(d^2)\bigr).
    \label{eq:app_small_d_Rf}
\end{equation}
Since $c_f > 0$, $R_f(d) > 1$ for sufficiently small $d > 0$, because when the terminal duration is too short to suppress the dephasing band, low-frequency enhancement outweighs high-frequency filtering and increases the limiting loss coefficient (note that Eq.~\eqref{eq:app_small_d_Rf} is the $d \downarrow 0$ expansion of the limiting function $R_f(d)$, not a finite-lattice remainder bound). For the $C^2$-matched admissible profiles of Theorem~\ref{thm:app_exact_minimum_jerk}, the long-layer limit $d = \Delta/w \gg 1$ enters the minimum-jerk scaling $R_f(d) \sim 3J[f]/(32 d^3)$. By contrast, profiles with only $C^1$ matching (such as $P_3$, for which the fixed-$d$ limit in Eq.~\eqref{eq:app_delta_Ow} still applies via Eqs.~\eqref{eq:app_full_band_envelope} and~\eqref{eq:app_compact_omega_conv}) have nonvanishing endpoint curvature and obey a slower large-$d$ decay. In the first-order filter sum $\sum_{k\ge\xi^{-1}} 4|b_{P_M}^{(0)}(k)|^2\sin^2\delta_k$, $M = 3$ ($C^1$) yields $\mathcal{H}_{P_3}(\omega) = (4 + 2\ee^{-\ii\omega})/(\ii\omega) + O(\omega^{-2})$ and first-order scaling $\asymp L^{8/3}/(\xi^4\Delta^2)$ (narrowing the first-order recovery window to $\xi^2 \ll L \ll \xi^{9/4}$), whereas for all fixed $M \ge 5$ the scaling saturates at $O_M(L^3/(\xi^4\Delta^3))$ and Theorem~\ref{thm:app_exact_minimum_jerk} singles out $M = 5$ as asymptotically optimal within $\mathcal{S}$ (tested numerically in Sec.~\ref{subapp:discrimination_numerics}).

\section{General Dispersion}
\label{app:general}

This section extends our scaling framework beyond the cubic Ising chain. Section~\ref{subapp:general_spectral} derives the return-loss scaling and coexistence window for general power-law dispersions and algebraic tails; Sec.~\ref{subapp:xy_crossover} applies the theorem to the critical anisotropic XY chain (where cubic dispersion cancels at $\gamma_* = \sqrt{3}/2$); and Sec.~\ref{subapp:extensions} delineates the scope and limitations of our proofs.

\subsection{General scaling law}
\label{subapp:general_spectral}

Consider a sequence of even rings ($L \to \infty$) evolving under a translation-invariant quadratic waiting Hamiltonian diagonalized by quasiparticle eigenmodes $\gamma_k$ ($k \in \NS$) with single-quasiparticle dispersion $E(k)$, and prepared in a translation-invariant pure independent-pair Gaussian state $\ket{\Psi_L} = \prod_{k>0}(u_{L,k} + v_{L,k}\gamma_k^\dagger\gamma_{-k}^\dagger)\ket{0_\gamma}$ with $|u_{L,k}|^2 + |v_{L,k}|^2 = 1$ and pair occupation $p_L(k) = |v_{L,k}|^2$. Because each $(k, -k)$ pair carries energy $E(k) + E(-k)$, the echo factor is $1 - 4p_L(k)[1 - p_L(k)]\sin^2(\varepsilon_k t)$, where the pair-averaged dispersion $\varepsilon_k \equiv [E(k) + E(-k)]/2$ ($k > 0$) has low-momentum group velocity $v_g > 0$ and leading power-law nonlinearity ($r > 1, a_r \ne 0$),
\begin{equation}
    \varepsilon_k = v_g k + a_r k^r + o(k^r) \quad (k \to 0^+), \qquad
    |\varepsilon_k - v_g k| \le C k^r \quad (0 < k < \pi).
    \label{eq:app_general_disp}
\end{equation}
At $T = L/v_g$, setting the nonlinear phase error $\propto L k^r$ to unity selects the dephasing momentum $k_c = [v_g/(|a_r|L)]^{1/r} \propto L^{-1/r}$. Assume a full-zone envelope together with uniform moving-band matching on every fixed compact interval $[y_{\min}, y_{\max}] \subset (0, \infty)$,
\begin{equation}
    p_L(k_\mu) \le C\min\bigl\{1,\, A_L k_\mu^{-\beta}\bigr\} \quad (0 < k_\mu < \pi), \qquad
    \sup_{y_{\min} \le k_\mu/k_c \le y_{\max}} \left|\frac{p_L(k_\mu)}{A_L k_\mu^{-\beta}} - 1\right| \longrightarrow 0,
    \label{eq:app_general_tail_hyp}
\end{equation}
with $k_c \to 0$ and $\bar{p}_L \equiv A_L k_c^{-\beta} \to 0$. Multiplying the mode count $\propto L k_c$ by the tail weight $\bar{p}_L = A_L k_c^{-\beta}$ directly anticipates $\Lambda(T) \propto A_L L^{1+(\beta-1)/r}$. The exponent window $1 < \beta < 2r + 1$ selects the regime dominated by the intermediate scale $k_c$; for $\beta \le 1$, higher momenta cannot generally be neglected under the present tail estimates ($y^{-\beta}$ non-integrable at infinity), whereas for $\beta \ge 2r + 1$, low momenta can regain dominance ($y^{2r-\beta}$ non-integrable at zero).

\begin{theorem}[Return-loss scaling theorem]
\label{thm:app_general_spectral}
Under Eqs.~\eqref{eq:app_general_disp} and~\eqref{eq:app_general_tail_hyp}, if $1 < \beta < 2r + 1$, let $\alpha \equiv (\beta - 1)/r \in (0, 2)$. Then at $t = NT = NL/v_g$ (fixed integer $N \ge 1$),
\begin{equation}
    \Lambda(NT) \sim N^\alpha C_{r,\beta} A_L \left(\frac{|a_r|}{v_g}\right)^\alpha L^{1+\alpha}, \qquad
    C_{r,\beta} = \frac{2}{\pi}\int_0^\infty y^{-\beta}\sin^2(y^r)\,\dd y
    = \frac{2^{\alpha-1}}{r\Gamma(1 + \alpha)\sin(\pi\alpha/2)}.
    \label{eq:app_general_Lambda_proof}
\end{equation}
Furthermore, if $A_L = A_0\xi^{-\beta}$ ($A_0 > 0$ fixed), then for every $1 < \beta < 2r + 1$ and any connected interval $A$ of length $\ell = \lfloor u\xi \rfloor \le L$,
\begin{equation}
    D_A(NT) \le C\sqrt{u}\left(\frac{N|a_r|L}{v_g\xi^r}\right)^{\alpha/2},
    \label{eq:app_general_regional}
\end{equation}
so complete mesoscopic revival and global orthogonality coexist across $\xi^{\beta r/(r+\beta-1)} \ll L \ll \xi^r$ (where $\ell \ll L$ holds automatically since $\beta r/(r+\beta-1) > 1$).
\end{theorem}

\begin{proof}
At $t = NT$, set $k_{c,N} = N^{-1/r} k_c$ and $y_\mu = k_\mu / k_{c,N}$ [$\delta y = 2\pi/(L k_{c,N}) \to 0$]. Equations~\eqref{eq:app_general_disp} and~\eqref{eq:app_general_tail_hyp} give $x_\mu(NT)/\bar{p}_L \le C_N\min(y_\mu^{2r-\beta}, y_\mu^{-\beta})$ and $\max_\mu x_\mu(NT) \le C_N(\bar{p}_L + \bar{p}_L^{2r/\beta}) \to 0$. On the half-shifted $\NS$ grid $y_\mu = (\mu + 1/2)\delta y$, monotonicity bounds both tails uniformly even when $2r < \beta < 2r + 1$, giving $\delta y\sum_{0<y_\mu<a} y_\mu^{2r-\beta} \le C a^{2r-\beta+1}$ and $\delta y\sum_{y_\mu>b} y_\mu^{-\beta} \le C b^{1-\beta}$. Dominated midpoint convergence therefore yields $\Lambda(NT) \sim (2 L A_L k_{c,N}^{1-\beta}/\pi) I_{r,\beta}$, where $I_{r,\beta} = r^{-1}\int_0^\infty u^{-1-\alpha}\sin^2 u\,\dd u$. Writing $\sin^2 u = [1 - \cos(2u)]/2$ and $u^{-1-\alpha} = \Gamma^{-1}(1+\alpha)\int_0^\infty \zeta^\alpha\ee^{-\zeta u}\,\dd\zeta$, Tonelli's theorem and the substitution $\zeta = 2\sqrt{t}$ give
\begin{equation}
    I_{r,\beta} = \frac{2}{r\Gamma(1+\alpha)}\int_0^\infty \frac{\zeta^{\alpha-1}}{\zeta^2 + 4}\,\dd\zeta
    = \frac{2^{\alpha-2}}{r\Gamma(1+\alpha)}\int_0^\infty \frac{t^{\alpha/2 - 1}}{t + 1}\,\dd t
    = \frac{\pi 2^{\alpha-2}}{r\Gamma(1+\alpha)\sin(\pi\alpha/2)},
    \label{eq:app_tonelli_Irbeta}
\end{equation}
proving Eq.~\eqref{eq:app_general_Lambda_proof}. For regional revival, every independent-pair pure Gaussian state satisfies $\varepsilon_K^2 = 4\max_\mu x_\mu(NT) \to 0$; substituting Eq.~\eqref{eq:app_general_Lambda_proof} into the Gaussian regional bound~\eqref{eq:app_three_bounds_summary} gives $D_A^2(NT) \le [2 + o(1)]\ell\Lambda(NT)/L \lesssim u(N|a_r|L/(v_g\xi^r))^\alpha$ (using $r\alpha = \beta - 1$), proving Eq.~\eqref{eq:app_general_regional} across $1 < \beta < 2r + 1$. The global loss diverges when $L \gg \xi^{\beta r/(r+\beta-1)}$, while the upper bound~\eqref{eq:app_general_regional} guarantees regional revival $D_A(NT) \to 0$ whenever $L \ll \xi^r$, establishing the coexistence window. Note that extending regional revival down to $1 < \beta \le 2$ is made possible precisely because Eq.~\eqref{eq:app_three_bounds_summary} controls $D_A$ by the squared norm of the Gaussian generator rather than by the $L^1$ coherence sum.
\end{proof}

Analogously to Eq.~\eqref{eq:app_core_lower_bound}, within $\xi \ll L \ll \xi^r$ (so that the subband phase residual obeys $|\delta_{q/\xi}| \asymp L/\xi^r \to 0$ and $\sin^2\delta_k \sim \delta_k^2$), any independent-pair preparation whose excitation weights $p_L(k)[1 - p_L(k)]$ remain uniformly bounded away from zero on a fixed KZ subband $k\xi \in [a, b] \subset (0, \infty)$ incurs cumulative core loss $\Lambda_{\mathrm{core}} \asymp (L/\xi)(L/\xi^r)^2 = L^3/\xi^{2r+1}$. Full global return at $T$ consequently requires $L \ll \xi^{(2r+1)/3}$ (reducing to $L \ll \xi^{7/3}$ at $r = 3$). Finally, for the Ising chain, integrating $p_{\mathrm{I},k} \sim (64\xi^4 k^4)^{-1}$ and $2\varepsilon_k \sim 4k$ above any cutoff with $\xi^{-1} \ll k_{\mathrm{cut}} \ll 1$ and $L k_{\mathrm{cut}} \to \infty$ gives
\begin{equation}
    N_{>k_{\mathrm{cut}}} \sim \frac{L}{384\pi\xi^4 k_{\mathrm{cut}}^3}, \qquad
    E_{>k_{\mathrm{cut}}} \sim \frac{L}{64\pi\xi^4 k_{\mathrm{cut}}^2}.
    \label{eq:app_tail_N_E}
\end{equation}
For $\xi \ll L \ll \xi^3$, taking $k_{\mathrm{cut}} = k_c$ confirms that modes above $k_c$ carry vanishing fractions $O(L/\xi^3)$ of excited pairs ($N_{\mathrm{all}} \asymp L/\xi$) and $O((L/\xi^3)^{2/3})$ of excess energy ($E_{\mathrm{all}} \asymp L/\xi^2$).

\subsection{Critical XY chain}
\label{subapp:xy_crossover}

Consider the anisotropic XY ring~\cite{LiebSchultzMattis1961,Happola2012,NajafiRajabpour2017}
\begin{equation}
    H_\gamma(g) = -\sum_{j=1}^L \left[\frac{1+\gamma}{2} X_j X_{j+1} + \frac{1-\gamma}{2} Y_j Y_{j+1} + g Z_j\right], \qquad \gamma > 0,
    \label{eq:app_xy_ham}
\end{equation}
ramped linearly from $g_i = 1 + m_i > 1$ to $g = 1$ with slope magnitude $m_i/\tau = \xi^{-2}$. Replacing $h_k = \sin k$ by $h_{\gamma,k} = \gamma\sin k$ yields critical low-momentum gap $\varepsilon_\gamma(k) \sim 2\gamma k$ and stopping amplitude $B_1(0^-) \sim -\ii\gamma k/[\xi^2(2\gamma k)^3] = -\ii/(8\gamma^2\xi^2 k^2)$. Defining the rescaled KZ length $\xi_\gamma \equiv \gamma\sqrt{\tau/m_i}$ in Secs.~\ref{subapp:gronwall} and~\ref{subapp:moving_band} therefore gives both the full-zone envelope $p_{\gamma,k} \le C_\gamma\min\{1, (\xi_\gamma k)^{-4}\}$ ($0 < k < \pi$) and the uniform post-core tail $p_{\gamma,k} \sim (64\xi_\gamma^4 k^4)^{-1}$ across $\xi_\gamma^{-1} \ll k \ll 1$. At $g = 1$, expanding $\varepsilon_\gamma(k) = 2\sqrt{(1-\cos k)^2 + \gamma^2\sin^2 k}$ yields
\begin{equation}
    \varepsilon_\gamma(k) = 2\gamma k + \frac{3 - 4\gamma^2}{12\gamma}k^3 + a_5(\gamma)k^5 + O_\gamma(k^7),
    \label{eq:app_xy_disp}
\end{equation}
with low-momentum group velocity $v_\gamma = 2\gamma$ (distinct from the maximum Brillouin-zone velocity when $\gamma < \gamma_*$) and $T_\gamma = L/(2\gamma)$. For fixed $\gamma \ne \gamma_* \equiv \sqrt{3}/2$, $r = 3$ ($\alpha = 1$), whereas at $\gamma_* = \sqrt{3}/2$ the cubic term cancels identically, leaving $a_5(\gamma_*) = -\sqrt{3}/180$ ($r = 5, \alpha = 3/5$)~\cite{Yoshinaga2021}. Substituting $A_0 = 1/64$, $\beta = 4$, and $|a_r|/v_\gamma$ into Theorem~\ref{thm:app_general_spectral} (with $|a_5(\gamma_*)|/v_{\gamma_*} = 1/180$ and $5 \times 64 = 320$ at $\gamma_*$) yields (tested numerically in Sec.~\ref{subapp:xy_numerics})
\begin{align}
    \Lambda_\gamma\!\left(\frac{L}{2\gamma}\right) &\sim \frac{|3 - 4\gamma^2|}{4608\,\gamma^2}\frac{L^2}{\xi_\gamma^4}
    \qquad (\xi_\gamma^2 \ll L \ll \xi_\gamma^3, \; \text{fixed }\gamma \ne \gamma_*), \label{eq:app_xy_cubic} \\
    \Lambda_{\gamma_*}\!\left(\frac{L}{\sqrt{3}}\right) &\sim \frac{2^{-2/5}}{320\,\Gamma(8/5)\sin(3\pi/10)\,180^{3/5}}\frac{L^{8/5}}{\xi_{\gamma_*}^4}
    \qquad (\xi_{\gamma_*}^{5/2} \ll L \ll \xi_{\gamma_*}^5, \; \gamma = \gamma_*). \label{eq:app_xy_quintic}
\end{align}
Near $\gamma_*$, the cubic coefficient expands as $a_3(\gamma) = -\frac{2}{3}(\gamma - \gamma_*) + O((\gamma - \gamma_*)^2)$; on the quintic dephasing band $k_c \asymp L^{-1/5}$, the residual cubic phase is $L|a_3(\gamma)|k_c^3 \asymp |\gamma - \gamma_*|L^{2/5}$, so observing pure quintic scaling requires $|\gamma - \gamma_*|L^{2/5} \ll 1$.

\subsection{Scope and limitations}
\label{subapp:extensions}

Three boundaries delimit our analytical theorems.
\begin{enumerate}
    \item \emph{Finite-width attenuation.} When $\ell$ is comparable to $w$, the pair count $n_\ell(r)$ in Eq.~\eqref{eq:app_triangular_deficit} attenuates $Q_A$ below $(\ell/L)Q$ as a function of $\eta_{\mathrm{loc}} \equiv w/\ell$. Along our scaling sequences $\eta_{\mathrm{loc}}\chi = w/b_L \to 0$, so a two-parameter crossover curve requires a distinct scaling limit.
    \item \emph{Single-time connected intervals versus multitime or disjoint probes.} Equation~\eqref{eq:app_all_time_proof} controls single-copy, single-time measurements on one connected interval $A$, and hence any fixed number of independent copies, without providing a uniform bound for arbitrarily growing copy numbers. It does not constrain sequential invasive multitime interventions on the same copy~\cite{Pollock2018}, nor disjoint intervals $A_1 \cup A_2$, where Majorana bilinears across the gap carry the intervening JW parity string $\prod_{r\in\mathrm{int}} Z_r$.
    \item \emph{Thermal initial states, noise, and weak interactions.} Replacing the pure initial ground state at $g_i = 1 + m_i > 1$ by a thermal state at inverse temperature $\beta_{\mathrm{th}}$ keeps the initial state close to the ground state in trace distance whenever $L\,{\rm exp}(-\beta_{\mathrm{th}}\Delta_i) \to 0$; in the full spin Hilbert space the lowest excitation lies in the odd-parity sector with thermodynamic single-quasiparticle gap $\Delta_i = 2m_i$ (shifted on a finite ring only by the exponentially small difference between the Ramond and Neveu--Schwarz vacuum energies), whereas within the conserved even-parity $\NS$ sector the lowest pair excitation energy is $4\sqrt{m_i^2 + 4(1 + m_i)\sin^2[\pi/(2L)]} = 4m_i + O(L^{-2})$, so this condition controls both the full-space Gibbs state and its even-parity projection. During waiting time $T = O(L)$, adding a local integrability-breaking perturbation $H' = H(1) + g_{\mathrm{int}} V$ with $\|V\|_{\opnorm} = O(L)$ obeys $\|U'(T) - U(T)\|_{\opnorm} \le |g_{\mathrm{int}}| T \|V\|_{\opnorm} = O(|g_{\mathrm{int}}| L^2)$; similarly, for local Markovian noise $\mathcal{L}_{\mathrm{noise}} = \gamma_{\mathrm{dec}}\sum_{j=1}^L \mathcal{D}_j$ with uniformly bounded local dissipator norms, a channel Duhamel estimate bounds the trace-distance shift by $O(\gamma_{\mathrm{dec}} L T) = O(\gamma_{\mathrm{dec}} L^2)$. Thus $\gamma_{\mathrm{dec}} L^2 \ll 1$ and $|g_{\mathrm{int}}| L^2 \ll 1$ are conservative perturbative continuity conditions ensuring closeness in trace distance to the ideal returning state at $t = T$ (controlling the absolute error in $D_A(T)$ and, with squared Uhlmann fidelity used for mixed states, in the return fidelity), rather than nonperturbative interacting revival theorems; when $F(T) \to 0$, these trace-distance bounds do not by themselves preserve the leading asymptotics of the logarithmic return loss $\Lambda(T) = -\ln F(T)$.
\end{enumerate}

\section{Numerical Methods and Benchmarks}
\label{app:numerics}

\subsection{Mode propagation and main-text benchmarks}
\label{subapp:cf4_benchmarks}

All full-grid simulations are performed in IEEE-754 double precision retaining all $L/2$ positive $\NS$ modes, the exact gapped initial ground state, and exact lattice dispersion. Across each step $[t, t + h_{\mathrm{step}}]$, we propagate $\ii\partial_t\ket{\psi_k(t)} = H_k(t)\ket{\psi_k(t)}$ via the fourth-order commutator-free Magnus integrator (CF4)~\cite{BlanesMoan2006} with nodes $c_\pm = \frac{1}{2} \pm \frac{\sqrt{3}}{6}$ and weights $a_{\mathrm{CF}} = \frac{3 - 2\sqrt{3}}{12}$, $b_{\mathrm{CF}} = \frac{3 + 2\sqrt{3}}{12}$,
\begin{equation}
    U_{h_{\mathrm{step}}}(t) = \exp\bigl[-\ii h_{\mathrm{step}}(a_{\mathrm{CF}} H_- + b_{\mathrm{CF}} H_+)\bigr]
    \exp\bigl[-\ii h_{\mathrm{step}}(b_{\mathrm{CF}} H_- + a_{\mathrm{CF}} H_+)\bigr], \qquad
    H_\pm = H_k(t + c_\pm h_{\mathrm{step}}),
    \label{eq:app_cf4_step}
\end{equation}
where the rightmost exponential acts first, evaluating each $2 \times 2$ Pauli exponential in closed form without per-step renormalization (mode-norm drift stays below $3\times 10^{-9}$ before final normalization). For piecewise schedules, the time grid splits at $t = -\Delta$ so no step crosses the join, and $P_M(v)$ is evaluated via Eq.~\eqref{eq:app_PM_def}. Throughout, analytical inequalities are evaluated on these numerically propagated states; step-refinement diagnostics and adaptive-solver comparisons verify numerical convergence rather than providing interval-arithmetic proofs.

At $\xi = 16, L = 2^{10}, m_i = 1$, step sizes $h_{\mathrm{step}} \in \{0.25, 0.125, 0.0625\}$ yield $\Lambda_{\mathrm{I}}(T) = 0.003453250028$, $0.003453154726$, and $0.003453149053$ (successive difference ratio $16.80$, consistent with fourth-order convergence). Cross-checking $12$ modes against SciPy's adaptive \texttt{DOP853} solver (rtol $2\times 10^{-11}$, atol $2\times 10^{-13}$) gives maximum occupation difference $2.12\times 10^{-10}$ for Protocol~I at $h_{\mathrm{step}} = 0.125$ and at most $3.17\times 10^{-10}$ across six test cases covering Protocols~II and~III, XY anisotropies $\gamma = 0.8, \sqrt{3}/2$, and $m_i = 0.25$. Table~\ref{tab:app_convergence} summarizes full-grid losses, scaling ratios, and step-refinement diagnostics.

\begin{table}[tb]
\caption{Full-grid finite-ring results and CF4 step-refinement diagnostics ($h_{\mathrm{step}} = 0.125$ versus $0.25$) at $g_i = 2$ ($m_i = 1$). The top panel gives Protocol~I with $L$ taken as the nearest even integer to $\xi^{5/2}$ ($1024 = 2^{10}$, $32\,768 = 2^{15}$; $L/\xi^2$ spans $2.84$ to $8.00$), reporting $R_{\mathrm{I}} \equiv 4608\,\xi^4\Lambda_{\mathrm{I}}(T)/L^2$. The bottom panel compares Protocols~I and~II ($M = 5$) with $L$ taken as the nearest even integer to $\xi^{11/5}$ ($2048 = 2^{11}$) and $\Delta = \xi^{9/10}$ ($L/\xi^2 \in [1.74, 2.30]$, $\Delta/\xi \in [0.660, 0.758]$, $w/\Delta \in [0.173, 0.218]$), reporting $\Lambda_{\mathrm{I}}(T)$, $\Lambda_{\mathrm{II}}(T)$, $|\Delta_{\mathrm{step}}\Lambda_{\mathrm{II}}|$, and the numerically evaluated covariance upper bound on $D(\rho_A^{\mathrm{I}}(0), \rho_A^{\mathrm{II}}(0))$ at $\ell = \xi$.}
\label{tab:app_convergence}
\begin{ruledtabular}
\begin{tabular}{rrrrrr}
$\xi$ & $L$ & $L/\xi^3$ & $\Lambda_{\mathrm{I}}(T)$ & $R_{\mathrm{I}}$ & $|\Delta_{\mathrm{step}}\Lambda_{\mathrm{I}}|$ \\
\colrule
8  & 182      & $0.355$ & $1.714905\times 10^{-3}$ & $0.977169$ & $2.66\times 10^{-7}$ \\
12 & 498      & $0.288$ & $2.536455\times 10^{-3}$ & $0.977250$ & $1.10\times 10^{-7}$ \\
16 & 1024     & $0.250$ & $3.453155\times 10^{-3}$ & $0.994509$ & $9.53\times 10^{-8}$ \\
24 & 2822     & $0.204$ & $5.206800\times 10^{-3}$ & $0.999573$ & $5.53\times 10^{-8}$ \\
32 & 5792     & $0.177$ & $6.948040\times 10^{-3}$ & $1.000731$ & $3.57\times 10^{-8}$ \\
48 & 15\,962  & $0.144$ & $1.043224\times 10^{-2}$ & $1.001568$ & $1.95\times 10^{-8}$ \\
64 & 32\,768  & $0.125$ & $1.391358\times 10^{-2}$ & $1.001778$ & $1.27\times 10^{-8}$ \\
\end{tabular}
\end{ruledtabular}
\vspace{4pt}
\begin{ruledtabular}
\begin{tabular}{rrrrrrrr}
$\xi$ & $L$ & $L/\xi^3$ & $\Delta$ & $\Lambda_{\mathrm{I}}(T)$ & $\Lambda_{\mathrm{II}}(T)$ & $|\Delta_{\mathrm{step}}\Lambda_{\mathrm{II}}|$ & Reg. bound \\
\colrule
16 & 446  & $0.109$  & 12.1257 & $6.64997\times 10^{-4}$ & $9.92192\times 10^{-5}$ & $9.37\times 10^{-9}$  & $0.05250$ \\
24 & 1088 & $0.0787$ & 17.4659 & $7.69843\times 10^{-4}$ & $9.82800\times 10^{-5}$ & $4.91\times 10^{-9}$  & $0.05150$ \\
32 & 2048 & $0.0625$ & 22.6274 & $8.64789\times 10^{-4}$ & $9.65184\times 10^{-5}$ & $2.81\times 10^{-9}$  & $0.05067$ \\
48 & 4998 & $0.0452$ & 32.5925 & $1.01853\times 10^{-3}$ & $9.43632\times 10^{-5}$ & $1.39\times 10^{-9}$  & $0.04942$ \\
64 & 9410 & $0.0359$ & 42.2243 & $1.14395\times 10^{-3}$ & $9.25440\times 10^{-5}$ & $8.19\times 10^{-10}$ & $0.04848$ \\
\end{tabular}
\end{ruledtabular}
\end{table}

At waiting times $T + \delta t$, the commensurate linear phase $Lk_\mu = (2\mu+1)\pi$ is removed analytically and $\Lambda$ is summed via \texttt{log1p}$(-x_k)$. Real-space covariance kernels $K(r)$ are obtained from $\widehat{K}(k) = \mathcal{L}_k(\delta C_k)$ on the full Brillouin-zone $\NS$ grid $k_m = -\pi + \pi/L + 2\pi m/L$ ($m = 0, \dots, L - 1$) via one antiperiodic inverse FFT,
\begin{equation}
    K(r) = \ee^{\ii(-\pi + \pi/L)r}\frac{1}{L}\sum_{m=0}^{L-1}\ee^{2\pi\ii m r/L}\widehat{K}(k_m), \qquad
    Q(r) = \|K(r)\|_{\Frob}^2.
    \label{eq:app_ifft_kernel}
\end{equation}

Key finite-ring benchmarks supporting Figs.~1(a, b) and~2 of the main text ($g_i = 2, m_i = 1, h_{\mathrm{step}} = 0.125$ unless noted) are summarized below.
\begin{enumerate}
    \item \emph{Initial-field independence and time shifts [Fig.~1(a)].} At $\xi = 64, L = 2^{15}$, $R_{\mathrm{I}} - 1$ equals $1.78\times 10^{-3}$ ($m_i = 1$), $7.82\times 10^{-3}$ ($m_i = 0.25$), and $1.74\times 10^{-3}$ ($m_i = 4$), while scanning $\delta t \in [-\xi, \xi]$ lowers $\Lambda_{\mathrm{I}}(T) = 1.39\times 10^{-2}$ by only $11.6\%$ at $\delta t_{\mathrm{opt}} = 0.391$.
    \item \emph{Mesoscopic cycle and parity bound [Fig.~1(b)].} At $L = 2^{10}, \ell = \xi = 16$, let $\widetilde{D}_{\mathrm{eq}}(t) \equiv D(\rho_A^{\mathrm{I}}(t), \sigma_{\mathrm{I},\NS,16})$ denote the distance to the unprojected Gaussian GGE. Figure~1(b) plots $U_{\mathrm{rev}}(t) = \|\Gamma_A(t) - \Gamma_A(0)\|_1/4$, $U_{\mathrm{eq}}(t) = \|\Gamma_A(t) - \Gamma_{\NS,A}\|_1/4$, and the wave-packet occupation shift $\widetilde{\delta N}_{16}(t)$. At $t = 0, T/4, T/2, T$, $\widetilde{\delta N}_{16}(t)$ equals $-0.07880$, $-6.39\times 10^{-6}$, $+0.08071$, and $-0.08232$, giving numerically evaluated bounds $7.88\times 10^{-2} \le \widetilde{D}_{\mathrm{eq}}(0) \le 9.88\times 10^{-2}$, $\widetilde{D}_{\mathrm{eq}}(T/4) \le 3.45\times 10^{-5}$, $0.159 \le D_{\mathrm{rev}}(T/2) \le 0.194$, and $3.51\times 10^{-3} \le D_{\mathrm{rev}}(T) \le 1.51\times 10^{-2}$. For nonzero $s = \langle\Pi\rangle_\sigma$, the normalized signed Gaussian operator $\Pi\sigma / s$ has exact Majorana covariance $-\Gamma_\sigma^{-1}$; denoting the canonical eigenvalue moduli of its regional submatrix $(-\Gamma_\sigma^{-1})_A$ by $|\nu_j|$ ($j = 1, \dots, \ell$), one has $\|Y_A\|_1 = |s|\prod_{j=1}^\ell \max(1, |\nu_j|)$ and $\kappa_\ell \le (\|Y_A\|_1 + |s|)/(2|1 + s|)$. On this ring ($h_{\mathrm{step}} = 1/8, 1/16$), $\langle\Pi\rangle_\sigma = \prod_{k>0}(1 - 2p_{\mathrm{I},k})^2 \simeq 2.60436\times 10^{-6}$ and $\|Y_A\|_1 \simeq 2.60448\times 10^{-6}$, giving $\kappa_{16}^{\mathrm{I}} < 2.605\times 10^{-6}$; hence $D_{\mathrm{eq}}(t) \le U_{\mathrm{eq}}(t) + \kappa_{16}^{\mathrm{I}}$ holds up to this $2.6\times 10^{-6}$ parity correction, yielding $D_{\mathrm{eq}}(T/4) < 3.72\times 10^{-5}$ for the parity-projected GGE. Because $\Im C_*(q) \ne 0$ introduces odd-in-$\tilde{t}$ asymmetry around $0, T/2, T$, pulse extrema slightly precede $T/2$ and $T$ ($U_{\mathrm{rev}} \simeq 0.216, U_{\mathrm{eq}} \simeq 0.124, \widetilde{\delta N}_{16} \simeq +0.119$ near $t/T \simeq 0.49$; $\widetilde{\delta N}_{16} \simeq -0.119$ near $t/T \simeq 0.99$). On the large ring $L = 655\,360, \xi = 64$ ($L/\xi^3 = 2.5$), $\Lambda_{\mathrm{I}}(T) = 5.76$ ($F_{\mathrm{I}}(T) = 3.14\times 10^{-3}$) while $1.83\times 10^{-4} \le D_{\mathrm{rev}}(T) \le 0.0181$ for $\ell = 64$.
    \item \emph{Terminal control and core occupations [Fig.~2(c, d)].} Along Table~\ref{tab:app_convergence} (bottom), the effective logarithmic slopes between $\xi = 16$ and $64$ are $0.391$ for $\Lambda_{\mathrm{I}}$ (asymptotic $0.4$) and $-0.050$ for $\Lambda_{\mathrm{II}}$ (asymptotic $-0.1$), while $\Lambda_{\mathrm{II}}/[L^3/(6144\xi^4\Delta^3)]$ rises from $0.803$ to $0.862$ and $F_{\mathrm{I}} = 0.998857, F_{\mathrm{II}} = 0.999907$ at $\xi = 64$. At $\xi = 16, L = 2^{11}, \Delta = 12$ [Fig.~2(d)], $\Lambda_{\mathrm{I}} = 1.39\times 10^{-2}$ and $\Lambda_{\mathrm{II}} = 8.48\times 10^{-3}$, while Protocol~III [$m_{\mathrm{III}}(t) = m_i P_5(-t/\tau), h_{\mathrm{step}} = 1/16$] gives $\Lambda_{\mathrm{III}} = 9.97\times 10^{-6}$ but shifts core occupations ($k\xi \le 2$) by up to $0.181$ versus $0.0281$ for Protocol~II.
    \item \emph{Independent algebraic and quadrature checks.} (a) Full $2^6 \times 2^6$ spin-space \texttt{DOP853} evolution at $L = 6, \xi = 2$ matched $\NS$ covariance reconstruction to $2.24\times 10^{-11}$ and $F_{\mathrm{I}}(3)$ to $3.27\times 10^{-12}$; (b) $144$ intervals of $36$ random equal-parity pure Gaussian pairs in $3, 4, 5$-mode Fock spaces satisfied Eqs.~\eqref{eq:app_youla_identities}, \eqref{eq:app_wick_variance}, and~\eqref{eq:app_regional_certs} to $1.56\times 10^{-15}$, and $216$ multi-copy diagonalizations obeyed Eq.~\eqref{eq:app_multicopy_brackets}; (c) partitioned quadrature of $I_{r,\beta}$ [Eq.~\eqref{eq:app_tonelli_Irbeta}] agreed with Eq.~\eqref{eq:app_general_Lambda_proof} to $2.69\times 10^{-12}$ for $(3, 4)$ and $3.23\times 10^{-11}$ for $(5, 4)$.
\end{enumerate}

\subsection{Localization, discrimination, higher-order smoothing, and readout}
\label{subapp:discrimination_numerics}

\begin{figure}[htb]
\centering
\includegraphics[width=0.72\linewidth]{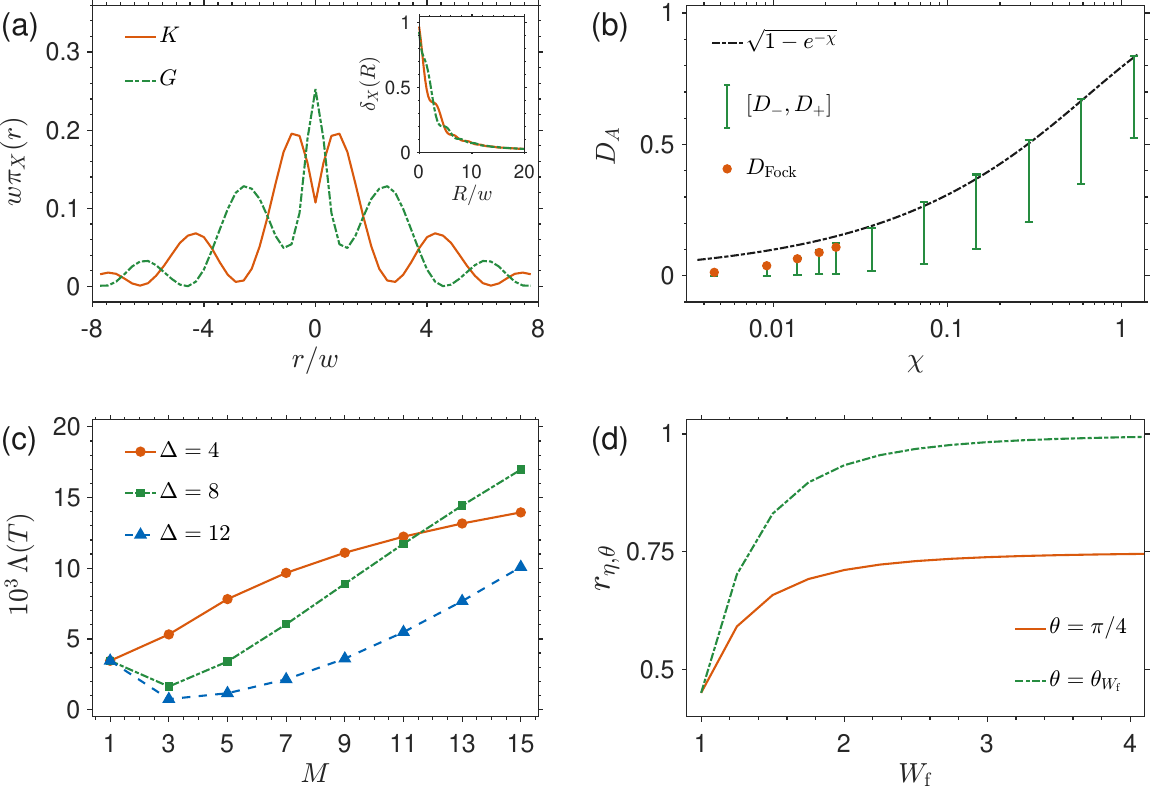}
\caption{Localization, out-of-regime finite-ring benchmark, higher-order smoothing, and readout efficiency.
(a) Rescaled displacement densities $w\pi_X(r)$ versus $r/w$ and integrated torus tails $\delta_X(R)$ versus $R/w$ (inset) for $K$ and $G$ on $(L, \xi) = (2^{10}, 16)$, with $w = (L/24)^{1/3}$.
(b) Out-of-regime finite-ring benchmark at $L = 2^{10}$, $\xi = 3$ ($L/\xi^3 \approx 37.9$), showing numerically evaluated covariance bounds $[D_-, D_+]$ (bars, $\ell \le L/2$), direct Fock-space distances $D_{\mathrm{Fock}}$ (circles, $\ell = 2, 4, 6, 8, 10$), and the asymptotic curve $\sqrt{1 - \ee^{-\chi}}$ (dash-dotted).
(c) Finite-ring loss versus odd Hermite degree $M$ for $\Delta = 4, 8, 12$ at $L = 2^{10}$ and $\xi = 16$ ($M = 1$ is linear); at finite $\Delta/w$, the $C^1$-matched cubic profile ($M = 3$, outside the $C^2$-matched class $\mathcal{S}$ of Theorem~\ref{thm:app_exact_minimum_jerk}) can outperform $P_5$, whereas $M = 5$ remains lowest among $M \ge 5$.
(d) Theoretical moving-band readout fraction $r_{\eta,\theta}$ versus filter half-width $W_{\mathrm{f}} \in [1, 4]$ for fixed $\theta = \pi/4$ (solid) and $\theta = \theta_{W_{\mathrm{f}}} \equiv [1 - 1/(2W_{\mathrm{f}})]\pi/2$ (dash-dotted).}
\label{fig:sm_localization_exponents}
\end{figure}

Figure~\ref{fig:sm_localization_exponents} summarizes our spatial-localization, out-of-regime discrimination, higher-order Hermite smoothing, and moving-band readout benchmarks in sequence.

\paragraph{Localization of the covariance difference and rotation generator [Fig.~\ref{fig:sm_localization_exponents}(a)].}
From Eq.~\eqref{eq:app_ifft_kernel} and the $2 \times 2$ block logarithm $\widehat{G}(k) = \frac{1}{2}\ln[-\widehat{\Gamma}_1(k)\widehat{\Gamma}_0(k)]$, we compute $\pi_X(r) \equiv \|X(r)\|_{\Frob}^2 / \sum_{s\in\mathcal{R}_L}\|X(s)\|_{\Frob}^2$ and $\delta_X(R) \equiv \sum_{|r|>R}\pi_X(r)$ for $X \in \{K, G\}$. Figure~\ref{fig:sm_localization_exponents}(a) shows $(L, \xi) = (2^{10}, 16)$, where approximately $90\%$ of the squared-norm weight lies within eight characteristic widths $w$, as $\delta_X(R)$ (inset) drops below $0.1$ near $R/w \approx 8$. Defining $R_{90,X}$ as the smallest integer with $\delta_X(R_{90,X}) \le 0.1$, the three rings $(2^{10}, 16)$, $(5792, 32)$, and $(2^{15}, 64)$ yield $R_{90,K}/w = (7.73, 7.87, 7.84)$ and $R_{90,G}/w = (8.01, 8.35, 8.38)$, supporting localization of both kernels on the predicted scale $w$.

\paragraph{Regional discrimination exponents [Fig.~1(d) of the main text].}
From the Hermitian one-particle Majorana covariance matrices $\Xi_1 = \ii\Gamma_{1,A}$ and $\Xi_0 = \ii\Gamma_{0,A}$, define one-particle operators $P_j^\pm = (I \pm \Xi_j)/2$ ($j \in \{0, 1\}$). For full-rank Gaussian states with one-particle modular generators $H_j = \ln[P_j^+(P_j^-)^{-1}]$, the fermionic Gaussian trace-product identity gives $\mathcal{Q}_s = \det[I + \ee^{sH_1}\ee^{(1-s)H_0}]^{1/2}/(\det[I + \ee^{H_1}]^{s/2}\det[I + \ee^{H_0}]^{(1-s)/2})$~\cite{Mosonyi2008}; substituting $P_j^- = (I + \ee^{H_j})^{-1}$ and $P_j^+ = P_j^-\ee^{H_j}$ (extending by continuity to pure modes) yields
\begin{equation}
    \mathcal{Q}_s \equiv \Tr(\rho_{1,A}^s \rho_{0,A}^{1-s})
    = \bigl|\det\bigl[(P_1^+)^s (P_0^+)^{1-s} + (P_1^-)^s (P_0^-)^{1-s}\bigr]\bigr|^{1/2},
    \label{eq:app_Qs_chernoff}
\end{equation}
giving $\mathcal{A} = \mathcal{Q}_{1/2}$ and $C_Q(A) = -\ln\inf_{0 < s < 1}\mathcal{Q}_s$ (bounded minimization to tolerance $2\times 10^{-8}$ in $s$, checked at endpoints $s = 0, 1$ with support projections $\rho^0 = \Pi_{\supp\rho}$). Near-pure eigenvalue pairs with $1 - |\lambda| \le 2\times 10^{-14}$ are snapped symmetrically to $\pm 1$ and eliminated by a Schur complement; varying this cutoff from $2\times 10^{-15}$ to $2\times 10^{-12}$ on $(2^{10}, 16)$ shifts $C_Q/\chi$ by at most $2.2\times 10^{-5}$ at $\ell = 2^7$ and $8\times 10^{-6}$ at $\ell = 2^8$ (though support sensitivity near $s \to 0, 1$ remains a numerical limitation at larger $\ell$). For the squared Uhlmann fidelity $F_U(\rho,\sigma) = [F_{\mathrm{SW}}(\rho,\sigma)]^2$~\cite{SwingleWang2019} (cf.~Ref.~\cite{Guo2026}), note that $I + \Xi_0^2 \ge I$, so whenever $\|\Xi_1 - \Xi_0\|_{\opnorm} \le \varepsilon_K < 1$, the matrix $I + \Xi_1\Xi_0 = (I + \Xi_0^2) + (\Xi_1 - \Xi_0)\Xi_0$ has smallest singular value at least $1 - \varepsilon_K > 0$ and is strictly nonsingular throughout our scaling regime. Setting $\Delta_{\Xi,j} = \sqrt{I - \Xi_j^2}$ and computing $T_{\mathrm{fid}} = \Delta_{\Xi,0}(I + \Xi_1\Xi_0)^{-1}\Delta_{\Xi,1}$ via direct LU linear solves (whose singular values $\sigma_j(T_{\mathrm{fid}})$ are the eigenvalues of $\sqrt{T_{\mathrm{fid}} T_{\mathrm{fid}}^\dagger}$) converts the fourth-root determinant formula of Ref.~\cite{SwingleWang2019} into
\begin{equation}
    \ln F_U = \frac{1}{2}\ln\!\left|\det\!\left(\frac{I + \Xi_1\Xi_0}{2}\right)\right| + \frac{1}{2}\sum_j \ln\bigl[1 + \sigma_j(T_{\mathrm{fid}})\bigr],
    \label{eq:app_swingle_fidelity}
\end{equation}
which obeys $F_U(\rho,\rho) = 1$, $F_U(\rho,\sigma) = F_U(\sigma,\rho)$, and reduces to $\Tr(\rho\sigma)$ when $\rho$ is pure ($\Delta_{\Xi,0} = 0$). On $(2^{10}, 16)$ at $\ell = 2, 4$, all three covariance-based scaled exponents ($-\ln\mathcal{A}/\chi$, $C_Q/\chi$, and $-\ln F_U/\chi$) agree with direct Fock-space matrix evaluations to better than $2\times 10^{-6}$.

Figure~1(d) of the main text plots $-\ln\mathcal{A}/\chi$, $C_Q/\chi$, and $-\ln F_U/\chi$ versus $\ell/w$ across the five finite rings $(2^{10}, 16)$, $(5792, 32)$, $(13\,778, 32)$, $(2^{15}, 64)$, and $(92\,682, 64)$ (all satisfying $L/\xi^2 \ge 4$ and $L/\xi^3 \le 0.421$, evaluating $\ell = 2^j \le L/4$ for $j = 1,\dots,9$; $44$ intervals total, of which $10$ satisfy $\ell/w \ge 20$ with $\chi \in [1.09\times 10^{-4},\, 1.47\times 10^{-3}]$). Across these $10$ resolved intervals plotted in Fig.~1(d), the observed minima and maxima are $(0.97570, 0.99420)$ for $-\ln\mathcal{A}/\chi$, $(0.98580, 1.00319)$ for $C_Q(A)/\chi$, and $(1.02013, 1.05782)$ for $-\ln F_U/\chi$. Including the out-of-window large-ring extension $(655\,360, 64)$ ($L/\xi^3 = 2.5$, $10$ additional intervals including $\ell = 2^{10}$ where $\chi = 0.009003, C_Q = 0.009091, F_U = 0.990545$) gives $54$ pairs in total ($11$ with $\ell/w \ge 20$, $\chi_{\max} \simeq 9.00\times 10^{-3}$), raising only the upper endpoint of $C_Q(A)/\chi$ to $1.00974$ while leaving the remaining extrema unchanged.

\paragraph{Out-of-regime finite-ring benchmark and direct Fock diagonalization [Fig.~\ref{fig:sm_localization_exponents}(b)].}
Because of the small prefactor $1/4608$, reaching $\chi \sim 1$ at fixed small $L/\xi^3$ requires very large rings (for example, at $L/\xi^3 = 0.1$, reaching $\Lambda \gtrsim 1$ already requires $\xi \gtrsim 680$ and $L \gtrsim 3\times 10^7$). Figure~\ref{fig:sm_localization_exponents}(b) therefore benchmarks our numerically evaluated covariance bounds against direct Fock-space diagonalization on a smaller ring outside the asymptotic coexistence window, $L = 2^{10}, \xi = 3$ ($L/\xi^3 \approx 37.9, w \approx 3.49 > \xi$). Combining Eq.~\eqref{eq:app_regional_certs} with Fuchs--van de Graaf and Eq.~\eqref{eq:app_swingle_fidelity} yields
\begin{equation}
    D_- = \max\!\left\{\frac{Q_A}{16 + Q_A},\, 1 - \sqrt{F_U}\right\}, \qquad
    D_+ = \min\!\left\{\sqrt{1 - F_U},\, \frac{1}{4}\|K_A\|_1,\, \sqrt{1 - F}\right\}.
    \label{eq:app_Dpm_bounds}
\end{equation}
At $\ell = 2, 4, 6, 8, 10$ ($\ell/w \le 2.86$), expressing each Gaussian reduced state in product form in its real-Schur canonical Majorana basis, $\rho = 2^{-\ell}\prod_{j=1}^\ell (1 + \ii\lambda_j \widetilde{a}_{2j-1}\widetilde{a}_{2j})$, and diagonalizing the $2^\ell$-dimensional matrices in both parity sectors yields $D_{\mathrm{Fock}} = \frac{1}{2}\|\rho_{1,A} - \rho_{0,A}\|_1$ (halving $h_{\mathrm{step}}$ from $0.125$ shifts all $15$ Fock distances across $\xi = 3, 4, 6$ by at most $2.07\times 10^{-7}$). The direct markers $D_{\mathrm{Fock}}$ lie strictly inside $[D_-, D_+]$ and below $\sqrt{1 - \ee^{-\chi}}$ (e.g., $D_{\mathrm{Fock}} = 0.03833$ versus $0.09553$ at $\ell = 4$), consistent with finite-width effects (while noting that this ring also lies outside the asymptotic coexistence regime); at larger $\ell \gg w$, $[D_-, D_+]$ brackets $\sqrt{1 - \ee^{-\chi}}$, reaching $[0.5258, 0.8350]$ versus $0.8311$ at $\ell = 2^9$ ($\chi = 1.1734$).

\paragraph{Higher-order Hermite smoothing [Fig.~\ref{fig:sm_localization_exponents}(c)].}
To illustrate the finite-ring trade-off between endpoint smoothness and peak interior ramp velocity (Sec.~\ref{subapp:hermite_family}), Fig.~\ref{fig:sm_localization_exponents}(c) scans odd Hermite degrees $M = 1, 3, \dots, 15$ at $L = 2^{10}, \xi = 16$ ($w \approx 3.49$) for $\Delta = 4, 8, 12$ ($\Delta/w \approx 1.15, 2.29, 3.43$; $M = 1$ is the linear ramp, $\Lambda_{\mathrm{I}} = 3.45\times 10^{-3}$). At $\Delta = 4$ (just above the response timescale $w = k_c^{-1}$ of the dephasing band), smoothing increases the return loss for all $M \ge 3$ ($\Lambda_{\mathrm{II}} = 7.82\times 10^{-3}$), consistent with the finite-$d$ enhancement regime of Eq.~\eqref{eq:app_delta_Ow} and Sec.~\ref{subapp:hermite_family}. At $\Delta = 8$ and $12$, smoothing reduces the loss at $M = 3, 5$ before peak ramp velocity degrades return at larger $M$; in particular, at $\Delta = 8$ the $C^1$-matched cubic profile gives $\Lambda_{P_3} \approx 1.63\times 10^{-3} < \Lambda_{\mathrm{II}} \approx 3.40\times 10^{-3}$. Because $P_3$ lies outside the $C^2$-matched admissible class $\mathcal{S}$ of Theorem~\ref{thm:app_exact_minimum_jerk}, this finite-size comparison does not contradict the asymptotic optimality of $P_5$ within $\mathcal{S}$ (where $M = 5$ remains lowest among the tested $M \ge 5$).

\paragraph{Theoretical readout efficiency [Fig.~\ref{fig:sm_localization_exponents}(d)].}
To illustrate how the theoretical readout fraction $r_{\eta,\theta}$ [Eq.~\eqref{eq:app_readout_fraction}] approaches unity as the passband widens and $\theta \to \pi/2$, we evaluate it with the $C^\infty$ flat-top filter
\begin{equation}
    \eta(y) = S_{\mathrm{sw}}\bigl(2W_{\mathrm{f}}|y| - 1\bigr) S_{\mathrm{sw}}\bigl(2 - |y|/W_{\mathrm{f}}\bigr), \qquad
    S_{\mathrm{sw}}(u) = \frac{s_{\mathrm{sw}}(u)}{s_{\mathrm{sw}}(u) + s_{\mathrm{sw}}(1 - u)}, \qquad
    s_{\mathrm{sw}}(u) = \begin{cases} \ee^{-1/u}, & u > 0, \\ 0, & u \le 0, \end{cases}
    \label{eq:app_filter_switch}
\end{equation}
supported on $1/(2W_{\mathrm{f}}) \le |y| \le 2W_{\mathrm{f}}$ and equal to $1$ on $1/W_{\mathrm{f}} \le |y| \le W_{\mathrm{f}}$, using composite Gauss--Legendre quadrature (orders $56$ and $88$ agree to better than $10^{-13}$). Across $W_{\mathrm{f}} \in [1, 4]$ in Fig.~\ref{fig:sm_localization_exponents}(d), fixing $\theta = \pi/4$ saturates at $1 - \cos^4(\pi/4) = 3/4$, whereas jointly driving $\theta_{W_{\mathrm{f}}} = [1 - 1/(2W_{\mathrm{f}})]\pi/2 \to \pi/2$ already pushes $r_{\eta,\theta}$ to $0.9336$ at $W_{\mathrm{f}} = 2$ and $0.9932$ at $W_{\mathrm{f}} = 4$.

\subsection{Critical anisotropic XY-chain benchmarks}
\label{subapp:xy_numerics}

\begin{figure}[htb]
\centering
\includegraphics[width=0.8\linewidth]{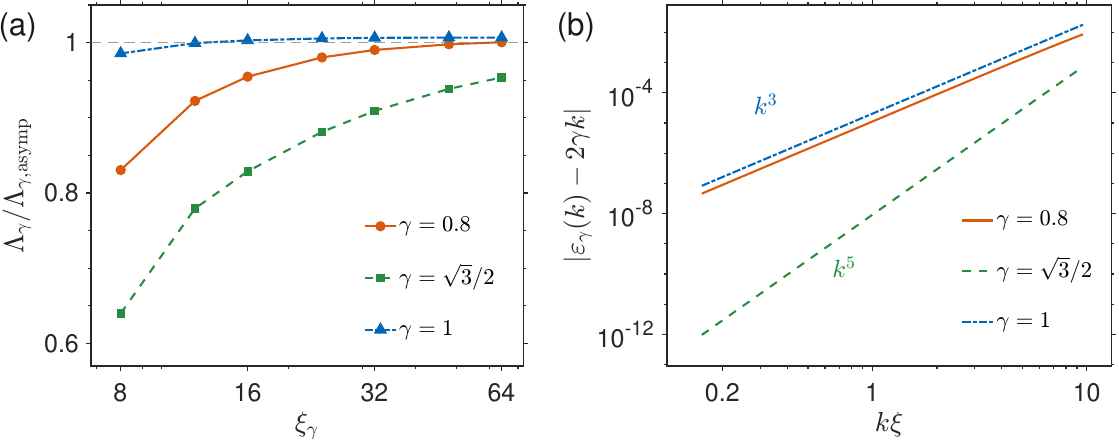}
\caption{Dispersion-order crossover on the critical anisotropic XY ring ($m_i = 1$).
(a) Normalized return losses $\Lambda_\gamma / \Lambda_{\gamma,\mathrm{asymp}}$ (each normalized by its own asymptotic prediction) along even $L \simeq \xi_\gamma^{11/4}$ for cubic ($\gamma = 0.8, 1$) and quintic ($\gamma = \sqrt{3}/2$) scaling.
(b) Exact lattice dispersion defect $|\varepsilon_\gamma(k) - 2\gamma k|$ versus $k\xi$ (using fixed reference $\xi = 16$), confirming cubic scaling for $\gamma = 0.8, 1$ and quintic scaling for $\gamma = \sqrt{3}/2$.}
\label{fig:sm_xy}
\end{figure}

To prevent small-$k$ cancellation when evaluating the XY waiting-time phase at $T_\gamma = L/(2\gamma)$ (especially near $\gamma_* = \sqrt{3}/2$), we rationalize the dispersion defect as
\begin{equation}
    \varepsilon_\gamma(k) - 2\gamma k
    = \frac{2 N_\gamma(k)}{\sqrt{\gamma^2\sin^2 k + (1 - \cos k)^2} + \gamma k}, \qquad
    N_\gamma(k) \equiv \gamma^2(\sin^2 k - k^2) + (1 - \cos k)^2,
    \label{eq:app_xy_rationalized}
\end{equation}
evaluating the even numerator $N_\gamma(k)$ for $k < 0.2$ by its 16th-order even Taylor series (setting $\gamma^2 = 3/4$ identically at $\gamma_*$). Figure~\ref{fig:sm_xy}(a) tests Eqs.~\eqref{eq:app_xy_cubic} and~\eqref{eq:app_xy_quintic} along even $L \simeq \xi_\gamma^{11/4}$ up to $\xi_\gamma = 64$ ($L = 92\,682$), where the normalized return losses $\Lambda_\gamma / \Lambda_{\gamma,\mathrm{asymp}}$ approach unity across all three anisotropies, with $\Lambda_\gamma/\Lambda_{\gamma,\mathrm{asymp}} - 1$ reaching $5.83\times 10^{-4}$ ($\gamma = 0.8$), $6.68\times 10^{-3}$ ($\gamma = 1$), and $-0.0463$ ($\gamma_* = \sqrt{3}/2$). Figure~\ref{fig:sm_xy}(b) plots the exact dispersion defect $|\varepsilon_\gamma(k) - 2\gamma k|$ against $k\xi$ (using fixed reference length $\xi = 16$), directly confirming the cubic ($k^3$) scaling for $\gamma = 0.8, 1$ and the quintic ($k^5$) scaling at $\gamma_* = \sqrt{3}/2$.

\bibliography{Refs}